\documentclass[letterpaper]{article}
\usepackage{ijcai27}

\usepackage{times}
\usepackage[utf8]{inputenc}
\usepackage{url}
\usepackage[small]{caption}
\usepackage{graphicx}
\usepackage{amsmath,amssymb,amsthm}
\allowdisplaybreaks
\usepackage{booktabs}
\usepackage{subcaption}
\usepackage{enumerate}
\usepackage{xcolor}
\usepackage{tcolorbox}
\usepackage{tikz}
\usetikzlibrary{plotmarks}
\usepackage[hidelinks]{hyperref}
\newtheorem{theorem}{Theorem}
\newtheorem{proposition}{Proposition}

\newtheorem{assumption}{Assumption}
\newtheorem{problem}{Problem}
\newtheorem{remark}{Remark}

\newcommand{\R}{\mathbb{R}}
\newcommand{\N}{\mathbb{N}}
\newcommand{\Nzero}{\N_0}
\newcommand{\Prob}{\mathbb{P}}
\newcommand{\density}[1]{p_{#1}}

\newcommand{\X}{\mathcal{X}}
\newcommand{\U}{\mathcal{U}}

\newcommand{\x}{x}
\newcommand{\control}{u}
\newcommand{\disturbance}{w}
\newcommand{\dynamics}{f}
\newcommand{\policy}{\pi}

\newcommand{\disturbancedensity}{\density{W}}
\newcommand{\unif}{\operatorname{Unif}}

\newcommand{\cell}{\mathcal{X}}
\newcommand{\AbsF}{\iota}
\newcommand{\out}{\mathrm{out}}
\newcommand{\XTarget}{\X_T}
\newcommand{\XUnsafe}{\X_U}
\newcommand{\dataset}{\mathfrak{D}}
\newcommand{\observeddata}{\mathbf{D}}
\newcommand{\ntrain}{n_{\mathrm{train}}}
\newcommand{\ntest}{n_{\mathrm{test}}}

\newcommand{\FRS}{\operatorname{FRS}}
\newcommand{\vol}{\operatorname{Vol}}

\newcommand{\diag}{\operatorname{diag}}

\title{Data-Driven Reachability with Closed-Loop PAC Guarantees}

\author{
        Mahdi Nazeri$^{1,2}$ \and
        Sadegh Soudjani$^{2,3}$ \And
        Alessandro Abate$^{1}$\\
        \affiliations
        $^{1}$Department of Computer Science, University of Oxford, Oxford, United Kingdom\\
        $^{2}$Max Planck Institute for Software Systems, Kaiserslautern, Germany\\
        $^{3}$School of Computer Science, University of Birmingham, Birmingham, United Kingdom\\
        \emails
        mahdi.nazeri@cs.ox.ac.uk, s.surname@bham.ac.uk, alessandro.abate@cs.ox.ac.uk
    }

\begin{document}
\maketitle

\begin{abstract}
This paper addresses the computation of forward reachable sets for discrete-time stochastic dynamical systems with unknown nonlinear dynamics and additive disturbances. While data-driven methods often use sampling techniques to derive probably approximately correct (PAC) guarantees, they typically assume identical design-time and deployment-time distributions. However, any feedback controller induces a distribution over visited states that generally differs from the open-loop distribution. This distribution shift can invalidate standard correctness guarantees, presenting a major limitation in data-driven controller synthesis. We propose a novel framework that leverages the smoothing induced by additive disturbances with bounded densities to derive closed-loop PAC guarantees. Crucially, our guarantees hold simultaneously for all admissible feedback controllers, thereby enabling synthesis. To demonstrate the effectiveness of our approach, we synthesize controllers with closed-loop PAC guarantees for nonlinear stochastic systems without requiring Lipschitz continuity of the dynamics or closed-loop trajectories.
\end{abstract}
\section{Introduction}
\label{sec:introduction}
Formal verification of safety-critical systems---such as autonomous vehicles, power plants, and avionics---frequently relies on the computation of \textit{forward reachable sets (FRSs)}---the set of states the dynamical system can reach from a given initial set under feasible control inputs. In practice, however, system dynamics are often complex and/or lack precise models, making analytical computation of forward reachable sets intractable or expensive.

To address this challenge, recent works focus on the data-driven construction of forward reachable sets (FRSs) with formal correctness guarantees, using matrix zonotopes \cite{alanwar2023data}, ellipsoids \cite{10772635}, Christoffel functions \cite{tebjou2023data,devonport2023data}, neural networks \cite{sun2022neureach}, and Gaussian processes \cite{akametalu2014reachability,griffioen2023data}. Statistical learning methods such as conformal prediction \cite{hashemi2023data,muthali2023multi}, scenario optimization \cite{sartipizadeh2019voronoi,devonport2020estimating,dietrich2024nonconvex}, and the holdout method \cite{dietrich2025data} have been shown to be promising, requiring minimal data and generalizing to many systems without restrictive assumptions such as linearity or Lipschitz continuity.

Most recently, \citeauthor{dietrich2026probably}~\shortcite{dietrich2026probably} demonstrated that the well-known holdout method performs effectively despite its simplicity compared to existing methods. The holdout method splits the data into disjoint training and testing sets. Initially, the forward reachable set is computed from the training data using any desired technique. The testing set is then used to evaluate the FRS through the standard binomial tail inversion \cite{clopper1934use}, which provides \emph{probably approximately correct (PAC)} guarantees. Specifically, for a given confidence level $1-\beta$, one can derive a miscoverage bound $\epsilon$ such that the FRS captures at least $1-\epsilon$ of the total probability mass. That is, the next state of the system lies within the FRS with a probability of at least $1-\epsilon$ at a confidence level of $1-\beta$.

Despite these advances, statistical approaches remain fundamentally vulnerable to \textbf{distribution shift}. The $(1-\epsilon, 1-\beta)$ guarantee for the (probabilistic) forward reachable set relies on the assumption that the testing and deployment samples are realizations from the same distribution. In practice, however, this assumption is often violated during closed-loop operations. For example, if realizations from a given (say, uniform) distribution are initially used to compute the FRS and to synthesize a controller, the resulting closed-loop system during deployment is endowed with a different distribution that is a priori unknown at design time. Hence, because controller deployment changes the distribution of visited states, the probabilistic guarantees originally derived for the FRS---and, by extension, the safety guarantees on the dynamics---may no longer hold.

Addressing this challenge requires bridging statistical learning theory with control theory. Prior work accounts for distribution shift using $f$-divergence bounds~\cite{hashemi2024statistical}, Wasserstein distance bounds~\cite{pantazis2026reachable}, or importance weights~\cite{park2022pac}, which require knowledge or estimation of the shift with respect to the deployment distribution. In control settings, \citeauthor{coppola2022abstractions}~\shortcite{coppola2022abstractions,coppola2026abstractions} rely on assumptions on the dynamics to extend guarantees beyond the sampled horizon, while \citeauthor{ma2026conformal}~\shortcite{ma2026conformal} require closed-loop trajectories to provide closed-loop guarantees. In this work, we exploit the smoothing induced by the disturbances themselves to establish a direct link between the design-time and deployment-time distributions, enabling correct-by-construction synthesis without deployment-time samples or restrictive assumptions on the dynamics.

We focus on discrete-time stochastic dynamical systems with additive disturbance and assume black-box access to the system dynamics and knowledge of the disturbance distribution. The main contributions of this paper are as follows.

\begin{enumerate}
    \item \textbf{Closed-Loop PAC Guarantees.} We demonstrate that the disturbance distribution is sufficient to obtain closed-loop PAC guarantees, eliminating the need to model, approximate, or obtain samples from the closed-loop dynamics. We provide generalized PAC bounds $(1-\epsilon', 1-\beta')$ for disturbance distributions with bounded or unbounded support.

    \item \textbf{End-to-End Formal Verification \& Synthesis.} We integrate our generalized PAC guarantees into an abstraction-based synthesis framework. This framework synthesizes controllers with closed-loop PAC guarantees for black-box nonlinear stochastic systems without assuming linearity or Lipschitz continuity of the dynamics.

    \item \textbf{Empirical Validation.} We evaluate the synthesized controller and its reach-while-avoid guarantees on multiple stochastic systems, including the four-dimensional Dubins vehicle.
\end{enumerate}

The remainder of this paper is organized as follows. Section~\ref{sec:problem} introduces the preliminaries and formally states the problem. Section~\ref{sec:theory} presents our main closed-loop PAC guarantee and a proof sketch. Section~\ref{sec:syn} formulates the two-player game abstraction and controller synthesis. Section~\ref{sec:experiments} presents our experimental evaluations. Finally, Section~\ref{sec:conclusion} concludes the paper and discusses future research directions.

\section{Preliminaries}
\label{sec:problem}
Let $\R$ denote the set of real numbers, $\Nzero$ the set of non-negative integers, and $\N$ the set of positive integers.
A probability space $(\Omega, \mathcal{F}, \Prob)$ consists of a sample space $\Omega$, a $\sigma$-algebra $\mathcal{F}$, and a probability measure $\Prob \colon \mathcal{F} \to [0,1]$. For a measurable set $B \subset \R^d$ with a finite volume $\vol(B)>0$, the density function of the uniform distribution $\unif(B)$ is
\[
\density{\unif(B)}(\x) = \frac{1}{\vol(B)} \mathbf{1}_B(\x),
\]
\[\text{where } \mathbf{1}_B(\x) = \begin{cases} 1 & \text{if } \x \in B, \\ 0 & \text{if } \x \notin B. \end{cases}
\]

\noindent
\textbf{Stochastic systems.} A discrete-time (possibly nonlinear) stochastic system with an additive disturbance is given by
\begin{equation}
    \x_{t+1} = \dynamics(\x_t, \control_t) + \disturbance_t, \quad \x_t\in\X,\quad t\in\Nzero,
    \label{eq:system}
\end{equation}
where $\x_t \in \X \subset \R^d$ is the state, $\control_t \in \U$ is the symbolic control input, and $\disturbance_t \in \R^d$ is a realization of the additive disturbance $W_t$ at time step $t$. The positive integer $d$ denotes the state dimension. The state space is partitioned into an operating region $\X$ and an absorbing region $\X_{\out}$ such that if $\x_t \in \X_{\out}$, then $\x_{t+i} = \x_t \in \X_{\out}$ for all $i \in \N$ without further disturbance. The set of permissible control inputs $\U$ is of finite cardinality.

The measurable transition function $\dynamics\colon \X \times \U \to \X \cup \X_{\out}$ captures the deterministic component of the dynamics by mapping each state-input pair $(\x_t, \control_t)$ to the nominal next state, $\hat{\x}_{t+1} = \dynamics(\x_t, \control_t)$. Let $\zeta_t = (\x_0, \x_1, \dots, \x_t)$ represent a finite state trajectory up to time step $t$. Let $\mathcal{Z} = \bigcup_{t\in\Nzero}(\X \cup \X_{\out})^{t+1}$ be the space of all finite trajectories. A feedback controller $\policy\colon \mathcal{Z} \to \U$ is a measurable function that maps a given trajectory $\zeta_t$ to a control input $\control_t = \policy(\zeta_t)$. A controller $\policy$ is called \textit{memoryless} (or Markovian) if the control input depends solely on the current state, i.e., $\control_t = \policy(\x_t)$ for all $t \in \Nzero$.

The initial state $\x_0$ is sampled from an initial distribution, represented by the random variable $X_0$. For a system operating in closed loop under controller $\policy$, let $X_t$ and $\hat{X}_t$ denote the random variables representing the actual and nominal states at time step $t \in \N$, with $\hat{X}_t=X_{t-1}$ if $X_{t-1}\in\X_{\out}$. The actual state has (sub-)probability density function $\density{X_t}^{\policy}$ on $\X$.

We partition the operating region $\X \subset \R^d$ into $N \in \N$ measurable regions of positive finite volume, denoted by $\cell_1, \dots, \cell_{N}$, satisfying two conditions: (i) For any $i \neq j$, the regions do not intersect ($\cell_i \cap \cell_j = \emptyset$), and (ii) The union of them covers the entire operating region ($\bigcup_{i=1}^{N} \cell_i = \X = \R^d \setminus \X_{\out}$).
We define the mapping $\AbsF\colon \X \cup \X_{\out} \to \{1,\dots,N,s_{\out}\}$ by $\AbsF(\x) = i$ if and only if $\x \in \cell_i$, where $\cell_{s_{\out}}=\X_{\out}$.
A feedback controller $\policy$ is called \textit{admissible} if, for each fixed past trajectory $(\x_0,\dots,\x_{t-1})$, it applies the same control input for all states $\x_t$ within any given region $\cell_i$. The past trajectory is empty at $t=0$. Let $\Pi$ denote the set of all admissible controllers.
For each region--input pair $(\cell_s,\control)$, let $\dataset(\cell_s,\control)$ denote the random dataset and $\observeddata(\cell_s,\control)$ its observed realization, and write $\dataset$ and $\observeddata$ for their collections across all pairs.
Following the holdout method, we partition $\observeddata(\cell_s,\control)$ into disjoint training and testing sets $\observeddata^{\mathrm{train}}(\cell_s,\control)$ and $\observeddata^{\mathrm{test}}(\cell_s,\control)$ of sizes $\ntrain$ and $\ntest$, respectively.

\begin{assumption}[Black-box Dynamics]
\label{ass:dynamics}
The transition function $\dynamics$ is analytically unknown, but we have black-box access (e.g., via a simulator or experimental setup) to obtain one-step samples $(\x_i, \control_i, \x_i^+)$, where $\x_i^+ = \dynamics(\x_i, \control_i) + \disturbance_i$ for a disturbance realization $\disturbance_i$.
\end{assumption}

\begin{assumption}[Design-Time Sampling]
\label{ass:sampling}
For each $(\cell_s,\control)$, $\observeddata(\cell_s,\control)$ consists of one-step transition samples $(\x_i,\control,\x_i^+)$. The states $\x_i \sim \density{X,s}$ (e.g., uniform on $\cell_s$) and disturbances $\disturbance_i \sim \disturbancedensity$ are mutually independent, and each is independent and identically distributed (i.i.d.). Samples are mutually independent across all region--input pairs. The partition and training--testing split are fixed a priori.
\end{assumption}

\begin{assumption}[Disturbance Process]
\label{ass:samples}
The additive disturbances $\{W_t\}_{t\in\Nzero}$ are i.i.d.\ with a density $\disturbancedensity$ defined on the $d$-dimensional Euclidean space, and each $W_t$ is independent of all prior randomness. We do not require the realizations $\disturbance_t$ to be directly observable.
\end{assumption}

\begin{assumption}[Disturbance Distribution]
\label{ass:disturbance_dist}
The disturbance density admits a known finite upper bound $M\geq\|\disturbancedensity\|_\infty$, where $\|\disturbancedensity\|_\infty$ denotes the essential supremum of $\disturbancedensity$. This covers common densities over $\R^d$ such as uniform, triangular, truncated Gaussian, and nonsingular Gaussian.
\end{assumption}

\smallskip
\noindent
\textbf{Forward reachable sets.}
Based on previous work \cite{devonport2020estimating,dietrich2024nonconvex,dietrich2025data},
we provide \mbox{$\epsilon$-accurate} forward reachable sets with PAC guarantees for unknown (nonlinear) systems. We compute an empirical forward reachable set based on the training set $\observeddata^{\mathrm{train}}(\cell_s, \control) = \{(\x_i, \control, \x_i^+)\}_{i=1}^{\ntrain}$. Let $\bar{\epsilon} \in [0, 1)$ be a user-defined probability hyperparameter that controls the inclusiveness of the FRS. We empirically compute $\FRS_{\observeddata}(\cell_s, \control)$ by taking the union of the minimum number of regions $\cell_j$ to contain at least a $1-\bar{\epsilon}$ fraction of the next states from the training set $(\x,\control,\x^+) \in \observeddata^{\mathrm{train}}(\cell_s, \control)$. Formally,
\begin{equation}
\label{eq:frs}
    \FRS_{\observeddata}(\cell_s, \control) := \bigcup_{j \in Q^*} \cell_j,
\end{equation}
where $Q^* \in \arg\min_{Q \subseteq \{1,\dots,N,s_{\out}\}} |Q|$ subject to
\[
    \frac{\left| \{ (\x_i, \control, \x_i^+) \in \observeddata^{\mathrm{train}}(\cell_s, \control) \mid \x_i^+ \in \bigcup_{j \in Q} \cell_j \} \right|}{\ntrain} \geq 1 - \bar{\epsilon}.
\]
We efficiently compute $Q^*$ by iterating over regions in descending order of the number of sampled next states they contain until the coverage constraint is met.
In practice, $\bar{\epsilon}$ is typically set to zero (or near zero)\footnote{For disturbances with unbounded support (e.g., Gaussian), we use $\bar{\epsilon}>0$ to prevent the FRS from growing arbitrarily large.} to capture all (or nearly all) sampled next states in the training set.

We use the testing set $\observeddata^{\mathrm{test}}(\cell_s,\control)$ to compute PAC guarantees via the binomial tail inversion \cite{clopper1934use}. Let $k\in\{0,\dots,\ntest\}$ be the number of testing samples with the next state contained in the computed FRS, i.e., $\x^+ \in \FRS_{\observeddata}(\cell_s, \control)$. For any desired confidence $1-\beta \in (0,1)$, the miscoverage bound $\epsilon$ is $1$ if $k=0$ and otherwise the unique solution in $[0,1]$ of
\begin{equation}
\label{eq:tail}
\beta = \sum_{i=k}^{\ntest} \binom{\ntest}{i}(1-\epsilon)^i \epsilon^{\ntest-i}.
\end{equation}

\begin{theorem}[Design-Time PAC Guarantees~\cite{clopper1934use}]
    \label{thm:pac}
    For a fixed region--input pair $(\cell_s,\control)$, let $\FRS_{\dataset}(\cell_s, \control)$ be the empirical forward reachable set in Eq.~\eqref{eq:frs}, and $\epsilon(\dataset)$ the miscoverage bound computed via Eq.~\eqref{eq:tail} from the testing count $k(\dataset)$. Let $X^+ = \dynamics(X, \control) + W$ be the next state induced by new independent samples of $X \sim \density{X,s}$ and $W \sim \disturbancedensity$. Then, for any fixed $\beta \in (0,1)$,
    \begin{equation*}
        \Prob_{\dataset}\!\left( \Prob_{X^+}\!\left(X^+ \in \FRS_{\dataset}(\cell_s,\control) \mid \dataset\right) \geq 1 - \epsilon(\dataset) \right) \geq 1 - \beta.
    \end{equation*}
\end{theorem}

\begin{figure}[t]
\centering
\resizebox{\columnwidth}{!}{\input{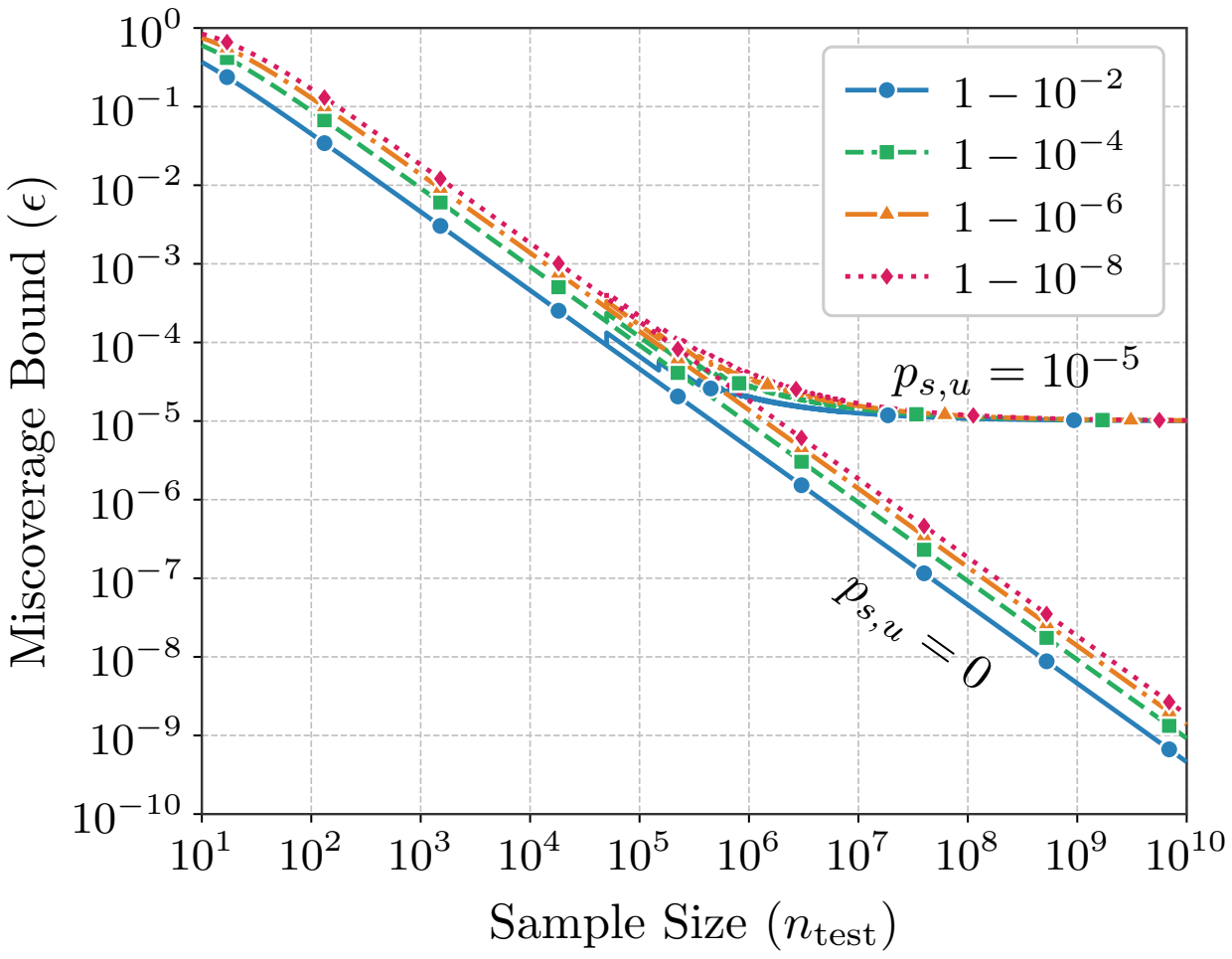}}\caption{The miscoverage bound $\epsilon$ for different testing sample sizes ($\ntest$) and confidence levels ($1-\beta$). The empirical FRS captures all probability mass ($p_{s,\control}=0$) or $99.999\%$ of the probability mass ($p_{s,\control}=10^{-5}$). We used the (rounded) expected number of successes as the number of successful samples $k$.}
\label{fig:pac}
\end{figure}

\begin{remark}\label{rem:frs_convergence}
For a fixed empirical FRS and any fixed confidence parameter $\beta \in (0,1)$, the miscoverage bound $\epsilon$ derived via Theorem~\ref{thm:pac} converges almost surely to the true miscoverage probability $p_{s,\control} := \Prob_{X^+}\!\left(X^+ \notin \FRS_{\observeddata}(\cell_s,\control)\right)$ as more testing samples are collected. Figure~\ref{fig:pac} illustrates this convergence for $p_{s,\control}\in\{0,10^{-5}\}$.
\end{remark}

\begin{figure*}[t]
    \centering
    \includegraphics[width=\textwidth,trim=10pt 10pt 10pt 10pt,clip]{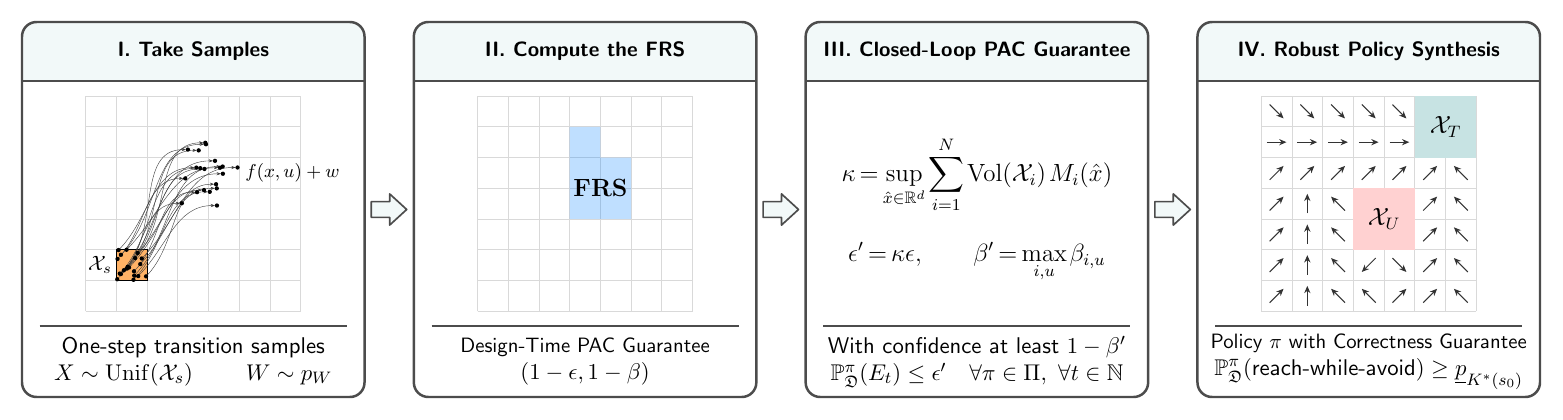}
    \caption{Overview of our approach. Orange denotes $\cell_s$ and blue denotes the FRS. \textbf{(I)} A state $X\sim\unif(\cell_s)$ and a disturbance $W\sim\disturbancedensity$ generate the observed transition $(\x,\control,\x^+)$ with $\x^+=\dynamics(\x,\control)+\disturbance$. \textbf{(II)} The FRS computed via Eq.~\eqref{eq:frs}, with a design-time PAC guarantee from Theorem~\ref{thm:pac}. \textbf{(III)} The closed-loop miscoverage bound accounts for the shift from the uniform density $\density{\unif(\cell_s)}$ to the closed-loop state density $\density{X_t}^{\policy}$. \textbf{(IV)} Synthesize a controller $\policy$ with a certified lower bound on the satisfaction probability.}
    \label{fig:widefigure}
\end{figure*}

\noindent\textbf{Limitations. }
The design-time PAC guarantee in Theorem~\ref{thm:pac} applies directly to future (deployment-time) states sampled from the same distribution $\density{X,s}$. However, the closed-loop state distribution $\density{X_t}^{\policy}$ usually diverges from the design-time distribution $\density{X,s}$ for $t \in \N$. This distribution shift invalidates the probabilistic guarantees of the FRSs, and therefore the certificates established at design time may not hold at deployment.
Intuitively, the feedback controller can steer trajectories into parts of the state space where the empirical FRS has high local miscoverage.

To formalize this, recall that $\dataset$ denotes the collection of all random datasets and $\observeddata$ its observed realization, and let $U_t=\policy(X_0,\dots,X_t)$ be the applied input. Define the miscoverage event
\[
    E_t=\bigcup_{i=1}^{N}
    \{X_t\in\cell_i,\ X_{t+1}\notin \FRS_{\observeddata}(\cell_i,U_t)\}.
\]
Let $\Prob^\policy_{\observeddata}$ denote the probability measure over closed-loop trajectories under $\policy$ for fixed data $\observeddata$. The core motivating problem of this research is formally stated next.

\begin{tcolorbox}[colback=cyan!1,colframe=cyan!10!black,boxrule=1pt,arc=1.5mm,left=1mm,right=1mm,top=1mm,bottom=1mm,before skip=10pt]
\begin{problem}\label{prob:closed_loop}
\setlength{\abovedisplayskip}{3pt}
\setlength{\belowdisplayskip}{3pt}
\setlength{\belowdisplayshortskip}{3pt}
Given the empirical FRSs and design-time PAC guarantees $(\epsilon_{i,\control},\beta_{i,\control})$ from Theorem~\ref{thm:pac}, find $(\epsilon',\beta')$ such that, with probability at least $1-\beta'$ over the sampling of $\dataset$, simultaneously for all admissible controllers $\policy$ and $t\in\N$,
\[
    \Prob^\policy_{\dataset}(E_t)\leq\epsilon'.
\]
In other words,
\[
  \Prob_{\dataset}\!\left(
    \forall\policy\in\Pi,\,\forall t\in\N:\,
    \Prob^\policy_{\dataset}(E_t)\leq\epsilon'(\dataset)
  \right)\geq 1-\beta'.
\]
\end{problem}
\end{tcolorbox}

\section{Robust Closed-Loop PAC Guarantee}
\label{sec:theory}

To address Problem~\ref{prob:closed_loop}, we exploit the structure that is induced by the additive disturbance to bound the deviation of the closed-loop state distribution $\density{X_t}^{\policy}$ from $\density{\unif(\cell_s)}$ on each region $\cell_s$, and use this bound to derive correctness guarantees under any admissible controller. The primary challenge here is that even a smooth density of bounded support can be shifted so that its support overlaps a region in an arbitrarily small set. This is problematic because conditioning on the region concentrates the entire probability mass on this arbitrarily small set and therefore prevents the potential of any non-trivial guarantees without additional information.

We circumvent this problem by instead bounding the unconditional probability that the transition at time step $t \in \N$ misses its corresponding FRS. The key observation is that, conditioned on any fixed (arbitrary) nominal state, the bounded disturbance density prevents probability mass from concentrating on an arbitrarily small subset of a region. For each region, the induced state distribution either covers a substantial portion of it (where the design-time PAC guarantee remains informative) or overlaps only a small subset of it, in which case the system is unlikely to land there. This section uses this observation to provide our solution to Problem~\ref{prob:closed_loop}. Because our guarantee holds simultaneously over all admissible controllers $\policy\in\Pi$ and time steps $t\in\N$, it remains valid when $\policy$ is synthesized from the collected data $\observeddata$ and can be composed across steps for finite-horizon verification.

To bound closed-loop miscoverage, we compare the closed-loop state density on each region $\cell_i$ with the uniform design-time density $1/\vol(\cell_i)$. Let $\epsilon=\max_{i,\control}\epsilon_{i,\control}$ denote the maximum design-time miscoverage bound over all region--input pairs. For a transition from $\X$ with nominal next state $\hat{\x}\in\R^d$, the next-state density is the shifted disturbance density $\disturbancedensity(\x-\hat{\x})$. Its local peak over $\cell_i$ is
\[
  M_i(\hat{\x}) := \operatorname*{ess\,sup}_{\x \in \cell_i} \disturbancedensity(\x - \hat{\x}) \leq M.
\]
On $\cell_i$, the ratio between the closed-loop and uniform densities is at most $\vol(\cell_i)\,M_i(\hat{\x})$. Combining these regional bounds gives our main closed-loop PAC guarantee for all admissible controllers.

\begin{tcolorbox}[colback=teal!1,colframe=teal!10!black,boxrule=1pt,arc=1.5mm]
\begin{theorem}[Closed-Loop PAC Guarantees]\label{thm:corrected_bounds_bounded}
Under Assumptions~\ref{ass:dynamics}--\ref{ass:disturbance_dist}, let $(\epsilon_{i,\control},\beta_{i,\control})$ be the design-time PAC guarantees from Theorem~\ref{thm:pac} under uniform sampling within each region, and let $\epsilon = \max_{i,\control}\epsilon_{i,\control}$.
Then, with probability at least $1-\beta'$ over the sampling of $\dataset$, simultaneously for all time steps $t\in\N$ and all admissible controllers $\policy$,
\[
  \Prob^\policy_{\dataset}(E_t)
  \leq \epsilon' = \kappa\,\epsilon,
\]
where
\[
  \kappa := \sup_{\hat{\x}\in\R^d} \sum_{i=1}^{N} \vol(\cell_i)\, M_i(\hat{\x})
  \enspace\text{and}\enspace
  \beta' = \max_{i,\control} \beta_{i,\control}.
\]
\end{theorem}
\end{tcolorbox}

\begin{proof}[Proof sketch]
Let $p_{i,\control}$ denote the true design-time miscoverage probability of the empirical FRS for pair $(i,\control)$. To show that the common bound $\epsilon$ holds for every pair, it suffices to bound the largest $p_{i,\control}$. Let $(i^*,\control^*)$ attain this maximum. Whenever its design-time miscoverage bound is valid, we have
$
  p_{i,\control} \leq p_{i^*,\control^*} \leq \epsilon_{i^*,\control^*} \leq \epsilon
   \text{ for all } (i,\control).
$
Only the middle inequality requires a PAC guarantee. Given the training data, the maximizing pair is fixed before we observe any testing data. Its independent testing set therefore ensures that the middle inequality holds with probability at least $1-\beta_{i^*,\control^*}\geq 1-\beta'$.

On this data-only event, uniform design-time sampling bounds the total volume-weighted risk within each region $\cell_i$ by $\vol(\cell_i)\epsilon$. During deployment, conditioning on any past trajectory fixes the nominal next state $\hat{\x}$ and (by admissibility) a single input per region, while the additive disturbance spreads $X_t$ according to the shifted density $\disturbancedensity(\x-\hat{\x})\leq M_i(\hat{\x})$ on $\cell_i$. Compared to the uniform design-time density $1/\vol(\cell_i)$, this scales the miscoverage contribution of $\cell_i$ by at most the density ratio $\vol(\cell_i)M_i(\hat{\x})$. Summing across all regions and taking the supremum over $\hat{\x}\in\R^d$ removes all dependence on the past trajectory, providing an unconditional bound that holds simultaneously for every admissible controller and time step. See Appendix~\ref{sec:thm2_proof} for the complete proof, and Appendix~\ref{sec:shift_evaluation} for an example where the bound is tight.
\end{proof}

\begin{remark}\label{rem:synthesis_properties}
Theorem~\ref{thm:corrected_bounds_bounded} provides closed-loop PAC guarantees together with two essential properties:
\begin{enumerate}[(i)]
\item the penalty factor $\kappa$, which quantifies the cost of generalizing from design-time sampling to closed-loop operation, does not need to be computed exactly, since any upper bound on $\kappa$ gives a conservative (yet valid) guarantee; and
\item in contrast to typical union-bound arguments, the confidence $1-\beta'=1-\max_{i,\control}\beta_{i,\control}$ does not depend on the number of regions (or inputs), allowing finer partitions that can reduce $\kappa$ (see Remark~\ref{rem:design_choices}).
\end{enumerate}
\end{remark}

\begin{proposition}[Upper Bounds on $\kappa$]\label{prop:kappa_bounds}
While Assumption~\ref{ass:disturbance_dist} alone gives $\kappa \leq M\vol(\X)$, additional structure of $\disturbancedensity$ gives tighter bounds on $\kappa$ in Theorem~\ref{thm:corrected_bounds_bounded}. Parts~(ii) and~(iii) assume a regular axis-aligned partition with side lengths $h_1,\dots,h_d$.
\begin{enumerate}[(i)]
\item \emph{Bounded-support disturbances} (e.g., uniform, triangular, truncated Gaussian): if the support overlaps at most $L\leq N$ regions in positive volume under any shift, then
\[
  \kappa \leq M\sum_{i\in I_L}\vol(\cell_i)
  \leq ML\max_i\vol(\cell_i),
\]
where $I_L$ indexes the $L$ largest values of $\vol(\cell_i)$.
\item \emph{Independent Gaussian components}: if $W_t \sim \mathcal{N}(\mu,\Sigma)$ with $\Sigma = \diag(\sigma_1^2,\dots,\sigma_d^2)$, then
\[
  \kappa \leq \prod_{j=1}^d \left(
    \sqrt{\frac{2}{\pi}}\frac{h_j}{\sigma_j}
    \sum_{k=0}^{\infty} e^{-k^2h_j^2/(2\sigma_j^2)}
  \right).
\]
\item \emph{Independent unimodal components}: if the components $W_j$ are independent and unimodal with finite density peaks $m_j=\|\density{W_j}\|_\infty$, then
\[
  \kappa \leq \prod_{j=1}^d (1+2h_jm_j).
\]
\end{enumerate}
\end{proposition}
See Appendix~\ref{sec:bound_remarks} for proofs and further discussion.

\begin{remark}\label{rem:design_choices}
Two design choices effectively reduce $\epsilon'=\kappa\epsilon$:
\begin{enumerate}[(i)]
\item \textbf{Increasing sample size (reduces $\epsilon$).} For a fixed partition, each empirical FRS almost surely has true miscoverage probability at most $\bar\epsilon$ (freely chosen by the user) for all sufficiently large $\ntrain$. Given each FRS, $\epsilon_{i,\control}$ is almost surely arbitrarily close to this probability for all sufficiently large $\ntest$.
\item \textbf{Increasing partition resolution (reduces $\kappa$).} Smaller regions capture variations in disturbance density less conservatively. For independent unimodal components with finite density peaks $m_j$, Proposition~\ref{prop:kappa_bounds}(iii) gives
\[
  \kappa \leq \prod_{j=1}^d (1+2h_jm_j)
  \longrightarrow 1
  \quad\text{as }\max_j h_j\to 0.
\]
See Appendix~\ref{sec:design_choices} for numerical analysis.
\end{enumerate}
\end{remark}

\section{End-to-End Synthesis and Verification}
\label{sec:syn}
Existing approaches for data-driven control synthesis often rely on Lipschitz continuity~\cite{lavaei2022constructing,kazemi2024datadriven,nazericdc,nazeri2025data,gracia2026asymptotically}, which (i) excludes discontinuous dynamics and (ii) requires knowing a valid Lipschitz constant.

To overcome these limitations, we use our one-step closed-loop PAC guarantees---which hold simultaneously for all admissible controllers---to construct a finite two-player game abstraction, where the controller selects discrete inputs and an adversary resolves the nondeterminism within each empirical FRS. We then apply backward dynamic programming to synthesize an optimal abstract policy and refine it into a state-feedback controller for the concrete system in Eq.~\eqref{eq:system} with a certified lower bound on the satisfaction probability.

\smallskip
\noindent
\textbf{Two-Player Game. }
Given a reach-while-avoid specification with target region $\XTarget\subseteq\X$ and unsafe region $\XUnsafe\supseteq\X_{\out}$, where $\XTarget\cap\XUnsafe=\emptyset$, we construct a finite two-player reach-while-avoid game $\mathcal{G} = (S, \U, \mathcal{T}, S_T, S_U)$ over the partition $\{\cell_s\}_{s=1}^{N}$ as follows.
\begin{enumerate}[(i)]
\item \textbf{States.} $S = \{1, \dots, N\} \cup \{s_{\out}\}$, where each $s \in \{1, \dots, N\}$ represents $\cell_s$ and $s_{\out}$ represents $\X_{\out}$.
\item \textbf{Players and transitions.} From state $s\notin S_T\cup S_U$, Player~1 (the controller) selects an input $\control \in \U$, and Player~2 (the adversary) selects a successor state $s' \in \mathcal{T}(s, \control) := \{s'\in S : \cell_{s'} \subseteq \FRS_{\observeddata}(\cell_s, \control)\}$. State $s_{\out}$ is absorbing.
\item \textbf{Labels.} Target states are $S_T := \{s : \cell_s \subseteq \XTarget\}$ and unsafe states are $S_U := \{s_{\out}\} \cup \{s : \cell_s \cap \XUnsafe \neq \emptyset\}$.
\end{enumerate}

\smallskip
\noindent
\textbf{Synthesis and Certified Guarantees. }
We use backward dynamic programming to synthesize a memoryless abstract policy $\tilde{\policy}\colon S \to \U$ (with refined concrete controller $\policy(\x) = \tilde{\policy}(\AbsF(\x))$).
To minimize the worst-case number of steps to reach $S_T$ while avoiding $S_U$, let $K^{(0)}(s)=0$ on $S_T$ and $\infty$ elsewhere. Keep the values on $S_T\cup S_U$ fixed and update all other states by
\[
K^{(k+1)}(s) = 1 + \min_{\control \in \U} \max_{s' \in \mathcal{T}(s, \control)} K^{(k)}(s').
\]
\begin{theorem}[Finite Convergence]\label{thm:finite_convergence}
The sequence $K^{(k)}$ converges to $K^*$ within $N$ iterations. Each $K^*(s)$ is the shortest winning horizon (worst-case under uncertainty) from $s$, or $\infty$ if none exists.
\end{theorem}

At each nonterminal state $s$, let $\tilde{\policy}(s)$ select an input that minimizes the worst-case value of $K^*$ over all successors. Suppose $X_0$ has a density $\density{X_0}$ supported on $\cell_{s_0}$ with $\|\density{X_0}\|_\infty\leq M_0$, and let $\kappa_0 := M_0\vol(\cell_{s_0})$.

\begin{theorem}[Reach-While-Avoid Synthesis]\label{thm:synthesis}
Under the assumptions of Theorem~\ref{thm:corrected_bounds_bounded}, with confidence at least $1-\beta'$, the refined controller $\policy$ reaches $\XTarget$ before $\XUnsafe$ with probability at least $\underline{p}_{K^*(s_0)}$, where
\[
  \begin{gathered}
    \underline{p}_0 = 1,\quad \underline{p}_1 = \max\{0,\,1-\kappa_0\epsilon\},\quad \underline{p}_\infty = 0,\\
    \underline{p}_{k+1} = \max\{0,\,\underline{p}_k-\epsilon'\underline{p}_{k-1}\},\qquad k\geq 1.
  \end{gathered}
\]
\end{theorem}
See Appendix~\ref{sec:synthesis_proof} for further discussion.

\section{Experimental Evaluation}
\label{sec:experiments}
We implemented our framework in Python with JAX. We ran the experiments on a machine with two $64$-core processors and $32$~GB of RAM. We demonstrate the effectiveness of our approach via the four-dimensional Dubins vehicle. Importantly, the Dubins vehicle has discontinuous dynamics, and thus the state-of-the-art data-driven methods~\cite{badings2026darsy,nazeri2026factored} are not directly applicable. Then, we provide comprehensive results over an underpowered pendulum that requires multiple swings to lift up. We vary the partition resolution, the number of samples per region--input pair, and the disturbance distribution. We used the system dynamics only for transition sampling and closed-loop evaluation. For each configuration, we evaluated the synthesized controller over $10\,000$ Monte Carlo rollouts: all simulated trajectories satisfied the reach-while-avoid specification, which is consistent with the certified lower bounds of Theorem~\ref{thm:synthesis}.

\subsection{Dubins Vehicle}
\label{sec:dubins}
\smallskip
\noindent
\textbf{System Dynamics. }
We consider the 4D Dubins vehicle, where the state vector $\x_t = (p_{x,t}, p_{y,t}, \theta_t, v_t)^\top$ denotes the position $(p_{x,t}, p_{y,t})=(\x^{(1)}_t, \x^{(2)}_t)$, heading angle $\theta_t$, and linear velocity $v_t$. The control input is given by $\control_t = (a_t, \omega_t)^\top$, where $a_t$ is the linear acceleration and $\omega_t$ is the commanded angular velocity at time step $t$. The operating region is $\X = [0, 10] \times [0, 10] \times [-\pi,\pi) \times [0, 3]$, and control inputs are chosen from the discrete set $\U = \{-2, 2\} \times \{0, \pm1, \pm2\}$. The effective angular velocity is
\[
\tilde{\omega}_t =
\begin{cases}
\omega_t, & v_t < 1.75,\\
\operatorname{clip}_{[-1.5,1.5]}(\omega_t), & v_t \geq 1.75.
\end{cases}
\]
Here $\operatorname{clip}_{[a,b]}(z) := \min(\max(z,a),b)$. For $|\omega_t|>1.5$, the heading update is discontinuous at $v_t=1.75$.
With $\Delta t = 0.5$, the midpoint heading and speed are
\begin{align*}
\bar{\theta}_t &= \theta_t + \tfrac{\Delta t}{2}\tilde{\omega}_t, \\
\bar v_t &= \operatorname{clip}_{[0,2.5]}\left(v_t + \tfrac{\Delta t}{2}a_t\right).
\end{align*}
The system evolves according to the discrete-time dynamics
\begin{align*}
p_{x,t+1} &= p_{x,t} + \Delta t\,\bar v_t \cos(\bar{\theta}_t) + \disturbance_{1,t}, \\
p_{y,t+1} &= p_{y,t} + \Delta t\,\bar v_t \sin(\bar{\theta}_t) + \disturbance_{2,t}, \\
\theta_{t+1} &= \operatorname{wrap}\!\left(\theta_t + \Delta t\,\tilde{\omega}_t + \disturbance_{3,t}\right), \\
v_{t+1} &= \operatorname{clip}_{[0,2.5]}\left(v_t + \Delta t\,a_t\right) + \disturbance_{4,t}.
\end{align*}
Here $\operatorname{wrap}(\phi)=((\phi+\pi)\bmod 2\pi)-\pi$ maps the heading to $[-\pi,\pi)$.\footnote{Our approach naturally extends to periodic state dimensions; see Appendix~\ref{sec:periodic}.}
The components of $W_t$ are uniformly and independently sampled with zero mean and support $[-0.1,0.1]$.

\smallskip
\noindent
\textbf{Specification. }
We consider a probabilistic reach-while-avoid specification, which requires the system to visit the target region $\XTarget = [8, 10] \times [8, 10] \times [-\pi, \pi) \times [0, 3]$ before visiting the unsafe region $\XUnsafe=\X_{\out} \cup ([4, 6) \times [4, 6)\times[-\pi, \pi) \times [0, 3])$.

\smallskip
\noindent
\textbf{Hyperparameters. }
We partition the operating region into $N = 50 \times 50 \times 30 \times 10$ regions. For each region--input pair, we take $\ntrain = \ntest = 200\,000$ samples. We set $\beta = 10^{-3}$ and $\bar{\epsilon} = 0$.

\begin{figure}[t]
\centering
\includegraphics[width=0.52872\columnwidth]{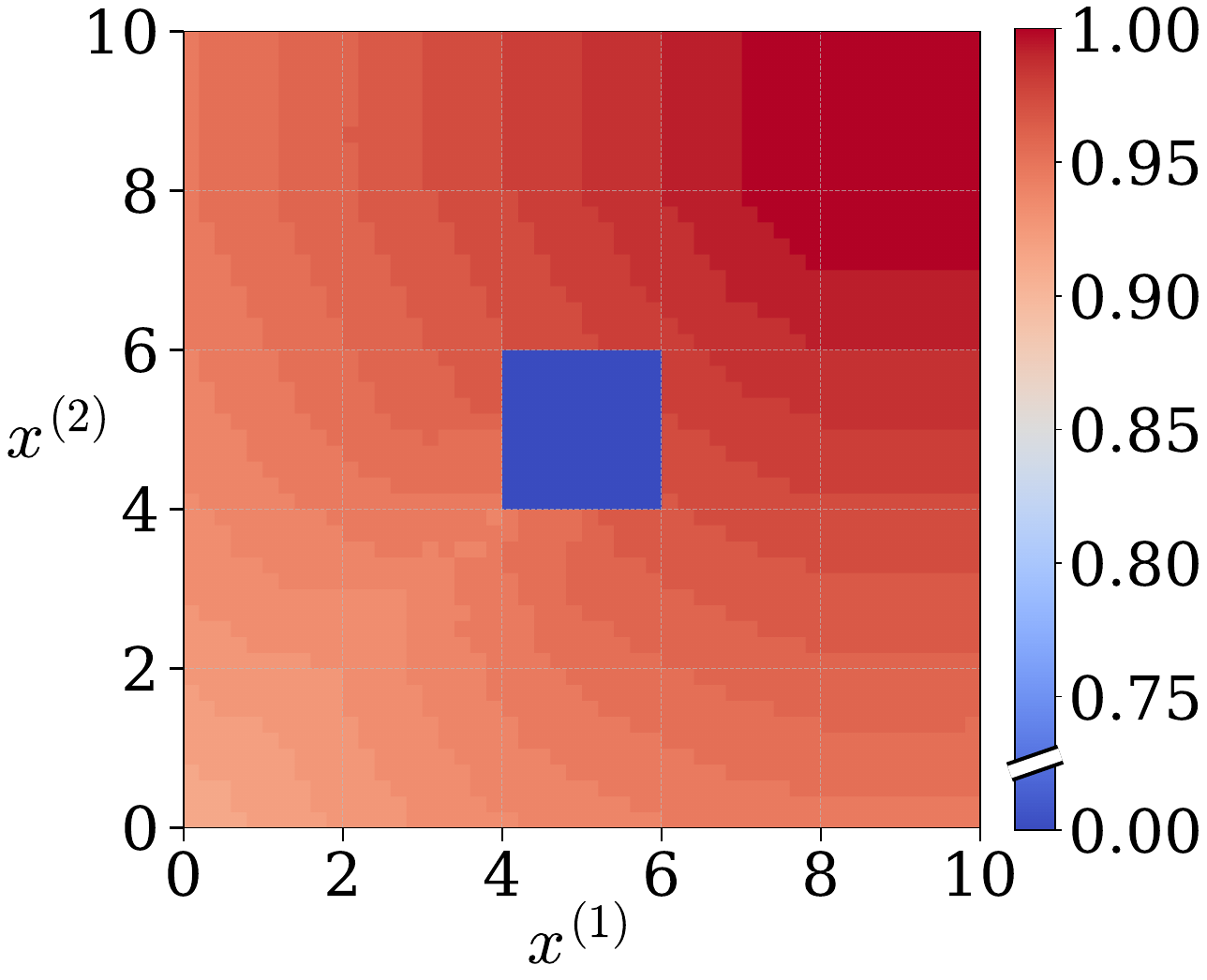}\hfill
\raisebox{0.00125\columnwidth}{\includegraphics[width=0.44728\columnwidth]{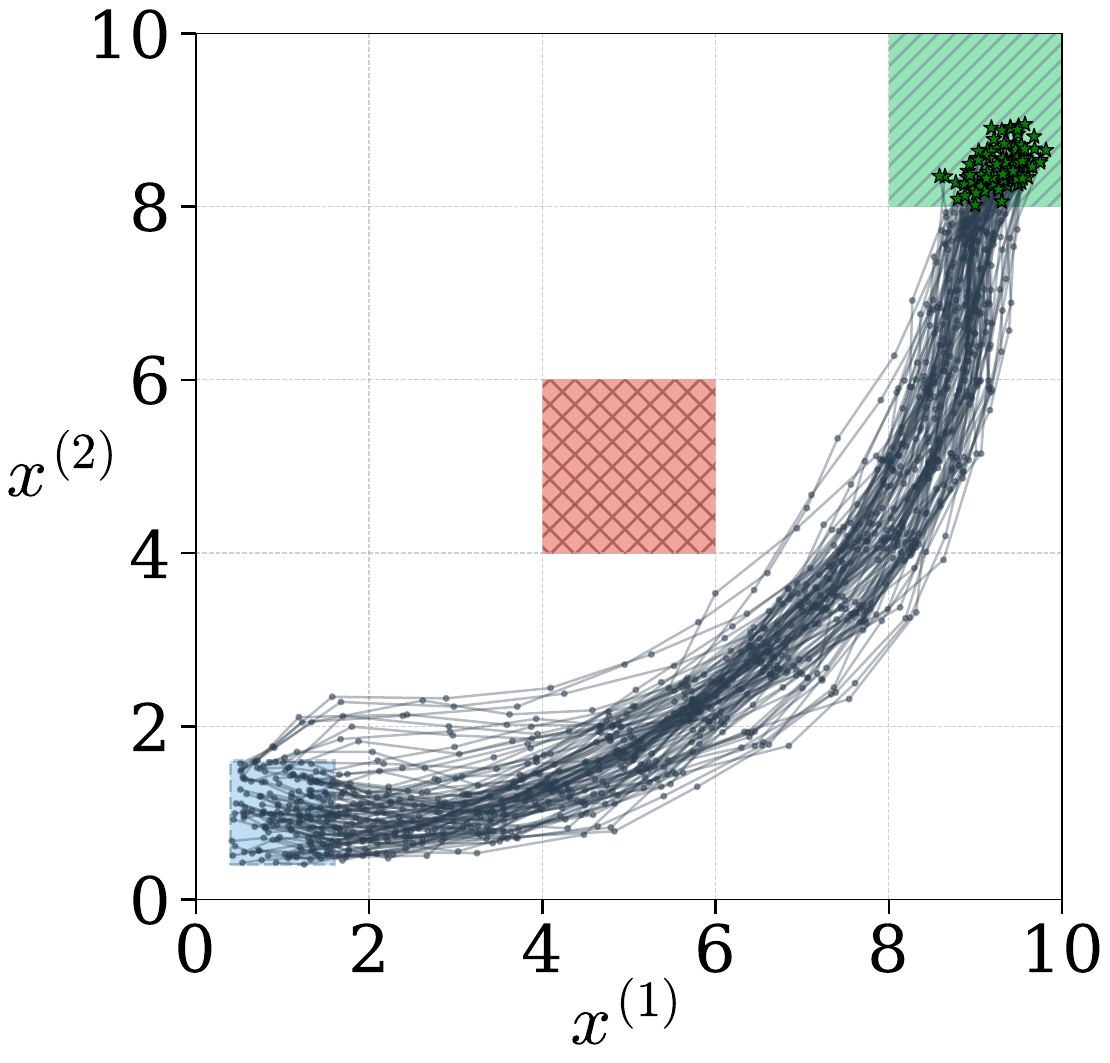}}
\caption{\textbf{(Left)} Certified lower bound on the satisfaction probability from Theorem~\ref{thm:synthesis} for each initial region (maximum over the initial heading and speed). \textbf{(Right)} 100 closed-loop trajectories with initial states sampled uniformly from $[0.4,1.6)^2\times[-\pi/15,\pi/15)\times[0,0.3)$.}
\label{fig:results}
\end{figure}

\smallskip
\noindent
\textbf{Results. }
The game has $750\,001$ states (including the absorbing state). The end-to-end sampling and synthesis took around $15$~minutes. The game abstraction is correct with confidence at least $1-\beta'=1-10^{-3}$. With $M=625$ and $L=16$, Proposition~\ref{prop:kappa_bounds}(i) gives $\kappa\leq 8\pi$, so the maximum design-time miscoverage bound $\epsilon = 2.74\times 10^{-4}$ via Theorem~\ref{thm:pac} gives $\epsilon'=\kappa\epsilon\leq 6.90\times 10^{-3}$. Figure~\ref{fig:results} shows certified lower bounds on the satisfaction probability for uniform starts in each region ($\kappa_0=1$) and sample closed-loop trajectories.

\subsection{Pendulum}
\label{sec:pendulum}
\noindent
\textbf{System Dynamics. }
The state $\x_t=(\theta_t,\omega_t)^\top\in\X=[-\pi,\pi)\times[-8,8]$ consists of the angle measured from the downward equilibrium and the angular velocity. The applied torque is $\control_t\in\U=\{0,\pm2.5,\pm5\}$. We discretize $\dot\theta=\omega$ and $\dot\omega=\control-9.81\sin\theta$ using the forward Euler method with $\Delta t=0.1$. The dynamics are therefore
\begin{align*}
\theta_{t+1} &= \operatorname{wrap}(\theta_t+\Delta t\,\omega_t+\disturbance_{1,t}),\\
\omega_{t+1} &= \omega_t+\Delta t\,(\control_t-9.81\sin\theta_t)+\disturbance_{2,t}.
\end{align*}
We consider two disturbance models in which the components of $W_t$ are independent and either uniform on $[-0.05,0.05]$ or Gaussian with $\sigma_1=\sigma_2=0.01$. Although the pendulum dynamics are Lipschitz continuous, they are unknown to our method and are used only for sampling.

\smallskip
\noindent
\textbf{Specification.}
The initial set \mbox{\small $\X_I\!=\!\left[-\frac{\pi}{25},\!\frac{\pi}{25}\right)\!\times\![-0.128,\!0.128)$} is centered at the downward equilibrium $(0,0)$.
The controller is required to swing up the pendulum to reach the upright target region
$
\XTarget=\{(\theta,\omega)\in\X:|\theta|\geq 15\pi/16,\ |\omega|\leq 1\}
$
without leaving $\X$ (i.e., $\XUnsafe=\X_{\out}$). Because the available torque is insufficient to lift the pendulum directly against gravity, the controller must build momentum with swings.

\smallskip
\noindent
\textbf{Hyperparameters. }
We use $250\times250$, $500\times500$, and $750\times750$ regions, with $\ntrain=\ntest\in\{25,50,100,200,500\}\times 10^3$ samples per region--input pair. We set $\beta=10^{-3}$ in every run. The nominal coverage rate $1-\bar{\epsilon}$ is set to $100\%$ under uniform disturbance ($\bar{\epsilon}=0$) and $99.999\%$ under Gaussian disturbance ($\bar{\epsilon}=10^{-5}$).

\begin{figure}[t]
\centering
\includegraphics[height=0.43939\columnwidth]{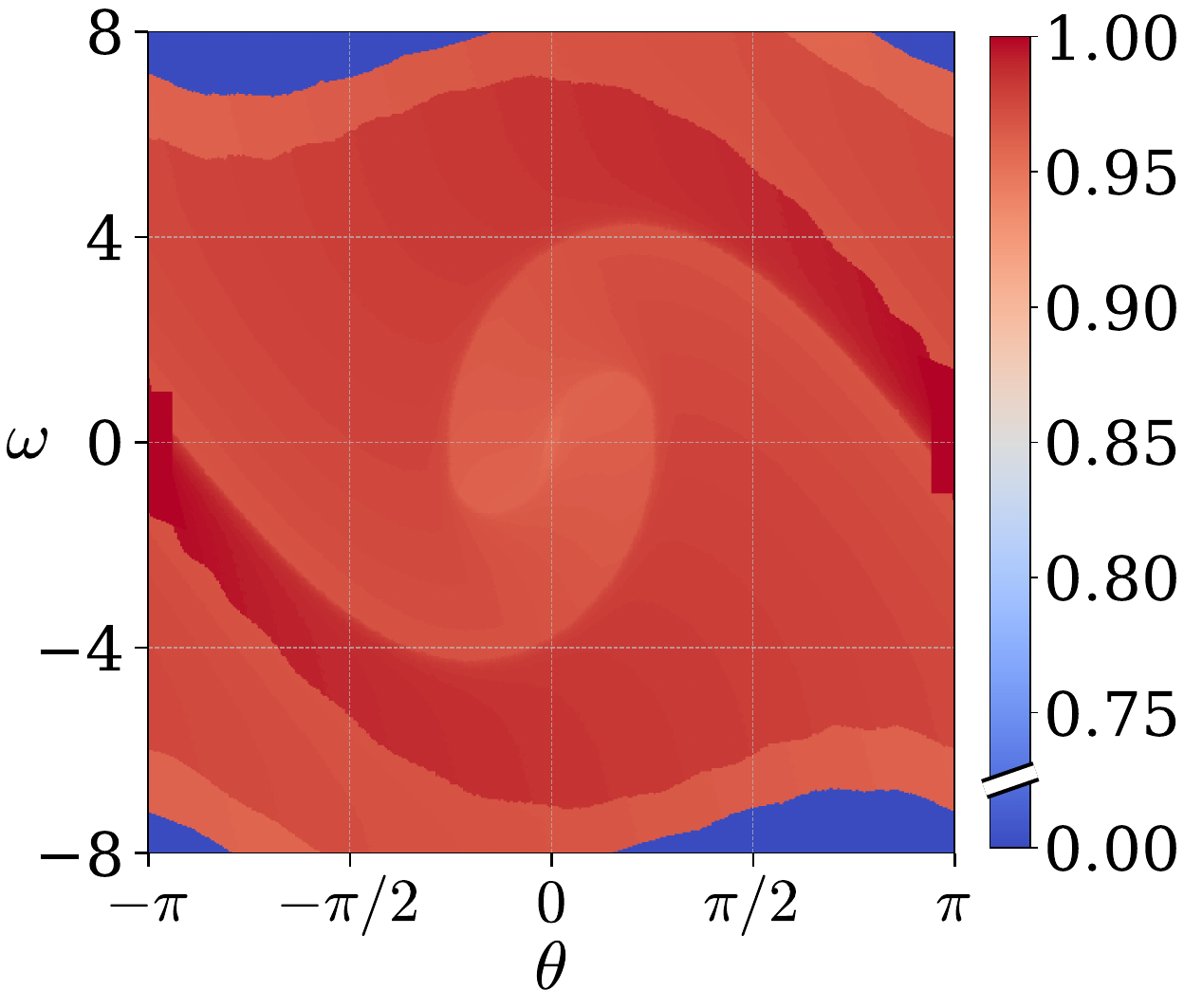}\hfill
  \includegraphics[height=0.43939\columnwidth]{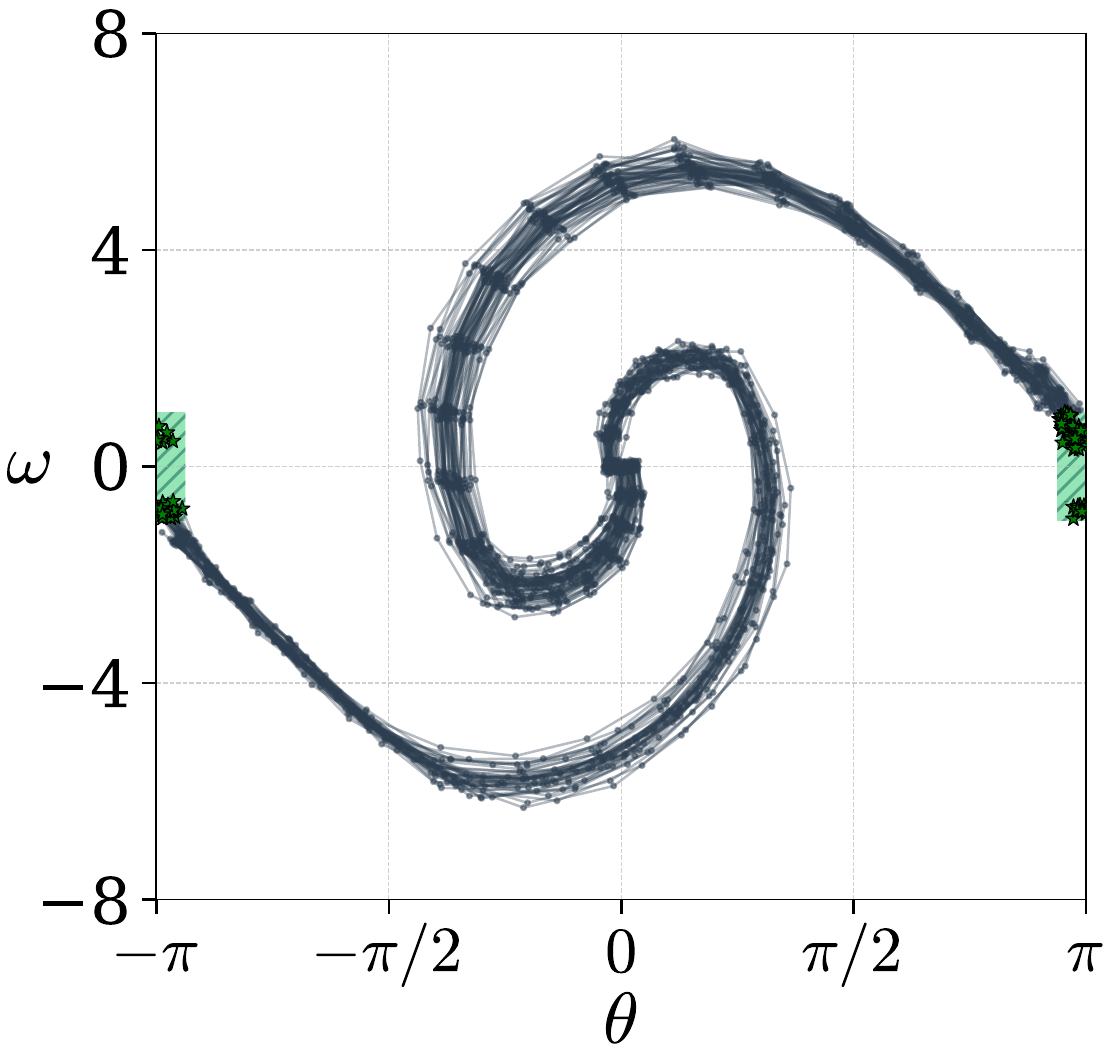}
\caption{Pendulum swing-up with uniform disturbance using $500\times500$ regions and $\ntrain=\ntest=50\,000$. \textbf{(Left)} Certified lower bound on the satisfaction probability for each initial region. \textbf{(Right)} $100$ closed-loop trajectories.}
\label{fig:pendulum}
\end{figure}

\begin{table}[t]
\centering
\small
\setlength{\tabcolsep}{4pt}
\begin{tabular*}{\columnwidth}{@{\extracolsep{\fill}}lrrr@{}}
\toprule
 & $250\times 250$ & $500\times 500$ & $750\times 750$ \\
$\ntrain=\ntest$ & ($\kappa\leq 2.42$) & ($\kappa\leq 1.81$) & ($\kappa\leq 1.40$) \\
\midrule
\multicolumn{4}{@{}l}{$\min_{\cell_{s_0}\subseteq\X_I}\underline{p}_{K^*(s_0)}$} \\
\cmidrule{1-1}
$25\,000$  & $89.87\%$ & $90.97\%$ & $92.82\%$ \\
$50\,000$  & $94.21\%$ & $95.48\%$ & $96.35\%$ \\
$100\,000$ & $97.48\%$ & $97.98\%$ & $98.07\%$ \\
$200\,000$ & $98.84\%$ & $98.89\%$ & $99.03\%$ \\
$500\,000$ & $99.49\%$ & $99.59\%$ & $99.62\%$ \\
\midrule
\multicolumn{4}{@{}l}{$\epsilon$ / $\epsilon'$ ($\times 10^{-3}$)} \\
\cmidrule{1-1}
$25\,000$  & $1.36$ / $3.28$ & $1.89$ / $3.42$ & $1.99$ / $2.78$ \\
$50\,000$  & $0.76$ / $1.84$ & $0.89$ / $1.62$ & $1.00$ / $1.39$ \\
$100\,000$ & $0.33$ / $0.79$ & $0.39$ / $0.71$ & $0.52$ / $0.73$ \\
$200\,000$ & $0.15$ / $0.36$ & $0.22$ / $0.39$ & $0.26$ / $0.36$ \\
$500\,000$ & $0.07$ / $0.16$ & $0.08$ / $0.14$ & $0.10$ / $0.14$ \\
\bottomrule
\end{tabular*}
\caption{Pendulum synthesis with uniform disturbance ($\bar{\epsilon}=0$). Each run has confidence at least $1-\beta'=99.9\%$.}
\label{tab:pendulum}
\end{table}

\begin{figure}[t]
\centering
\includegraphics[height=0.43939\columnwidth]{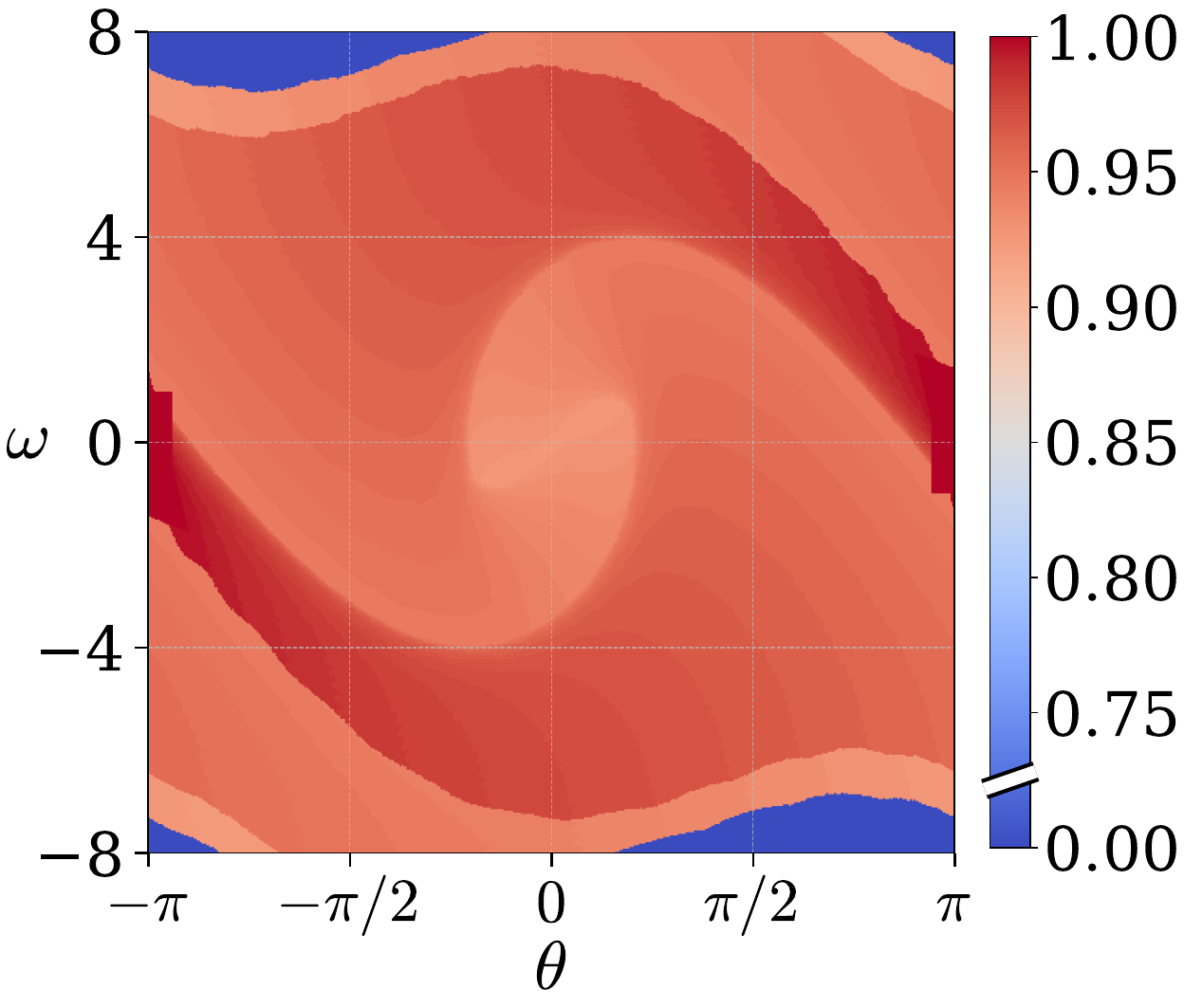}\hfill
  \includegraphics[height=0.43939\columnwidth]{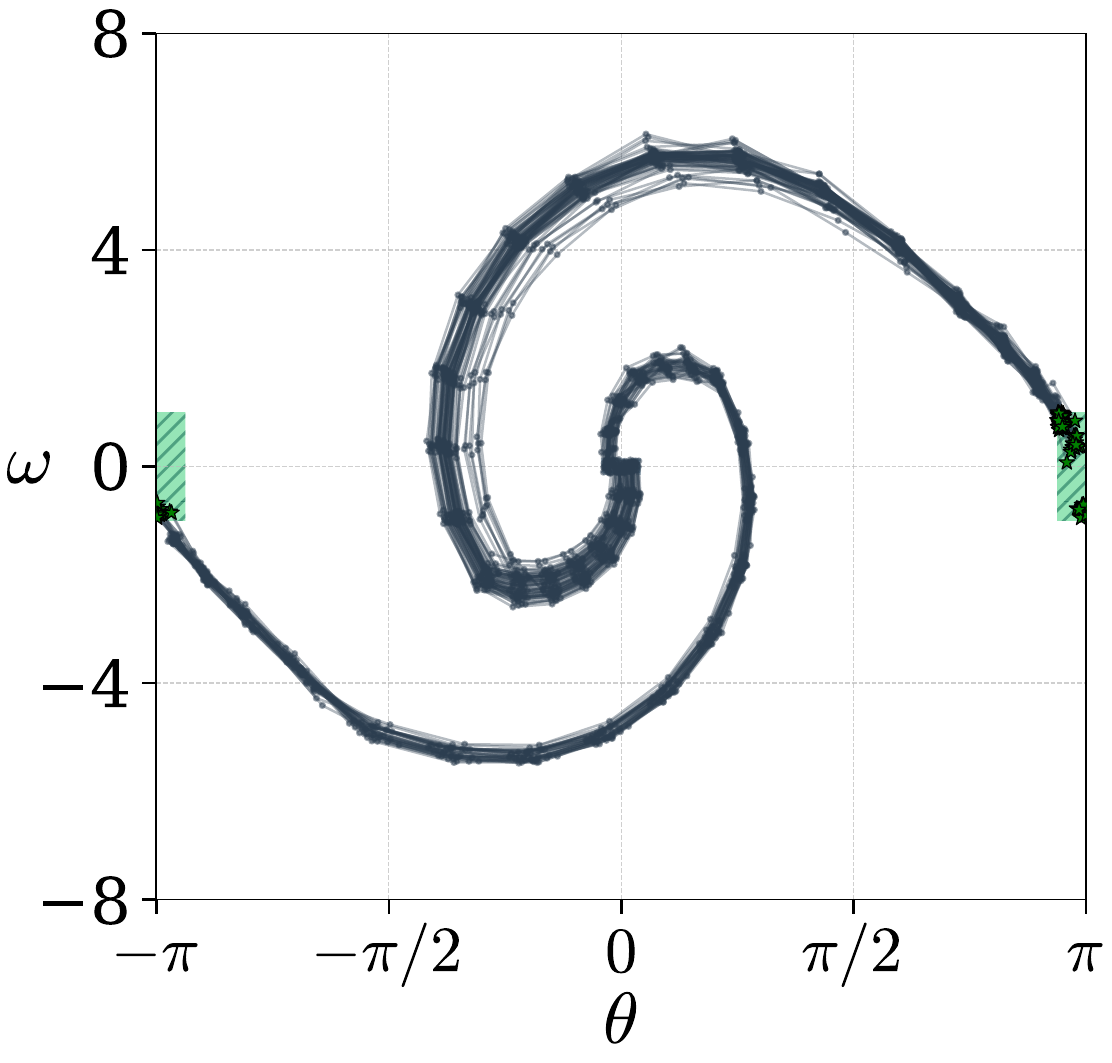}
\caption{Pendulum swing-up with Gaussian disturbance ($\sigma_1=\sigma_2=0.01$) using $500\times500$ regions and $\ntrain=\ntest=50\,000$. \textbf{(Left)} Certified lower bound on the satisfaction probability for each initial region. \textbf{(Right)} $100$ closed-loop trajectories.}
\label{fig:pendulum_gaussian}
\end{figure}

\begin{table}[t]
\centering
\small
\setlength{\tabcolsep}{4pt}
\begin{tabular*}{\columnwidth}{@{\extracolsep{\fill}}lrrr@{}}
\toprule
 & $250\times 250$ & $500\times 500$ & $750\times 750$ \\
$\ntrain=\ntest$ & ($\kappa\leq 10.68$) & ($\kappa\leq 3.86$) & ($\kappa\leq 2.51$) \\
\midrule
\multicolumn{4}{@{}l}{$\min_{\cell_{s_0}\subseteq\X_I}\underline{p}_{K^*(s_0)}$} \\
\cmidrule{1-1}
$25\,000$   & $68.95\%$ & $86.06\%$ & $89.06\%$ \\
$50\,000$   & $83.21\%$ & $92.59\%$ & $94.41\%$ \\
$100\,000$  & $90.63\%$ & $95.80\%$ & $96.82\%$ \\
$200\,000$  & $94.88\%$ & $97.72\%$ & $98.37\%$ \\
$500\,000$  & $97.34\%$ & $98.85\%$ & $99.18\%$ \\
\midrule
\multicolumn{4}{@{}l}{$\epsilon$ / $\epsilon'$ ($\times 10^{-3}$)} \\
\cmidrule{1-1}
$25\,000$   & $1.41$ / $15.09$ & $1.73$ / $6.68$ & $2.14$ / $5.37$ \\
$50\,000$   & $0.71$ / $7.55$ & $0.89$ / $3.44$ & $1.02$ / $2.56$ \\
$100\,000$  & $0.38$ / $4.06$ & $0.50$ / $1.92$ & $0.57$ / $1.44$ \\
$200\,000$  & $0.20$ / $2.17$ & $0.27$ / $1.03$ & $0.29$ / $0.73$ \\
$500\,000$  & $0.10$ / $1.12$ & $0.13$ / $0.52$ & $0.15$ / $0.37$ \\
\bottomrule
\end{tabular*}
\caption{Pendulum synthesis with Gaussian disturbance ($\bar{\epsilon}=10^{-5}$). Each run has confidence at least $1-\beta'=99.9\%$.}
\label{tab:pendulum_gaussian}
\end{table}

\smallskip
\noindent
\textbf{Results. }
Tables~\ref{tab:pendulum} and~\ref{tab:pendulum_gaussian} report the maximum design-time miscoverage bound $\epsilon$ (Theorem~\ref{thm:pac}), the closed-loop miscoverage bound $\epsilon'=\kappa\epsilon$ (Theorem~\ref{thm:corrected_bounds_bounded}), and the minimum certified lower bound on the satisfaction probability from Theorem~\ref{thm:synthesis} over all initial regions $\cell_{s_0}\subseteq\X_I$. These lower bounds assume uniform sampling within each initial region ($\kappa_0=1$). We report the upper bounds on $\kappa$ rounded upward to two decimal places. It took around four hours to run all 15 experiments in each table.

\smallskip
\noindent
\textbf{Uniform disturbance. }
With $M=100$ and maximum overlap $L\in\{15,45,78\}$, Proposition~\ref{prop:kappa_bounds}(i) gives the bounds on $\kappa$ in Table~\ref{tab:pendulum}. The lower bound over $\X_I$ increases from $89.87\%$ at the coarsest resolution with $25\,000$ samples per region--input pair to $99.62\%$ at the finest resolution with $500\,000$. Figure~\ref{fig:pendulum} shows the bounds and sample trajectories for $500\times500$ regions and $\ntrain=\ntest=50\,000$.

\smallskip
\noindent
\textbf{Gaussian disturbance. }
We compute the bounds on $\kappa$ in Table~\ref{tab:pendulum_gaussian} using Proposition~\ref{prop:kappa_bounds}(ii). The minimum certified lower bound increases with both partition resolution and sample size. Figure~\ref{fig:pendulum_gaussian} shows the Gaussian results for the same partition and sample size as Figure~\ref{fig:pendulum}. Appendix~\ref{sec:pendulum_plots} shows heatmaps for both disturbance models.

\filbreak
\section{Conclusion}
\label{sec:conclusion}
We presented our novel framework for data-driven controller synthesis for discrete-time stochastic dynamical systems. Crucially, we demonstrated that the stochasticity of the system itself smooths the closed-loop state distribution, enabling us to bridge design-time and deployment-time distributions and obtain rigorous closed-loop PAC guarantees without assuming linearity or Lipschitz continuity of the dynamics, or requiring closed-loop trajectories. We further demonstrated how these certified reachable sets can be used to construct finite two-player abstractions whose solutions provide correct-by-construction feedback controllers satisfying the specification. While we focused on reach-while-avoid specifications, our framework naturally extends to more general finite-horizon specifications, such as linear temporal logic over finite traces ($\mathrm{LTL}_f$). The main limitation of our current framework, similar to other data-driven formal methods, is the large number of observations required. Although our open-loop samples are simple to obtain, improving sample efficiency remains essential for scalability. In future work, we aim to reduce this sample complexity using compression methods, and to extend this core principle---exploiting the smoothing effect of system stochasticity---to non-additive disturbance settings.

\clearpage
\appendix

\section{Proof of Theorem~\ref{thm:corrected_bounds_bounded}}
\label{sec:thm2_proof}

\begin{proof}
We first establish a data-only event of probability at least $1-\beta'$ on which every empirical FRS has design-time miscoverage probability at most $\epsilon$, avoiding a union bound by conditioning on the training data. On this event, we convert each design-time PAC guarantee into an integral bound over its region, bound the one-step closed-loop miscoverage probability conditioned on any past trajectory (which fixes the nominal state and thus the shifted disturbance density), and finally take the expectation over past trajectories to obtain an unconditional guarantee holding simultaneously for all admissible controllers and time steps.

\smallskip
\noindent\emph{Step 1: Simultaneous design-time PAC guarantee.}
Let $\dataset^{\mathrm{train}}$ denote the collection of all training datasets. For each region--input pair $(\cell_i,\control)$, let $p_{i,\control} := \Prob_{X^+}\!\big(X^+ \notin \FRS_{\dataset}(\cell_i,\control) \mid \dataset^{\mathrm{train}}\big)$ denote the true design-time miscoverage probability of the empirical FRS, and define the event
\[
  \mathcal{A} := \bigl\{\forall i\in\{1,\dots,N\},\ \forall \control\in\U : p_{i,\control} \leq \epsilon\bigr\}.
\]
Conditioned on $\dataset^{\mathrm{train}}$, every empirical FRS---and hence every $p_{i,\control}$---is fixed. Let $(i^*,\control^*)\in\arg\max_{i,\control} p_{i,\control}$ (breaking ties deterministically). Since $(i^*,\control^*)$ depends only on $\dataset^{\mathrm{train}}$, Assumption~\ref{ass:sampling} implies that $\dataset^{\mathrm{test}}(\cell_{i^*},\control^*)$ remains i.i.d.\ conditioned on $\dataset^{\mathrm{train}}$. Applying Eq.~(\ref{eq:tail}) (Theorem~\ref{thm:pac}) to $(\cell_{i^*},\control^*)$ conditioned on $\dataset^{\mathrm{train}}$ gives
\begin{align*}
  \Prob_{\dataset}\!\bigl(\mathcal{A} \mid \dataset^{\mathrm{train}}\bigr)
  &= \Prob_{\dataset}\!\bigl(p_{i^*,\control^*} \leq \epsilon \mid \dataset^{\mathrm{train}}\bigr) \\
  &\geq \Prob_{\dataset}\!\bigl(p_{i^*,\control^*} \leq \epsilon_{i^*,\control^*} \mid \dataset^{\mathrm{train}}\bigr) \\
  &\geq 1 - \beta_{i^*,\control^*} \geq 1 - \beta'.
\end{align*}
Taking expectation over $\dataset^{\mathrm{train}}$ gives $\Prob_{\dataset}(\mathcal{A}) \geq 1-\beta'$. Crucially, $\mathcal{A}$ depends only on the dataset $\dataset$ and not on the controller $\policy$ or time step $t$. Therefore, fixing an arbitrary dataset realization $\observeddata \in \mathcal{A}$ and proving $\Prob^\policy_{\observeddata}(E_t) \leq \epsilon'$ for every admissible $\policy$ and $t \in \N$ gives a guarantee that holds simultaneously for all $\policy$ and $t$.

\smallskip
\noindent\emph{Step 2: Converting the uniform-sampling bound into an integral bound.}
Fix any $\observeddata \in \mathcal{A}$. For each $(\cell_i,\control)$ and $\x \in \cell_i$, let $q_{i,\control}(\x) := \Prob_{W}(\dynamics(\x,\control)+W\notin \FRS_{\observeddata}(\cell_i,\control))$ denote the one-step miscoverage probability starting from $\x$ under input $\control$, where $W \sim \disturbancedensity$ is a new disturbance realization. At design time, $X \sim \unif(\cell_i)$ has density $\density{\unif(\cell_i)}(\x) = 1/\vol(\cell_i)$ on $\cell_i$, so the design-time miscoverage probability is
\begin{align*}
  &\Prob_{X^+}\!\big(X^+ \notin \FRS_{\observeddata}(\cell_i,\control) \mid \dataset = \observeddata\big) \\
  &\quad= \frac{1}{\vol(\cell_i)} \int_{\cell_i} q_{i,\control}(\x)\, d\x.
\end{align*}
Since $\observeddata \in \mathcal{A}$, this probability is at most $\epsilon$. Multiplying both sides by $\vol(\cell_i)$ gives
\begin{equation}
\label{eq:integral_bound}
  \int_{\cell_i} q_{i,\control}(\x)\, d\x \leq \vol(\cell_i)\,\epsilon.
\end{equation}
Intuitively, this bounds the total volume-weighted risk of states in $\cell_i$ that can transition outside the empirical FRS.

\smallskip
\noindent\emph{Step 3: Bounding the miscoverage probability given the past trajectory.}
Now fix any admissible controller $\policy$ and time step $t \in \N$, and condition on the past trajectory $Z_{t-1}:=(X_0, \dots, X_{t-1})$. For this fixed past, admissibility gives a single input $\control_i\in\U$ for all states within each region $\cell_i$. We consider two cases:
\begin{itemize}
  \item If $X_{t-1} \in \X_{\out}$, then $X_t = X_{t-1} \in \X_{\out}$ because $\X_{\out}$ is absorbing. Thus $X_t$ cannot lie in any $\cell_i$, so $E_t$ cannot occur and $\Prob^\policy_{\observeddata}(E_t \mid Z_{t-1}) = 0 \leq \epsilon'$.
  \item If $X_{t-1} \in \X$, then $Z_{t-1}$ fixes $U_{t-1} = \policy(Z_{t-1})$ and hence the nominal state $\hat{\x} := \dynamics(X_{t-1}, U_{t-1}) \in \R^d$, giving $X_t = \hat{\x} + W_{t-1}$. Because $Z_{t-1}$ depends only on $X_0$ and $W_0, \dots, W_{t-2}$ for fixed data and controller, Assumption~\ref{ass:samples} implies that $W_{t-1}$ is independent of $Z_{t-1}$ and $\observeddata$, so $X_t \mid Z_{t-1}$ has the shifted density $\disturbancedensity(\x - \hat{\x})$. Moreover, whenever $X_t = \x \in \cell_i$, the controller applies $U_t = \control_i$, and $W_t$ is independent of $(Z_{t-1}, X_t, \observeddata)$, so the probability of missing $\FRS_{\observeddata}(\cell_i,\control_i)$ given $Z_{t-1}$ and $X_t = \x \in \cell_i$ is $q_{i,\control_i}(\x)$.
\end{itemize}
Since $\cell_1, \dots, \cell_{N}$ are disjoint (and $E_t$ cannot occur if $X_t \in \X_{\out}$), applying $\disturbancedensity(\x - \hat{\x}) \leq M_i(\hat{\x})$ almost everywhere and Eq.~\eqref{eq:integral_bound} gives, in the case $X_{t-1} \in \X$,
\begin{align*}
  \Prob^\policy_{\observeddata}(E_t \mid Z_{t-1})
  &= \sum_{i=1}^{N} \int_{\cell_i} \disturbancedensity(\x - \hat{\x})\, q_{i,\control_i}(\x)\, d\x \\
  &\leq \sum_{i=1}^{N} M_i(\hat{\x}) \int_{\cell_i} q_{i,\control_i}(\x)\, d\x \\
  &\leq \epsilon\sum_{i=1}^{N} \vol(\cell_i)\, M_i(\hat{\x}).
\end{align*}
Intuitively, each term $\vol(\cell_i) M_i(\hat{\x}) \epsilon = \frac{M_i(\hat{\x})}{1/\vol(\cell_i)}\,\epsilon$ scales the design-time miscoverage bound $\epsilon$ by the worst-case ratio between the deployment density $\disturbancedensity(\x-\hat{\x})$ and the uniform design-time density $1/\vol(\cell_i)$ on $\cell_i$. Taking the supremum over all $\hat{\x}\in\R^d$ gives $\Prob^\policy_{\observeddata}(E_t \mid Z_{t-1}) \leq \epsilon'$ in both cases.

\smallskip
\noindent\emph{Step 4: Removing the conditioning.}
Since $\epsilon'$ is fixed for the given data $\observeddata$, the law of total expectation gives
\[
  \Prob^\policy_{\observeddata}(E_t)
  = \mathbb{E}^\policy_{\observeddata}\!\left[\Prob^\policy_{\observeddata}(E_t \mid Z_{t-1})\right]
  \leq \epsilon'.
\]
This step requires no density for the nominal state $\hat{X}_t$. Because $\observeddata \in \mathcal{A}$ was arbitrary and $\mathcal{A}$ is independent of $\policy$ and $t$, the theorem follows.
\end{proof}

\section{Proof of Proposition~\ref{prop:kappa_bounds}}
\label{sec:bound_remarks}

By Theorem~\ref{thm:corrected_bounds_bounded}, it suffices to bound the sum defining $\kappa$ uniformly over all shifts $\hat{\x}\in\R^d$. Since $M_i(\hat{\x})\leq M$ for every region,
\[
  \sum_{i=1}^{N}\vol(\cell_i)M_i(\hat{\x})
  \leq M\sum_{i=1}^{N}\vol(\cell_i).
\]

\smallskip
\noindent\textbf{(i) Limited overlap.}
At most $L$ regions overlap the shifted support in positive volume. For all others, $M_i(\hat{\x})=0$. Bounding the nonzero peaks by $M$ and taking the $L$ largest values of $\vol(\cell_i)$ gives
\[
  \kappa\leq M\sum_{i\in I_L}\vol(\cell_i)
  \leq ML\max_i\vol(\cell_i).
\]

\smallskip
\noindent\textbf{(ii) Independent Gaussian components.}
Because the components of $W_t$ are independent, the essential supremum of the shifted density on each hyperrectangle $\cell_i$ equals the product of its marginal essential suprema along each coordinate. The sum of $\vol(\cell_i)M_i(\hat{\x})$ over all regions of the regular partition of $\R^d$ therefore factors into a product of one-dimensional sums. Restricting the sum to $\X$ can only decrease it.

For a single coordinate, partition $\R$ into intervals of width $h$ with endpoints in $h\mathbb Z$ without loss of generality. Let $z$ be the shifted mean and $\phi_\sigma$ the centered Gaussian density with standard deviation $\sigma$. The interval containing $z$ has peak $\phi_\sigma(0)$. On every other interval, the essential supremum equals the density at the endpoint closest to $z$. Summing over all intervals gives
\[
  h\phi_\sigma(0)+h\sum_{k\in\mathbb Z}\phi_\sigma(kh-z).
\]
By the Poisson summation formula, the second term equals
\[
  1+2\sum_{n=1}^\infty e^{-2\pi^2 n^2\sigma^2/h^2}\cos(2\pi nz/h),
\]
which is maximized at $z=0$, giving a one-dimensional bound of $2h\sum_{k=0}^\infty\phi_\sigma(kh) = \sqrt{\frac{2}{\pi}}\frac{h}{\sigma}\sum_{k=0}^\infty e^{-k^2h^2/(2\sigma^2)}$.

\smallskip
\noindent\textbf{(iii) Independent unimodal components.}
As in~(ii), independence lets us factor the sum over all regions of $\R^d$ into a product of one-dimensional sums. For coordinate $j$, let $g$ be the shifted density of $W_j$, and define the piecewise-constant upper envelope $r$ taking the value $\operatorname*{ess\,sup}_{x\in I} g(x)$ on each partition interval $I$ of width $h_j$. The one-dimensional sum then equals $\int_{\R} r(x)\,dx$.

For any level $t\in(0,m_j)$, unimodality implies that the superlevel set $\{x\in\R : g(x)>t\}$ is a single interval up to a set of measure zero. A partition interval $I$ satisfies $r > t$ on $I$ only if it intersects this superlevel set in positive length, so $\{x\in\R : r(x)>t\}$ extends $\{x\in\R : g(x)>t\}$ by at most $h_j$ at each endpoint. Integrating the length bound over $t\in(0,m_j)$ gives
\[
  \int_{\R} r(x)\,dx \leq \int_{\R} g(x)\,dx + 2h_j m_j = 1 + 2h_j m_j.
\]
Taking the product over $j=1,\dots,d$ and restricting the sum to regions in $\X$ gives $\sum_{i=1}^{N}\vol(\cell_i)M_i(\hat{\x}) \leq \prod_{j=1}^d(1+2h_j m_j)$ for all $\hat{\x}\in\R^d$, establishing~(iii).

\section{Effect of the Disturbance Distribution}
\label{sec:design_choices}

We compare the three upper bounds on the penalty factor $\kappa$ from Proposition~\ref{prop:kappa_bounds} across commonly used distributions on a four-dimensional example with i.i.d.\ unit-variance disturbance and equal region widths $h_j$. For bounded-support densities of width $w$ and peak $m$ per coordinate, Part~(i) gives $\kappa \leq \bigl(m h_j (\lceil w/h_j\rceil + 1)\bigr)^4$; for Gaussian disturbances, Part~(ii) gives the series bound; and for all unimodal densities, Part~(iii) gives $\kappa \leq (1+2h_j m_j)^4$.

\smallskip
\begingroup
\small
\renewcommand{\arraystretch}{0.94}
\setlength{\tabcolsep}{2pt}
\noindent\begin{tabular*}{\columnwidth}{@{\extracolsep{\fill}}lrrrr@{}}
\toprule
Distribution & $h_j=1$ & $h_j=0.5$ & $h_j=0.25$ & $h_j=0.125$\\
\midrule
\multicolumn{5}{@{}l}{\emph{Proposition~\ref{prop:kappa_bounds}(i): bounded support}}\\
Uniform              & $4.34$  & $1.78$  & $1.37$  & $1.20$\\
\midrule
\multicolumn{5}{@{}l}{\emph{Proposition~\ref{prop:kappa_bounds}(ii): independent Gaussian}}\\
Gaussian             & $3.83$  & $2.07$  & $1.46$  & $1.21$\\
\midrule
\multicolumn{5}{@{}l}{\emph{Proposition~\ref{prop:kappa_bounds}(iii): independent unimodal}}\\
Uniform              & $6.19$  & $2.76$  & $1.71$  & $1.32$\\
Truncated Gaussian   & $10.25$ & $3.78$  & $2.06$  & $1.46$\\
Gaussian             & $10.45$ & $3.83$  & $2.07$  & $1.46$\\
Symmetric triangular & $10.89$ & $3.93$  & $2.10$  & $1.48$\\
Logistic             & $13.22$ & $4.46$  & $2.26$  & $1.54$\\
Laplace              & $33.97$ & $8.49$  & $3.36$  & $1.92$\\
Exponential          & $81.00$ & $16.00$ & $5.06$  & $2.44$\\
\bottomrule
\end{tabular*}\par
\endgroup
\smallskip
\noindent
We truncate the Gaussian at $\pm3$ standard deviations before rescaling to unit variance. Part~(i) is tightest for uniform disturbances (where the density is flat and the bound converges to $1$), whereas for non-uniform bounded-support densities it plateaus above $1$ as $h_j\to 0$ because every overlapping region is bounded by the global peak $M$. Part~(ii) is substantially tighter than Part~(iii) for Gaussian disturbances, matching Part~(iii) at half the region width. In all cases, refining the partition drives the penalty factor close to $1$ for all distributions.

\section{Proofs of Theorems~\ref{thm:finite_convergence} and~\ref{thm:synthesis}}
\label{sec:synthesis_proof}

\noindent\textbf{Proof of Theorem~\ref{thm:finite_convergence}.}
We prove by induction on $k$ that $K^{(k)}(s)$ equals the shortest winning horizon from $s$ whenever it is at most $k$, and $\infty$ otherwise. At $k=0$, only states in $S_T$ win in zero steps, matching the initialization $K^{(0)}$. Assuming the claim holds at iteration $k$, a nonterminal state $s \notin S_T \cup S_U$ can reach $S_T$ while avoiding $S_U$ in at most $k+1$ steps if and only if there exists an input $\control \in \U$ such that every successor $s' \in \mathcal{T}(s,\control)$ wins within $k$ steps; taking the minimum over $\control$ of $1 + \max_{s' \in \mathcal{T}(s,\control)} K^{(k)}(s')$ therefore gives the shortest winning horizon up to $k+1$. Once a state attains a finite value, that value remains unchanged in all subsequent iterations. Consequently, every iteration that modifies $K^{(k)}$ assigns a finite value to at least one previously non-winning state, so the sequence must terminate in at most $N$ iterations.

\smallskip
\noindent\textbf{Proof of Theorem~\ref{thm:synthesis}.}
Fix a dataset realization $\observeddata \in \mathcal{A}$ and let $H = K^*(s_0)$. When $H = \infty$, the lower bound $\underline{p}_\infty = 0$ holds trivially, so we assume $H < \infty$. For any nonterminal state $s$ with $0 < K^*(s) < \infty$, the choice of $\tilde{\policy}(s)$ ensures that
\[
  K^*(s') \leq K^*(s) - 1
  \quad\text{for all } s' \in \mathcal{T}(s,\tilde{\policy}(s)).
\]
Whenever a transition is covered by the empirical FRS, the abstract state moves along a game edge in $\mathcal{T}$ and strictly decreases $K^*$. Because unsafe states in $S_U$ have $K^*(s) = \infty$, any trajectory with no miscoverage during the first $H$ steps must reach $\XTarget$ within $H$ steps without entering $\XUnsafe$.

To bound the probability of this event, define $A_k = \bigcap_{t=0}^{k-1} E_t^c$ and $p_k = \Prob^\policy_{\observeddata}(A_k)$ for $k \geq 0$ (with $p_0 = 1$). At $t=0$, using $\|\density{X_0}\|_\infty \leq M_0$ together with Eq.~\eqref{eq:integral_bound} gives
\[
  \Prob^\policy_{\observeddata}(E_0)
  \leq M_0 \int_{\cell_{s_0}} q_{s_0,\tilde{\policy}(s_0)}(\x)\,d\x
  \leq \kappa_0\epsilon,
\]
and hence $p_1 = 1 - \Prob^\policy_{\observeddata}(E_0) \geq \max\{0,\,1-\kappa_0\epsilon\} = \underline{p}_1$. For any $k \geq 1$, the event $A_{k-1}$ is determined by the past trajectory $Z_{k-1}$. Since $A_k \subseteq A_{k-1}$, conditioning on $Z_{k-1}$ and applying Step~3 in the proof of Theorem~\ref{thm:corrected_bounds_bounded} gives
\[
  p_k - p_{k+1} = \Prob^\policy_{\observeddata}(A_k \cap E_k)
  \leq \Prob^\policy_{\observeddata}(A_{k-1} \cap E_k)
  \leq \epsilon' p_{k-1}.
\]
If $\underline{p}_H = 0$, the inequality $p_H \geq \underline{p}_H$ is immediate. Otherwise $\underline{p}_H > 0$, which implies $\underline{p}_k > 0$ for all $0 \leq k \leq H$ since the sequence is nonincreasing. Defining $r_k = p_k/\underline{p}_k$, we have $r_1 \geq r_0 = 1$. Whenever $r_k \geq r_{k-1}$ for some $1 \leq k < H$, it follows that
\[
  p_{k+1} \geq p_k - \epsilon' p_{k-1}
  \geq r_k(\underline{p}_k - \epsilon'\underline{p}_{k-1})
  = r_k\underline{p}_{k+1},
\]
so $r_{k+1} \geq r_k$. By induction, $r_H \geq 1$, which means $p_H \geq \underline{p}_H$. Since this holds for every $\observeddata \in \mathcal{A}$ and $\Prob_{\dataset}(\mathcal{A}) \geq 1-\beta'$, the theorem follows.

\smallskip
\noindent\textbf{Remark.}
For $H \geq 1$, a direct union bound over the first step and the remaining $H-1$ closed-loop steps bounds the probability of at least one miscoverage by $\kappa_0\epsilon + (H-1)\epsilon'$. Because $\underline{p}_{k-1} \leq 1$ for every $k \geq 1$, the resulting lower bound $\max\{0,\,1-\kappa_0\epsilon-(H-1)\epsilon'\}$ never exceeds $\underline{p}_H$ from Theorem~\ref{thm:synthesis}. The two coincide for $H \in \{1,2\}$, while Theorem~\ref{thm:synthesis} is strictly tighter for $H \geq 3$ whenever $\underline{p}_H > 0$.

\section{Distribution Shift in Closed Loop}
\label{sec:shift_evaluation}

Feedback increases the miscoverage probability from $5\%$ to $50\%$ in the following example. For the empirical FRSs specified below, the bounds in Theorem~\ref{thm:corrected_bounds_bounded} and Proposition~\ref{prop:kappa_bounds}(i) are tight as $\ntest\to\infty$.

\smallskip
\noindent\textbf{System and controller.}
Partition $\X=[0,3)$ into
\[
  \cell_1=[0,1),\quad \cell_2=[1,2),\quad \cell_3=[2,3).
\]
Consider $X_{t+1}=\dynamics(X_t,U_t)+W_t$ with i.i.d.\ $W_t\sim\unif([0,0.2])$ and $\U=\{0,1\}$. Let
\[
  \dynamics(\x,0)=0.9,\qquad
  \dynamics(\x,1)=\max\{0,1-2|\x-1|\}.
\]
The memoryless controller applies input $0$ in $\cell_3$ and input $1$ in $\cell_1\cup\cell_2$.

\smallskip
\noindent\textbf{Design time.}
For each $i\in\{1,2,3\}$, assume that the empirical FRSs are
\[
  \FRS_{\observeddata}(\cell_i,\control)=
  \begin{cases}
    \cell_1\cup\cell_2, & \control=0,\\
    \cell_1, & \control=1.
  \end{cases}
\]
Under input $1$, a successor lies outside $\cell_1$ exactly when it reaches or exceeds $1$. The probability of this event at state $\x$ is
\[
  q(\x)=\Prob(W\geq 2|\x-1|)=\max\{0,1-10|\x-1|\}.
\]
For uniform sampling in either $\cell_1$ or $\cell_2$, symmetry gives
\[
  \int_{\cell_i}q(\x)\,d\x
  =\int_0^{0.1}(1-10z)\,dz=0.05,\qquad i=1,2.
\]
All other region--input pairs have zero miscoverage. Input $1$ maps $\cell_3$ into $\cell_1$, and input $0$ maps every region into $\cell_1\cup\cell_2$.

\smallskip
\noindent\textbf{Deployment.}
Start uniformly in $\cell_3$. Then $U_0=0$ gives $X_1=0.9+W_0\sim\unif([0.9,1.1])$. The controller applies $U_1=1$ on both sides of the region boundary. The interval $[0.9,1.1]$ contains all states where $q$ is positive, so
\[
  \Prob^\policy_{\observeddata}(E_1)
  =5\int_{0.9}^{1.1}q(\x)\,d\x
  =5(0.05+0.05)=0.5.
\]

\noindent\textbf{Tightness of the correction.}
A shifted disturbance interval overlaps at most two unit regions in positive length. At $\hat{\x}=0.9$, both local peaks equal $5$, so
\[
  \kappa=\sup_{\hat{\x}\in\R}\sum_{i=1}^3\vol(\cell_i)M_i(\hat{\x})
  =5+5=ML=10.
\]
By Remark~\ref{rem:frs_convergence}, $\epsilon\to0.05$ almost surely as $\ntest\to\infty$ for these FRSs. Hence
\[
  \epsilon'=\kappa\epsilon=10\epsilon\longrightarrow
  0.5=\Prob^\policy_{\observeddata}(E_1).
\]

\section{Periodic State Coordinates}
\label{sec:periodic}

In our benchmarks, the Dubins heading (Section~\ref{sec:dubins}) and the pendulum angle (Section~\ref{sec:pendulum}) are wrapped into $[-\pi,\pi)$ at both design and deployment time. We explain below why our main results still hold for any coordinate $j$ with period $T$. The same logic holds when multiple coordinates are periodic.

\smallskip
\noindent\textbf{Theorem~\ref{thm:corrected_bounds_bounded} (Wrapped Density).}
Wrapping coordinate $j$ folds the real line onto one period of length $T$. Thus, the wrapped state lands in a measurable set $B$ within one period if and only if the unwrapped state lands in one of the disjoint shifted copies $B + kT e_j$ ($k\in\mathbb Z$), where $e_j$ is the $j$th standard basis vector. Summing the unwrapped transition density over all periodic shifts gives the wrapped transition density for a fixed nominal next state $\hat{\x}$:
\[
  \tilde p_W(\x-\hat{\x})
  = \sum_{k\in\mathbb Z}\disturbancedensity(\x-\hat{\x}+kT e_j).
\]
Because wrapping is a deterministic map, design-time samples remain i.i.d., so Eq.~\eqref{eq:integral_bound} still holds for wrapped transitions. Whenever $\tilde p_W$ has a known finite upper bound, replacing $\disturbancedensity$ by $\tilde p_W$ in Step~3 of Appendix~\ref{sec:thm2_proof} gives the same closed-loop miscoverage bound in Theorem~\ref{thm:corrected_bounds_bounded} (and the same conditional bound used in Appendix~\ref{sec:synthesis_proof}).

\smallskip
\noindent\textbf{Proposition~\ref{prop:kappa_bounds}(i) (Bounded Support).}
Suppose one period of length $T$ is partitioned into $n$ intervals of width $h=T/n$. Before wrapping, an interval of length $w$ can overlap at most $\lceil w/h\rceil+1$ partition intervals in positive length. Wrapping maps those intervals onto the $n$ intervals of one period, so the wrapped support overlaps at most $\min\{n,\lceil w/h\rceil+1\}$ intervals. Moreover, when $w\leq T$, the shifted copies of the disturbance support do not overlap each other (except possibly at endpoints), so summing over $k\in\mathbb Z$ does not increase the peak density: $\|\tilde p_W\|_\infty = \|\disturbancedensity\|_\infty \leq M$.

\smallskip
\noindent\textbf{Proposition~\ref{prop:kappa_bounds}(ii) and (iii) (Gaussian and Unimodal Marginals).}
For a 1D marginal on the unwrapped line $\R$, Appendix~\ref{sec:bound_remarks} upper-bounds the shifted density on each partition interval of width $h=T/n$ by a piecewise-constant envelope $r(x)$ whose integral $\int_{\R} r(x)\,dx$ gives the 1D factor in Proposition~\ref{prop:kappa_bounds}(ii)--(iii). After wrapping, the marginal density is $\sum_{k\in\mathbb Z} \density{W_j}(x-\hat x_j+kT)$, which is upper-bounded on each interval by the wrapped envelope $\tilde r(x)=\sum_{k\in\mathbb Z} r(x+kT)$. Because $T=nh$ is an integer multiple of the interval width $h$, $\tilde r$ is still constant on each interval of the partition. Integrating $\tilde r$ over one period simply adds up the integrals of $r$ over all periods:
\[
  \int_{-T/2}^{T/2} \tilde r(x)\,dx = \int_{\R} r(x)\,dx.
\]
Hence, the wrapped 1D factor is no larger than the unwrapped one, so both bounds in Proposition~\ref{prop:kappa_bounds}(ii) and~(iii) remain valid without modification.

\onecolumn
\section{Pendulum Heatmaps}
\label{sec:pendulum_plots}

\subsection{Uniform Disturbance}
\noindent\begin{minipage}{\textwidth}
\captionsetup{type=figure}
\centering
\large
  \begin{tabular*}{\textwidth}{@{\extracolsep{\fill}}rccc@{}}
  \toprule
  $\ntrain=\ntest$ & $250\times250$ & $500\times500$ & $750\times750$ \\
  \midrule
  $25\,000$ &
    \raisebox{-.5\height}{\includegraphics[width=0.24\textwidth]{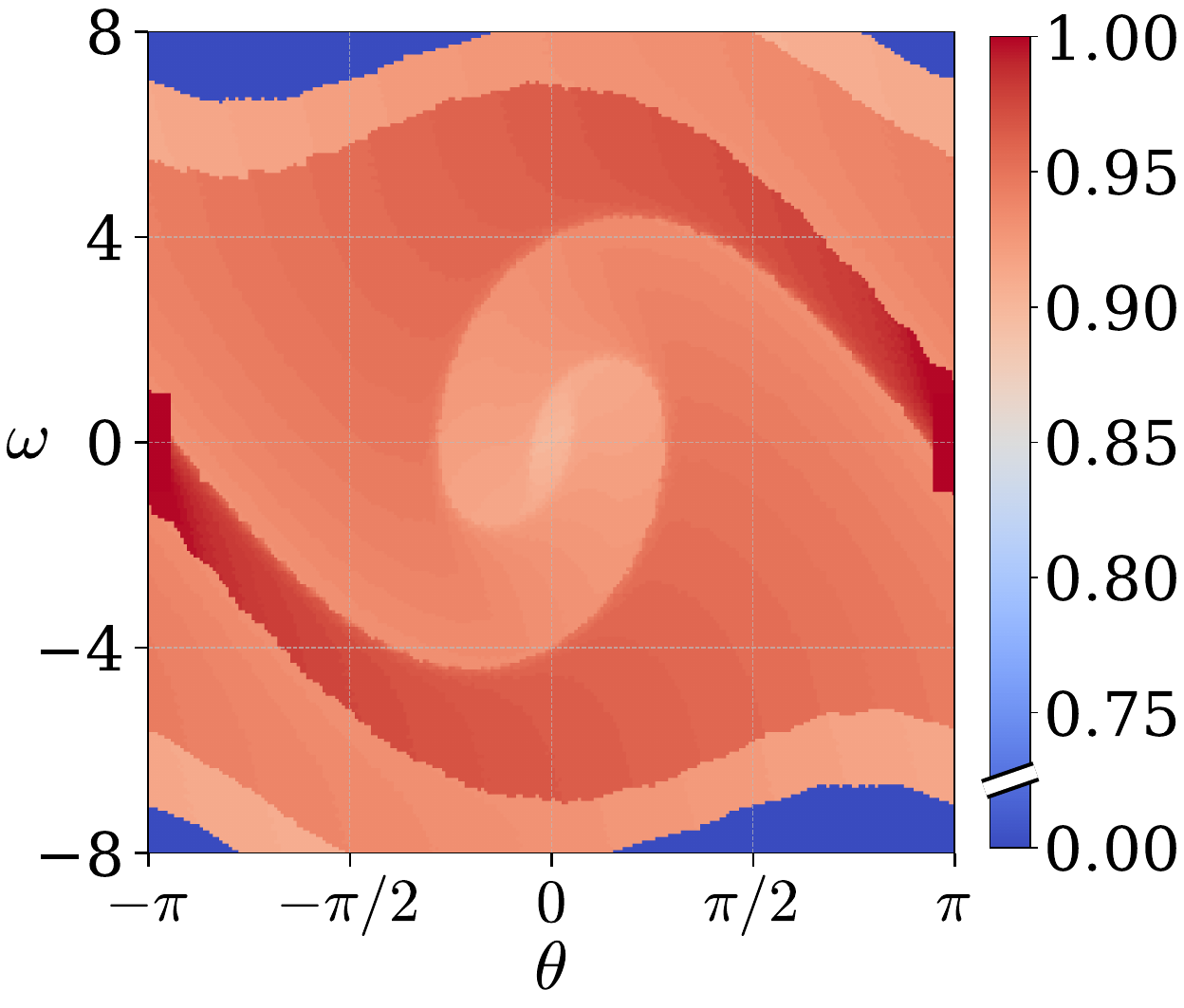}} &
    \raisebox{-.5\height}{\includegraphics[width=0.24\textwidth]{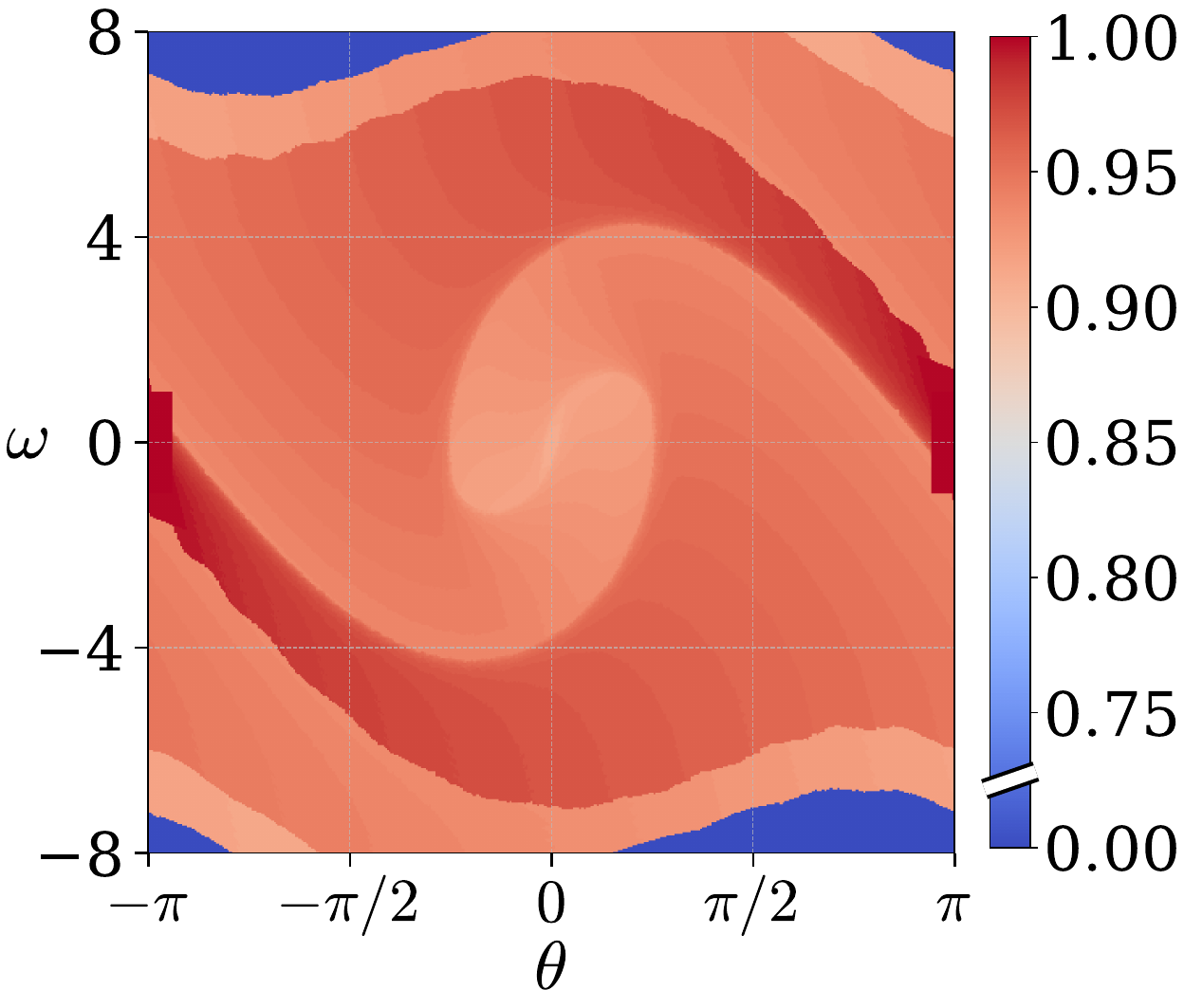}} &
    \raisebox{-.5\height}{\includegraphics[width=0.24\textwidth]{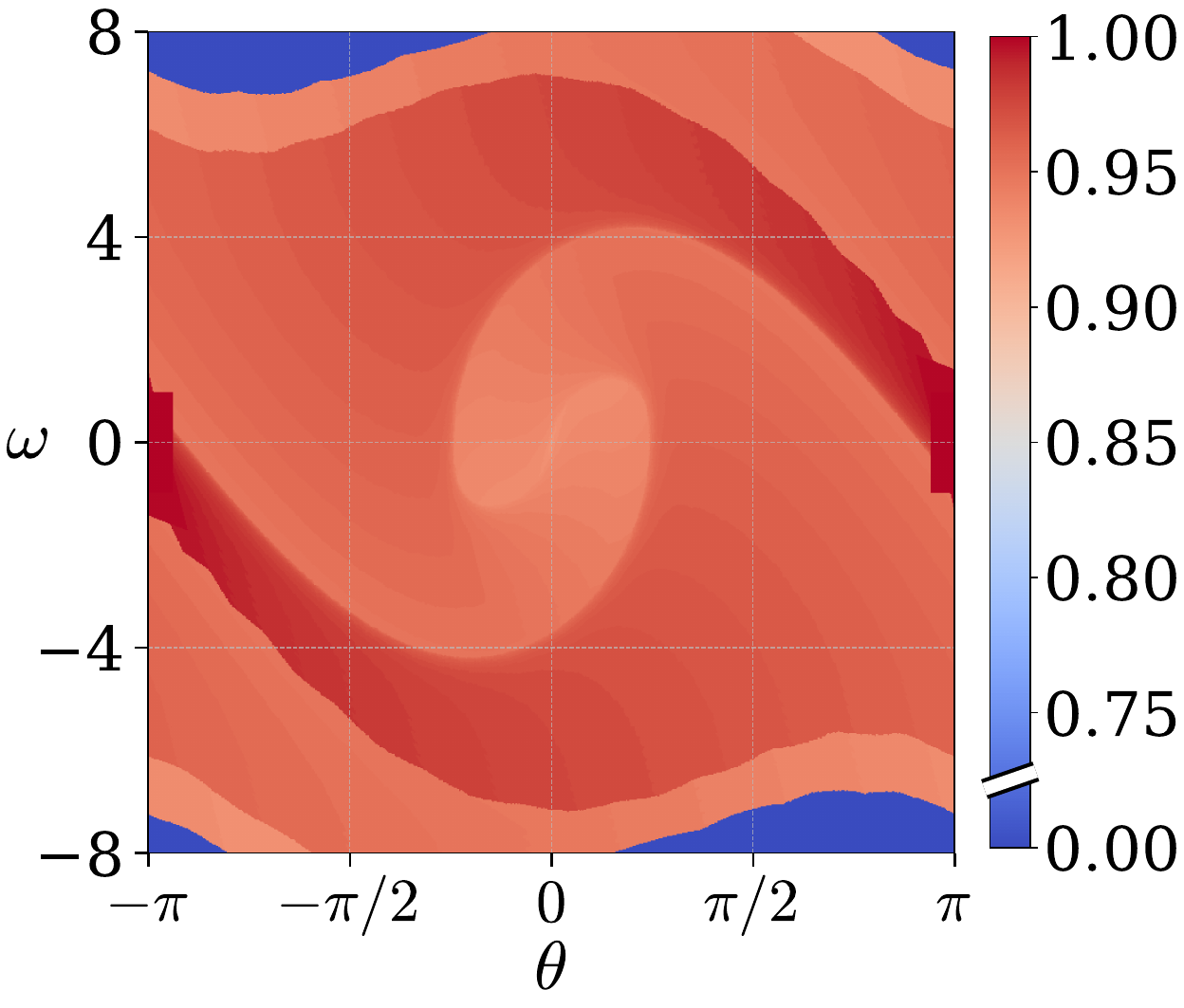}} \\[4pt]
  $50\,000$ &
    \raisebox{-.5\height}{\includegraphics[width=0.24\textwidth]{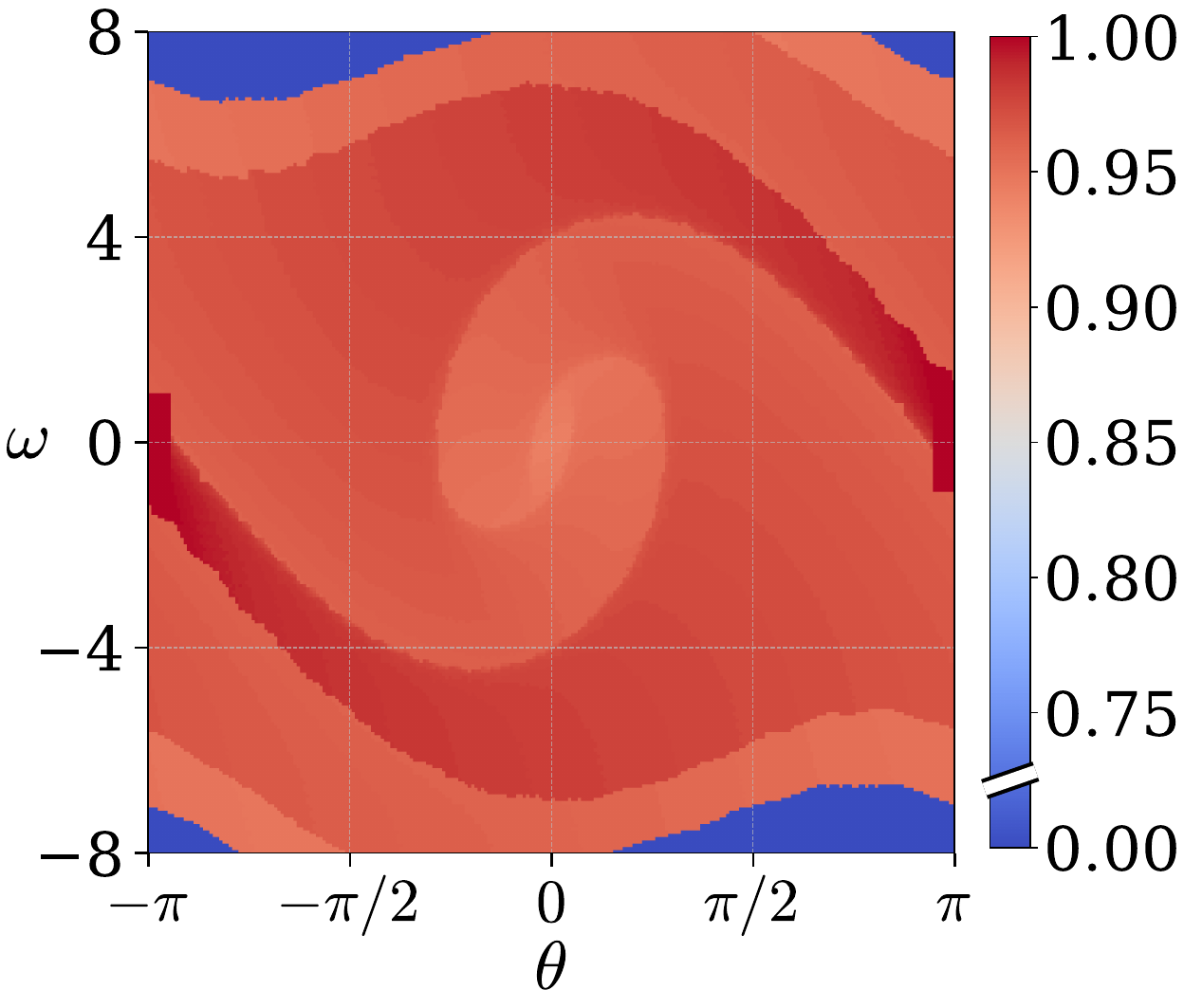}} &
    \raisebox{-.5\height}{\includegraphics[width=0.24\textwidth]{images/pendulum/heatmaps_500_50000.pdf}} &
    \raisebox{-.5\height}{\includegraphics[width=0.24\textwidth]{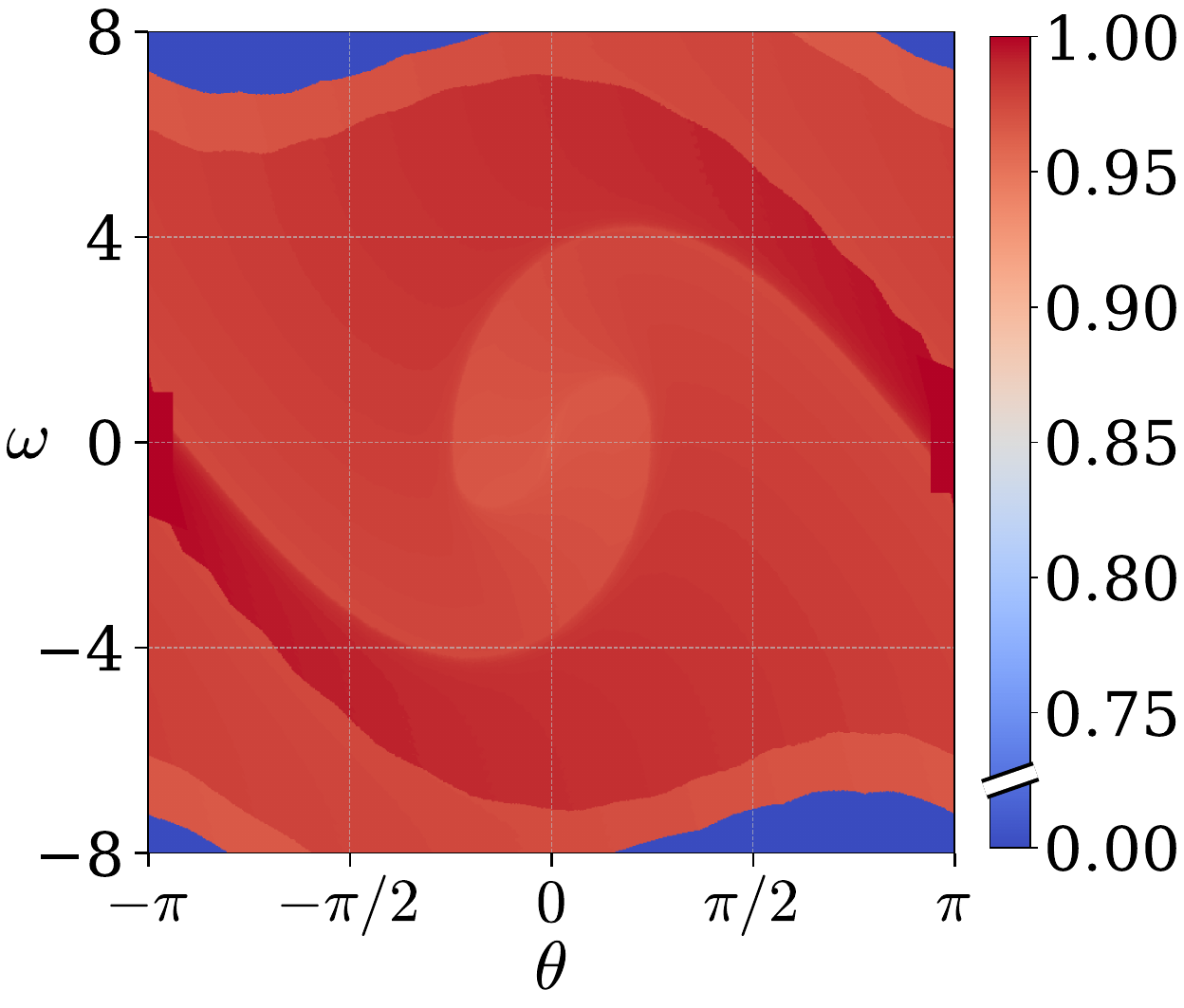}} \\[4pt]
  $100\,000$ &
    \raisebox{-.5\height}{\includegraphics[width=0.24\textwidth]{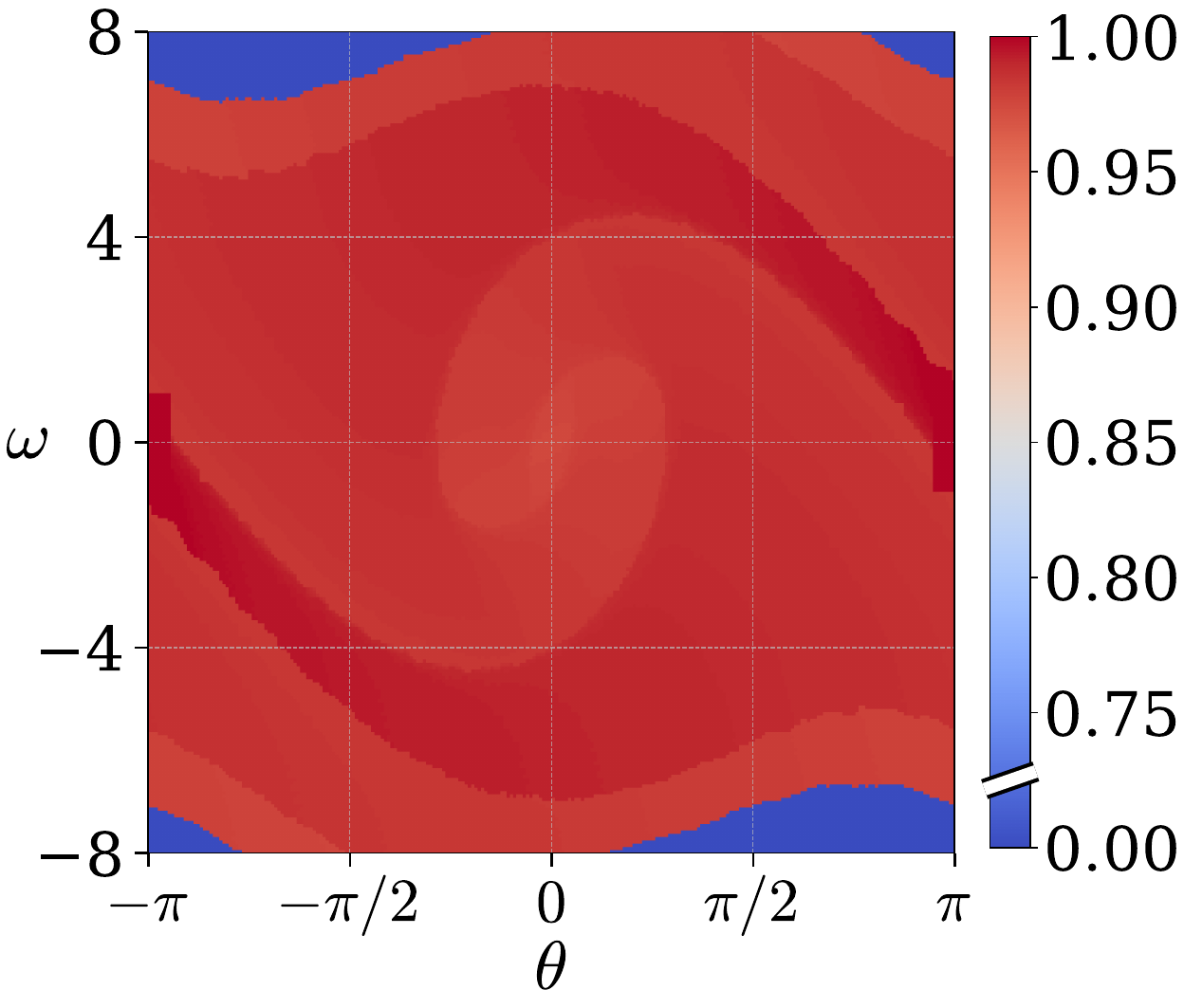}} &
    \raisebox{-.5\height}{\includegraphics[width=0.24\textwidth]{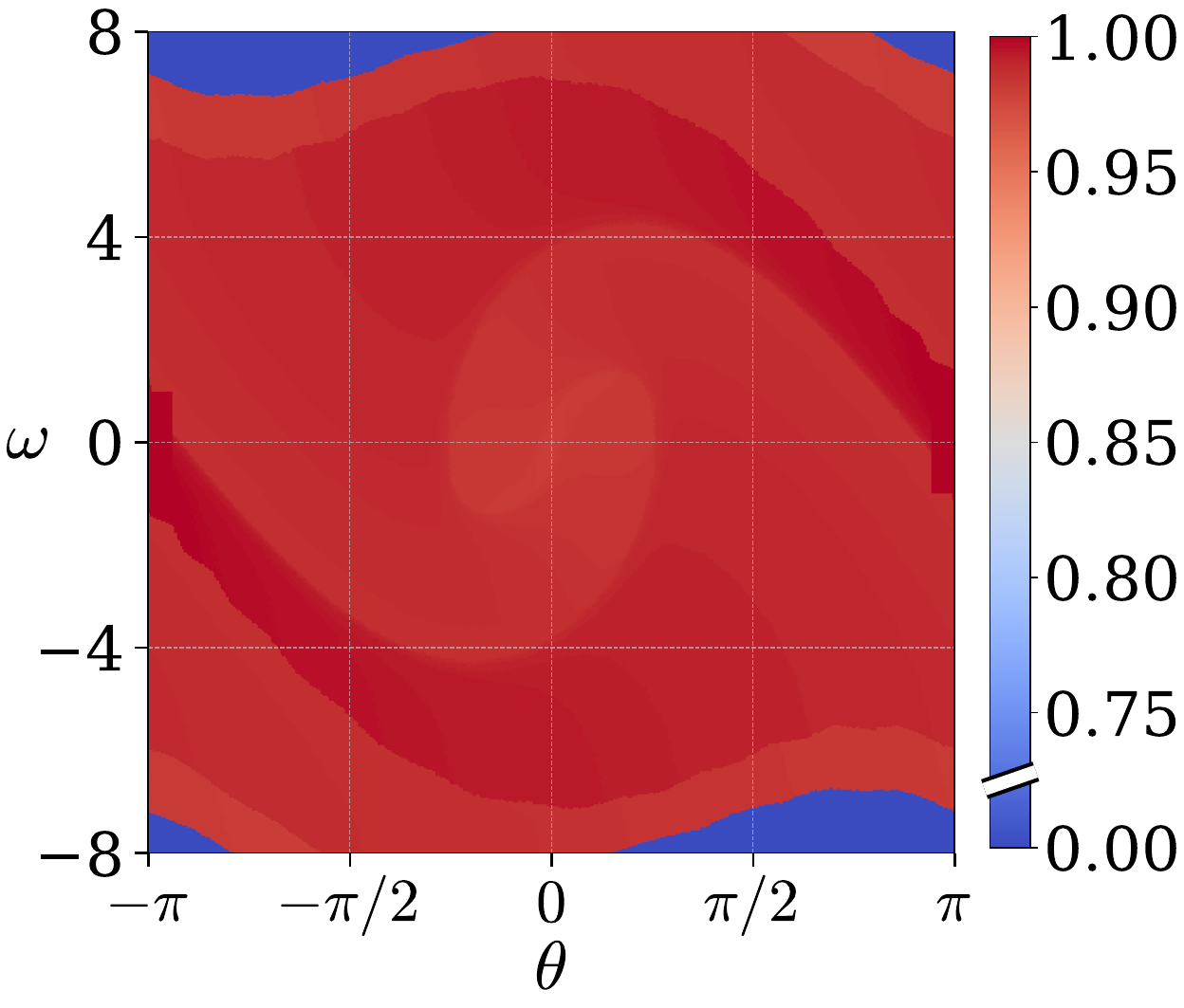}} &
    \raisebox{-.5\height}{\includegraphics[width=0.24\textwidth]{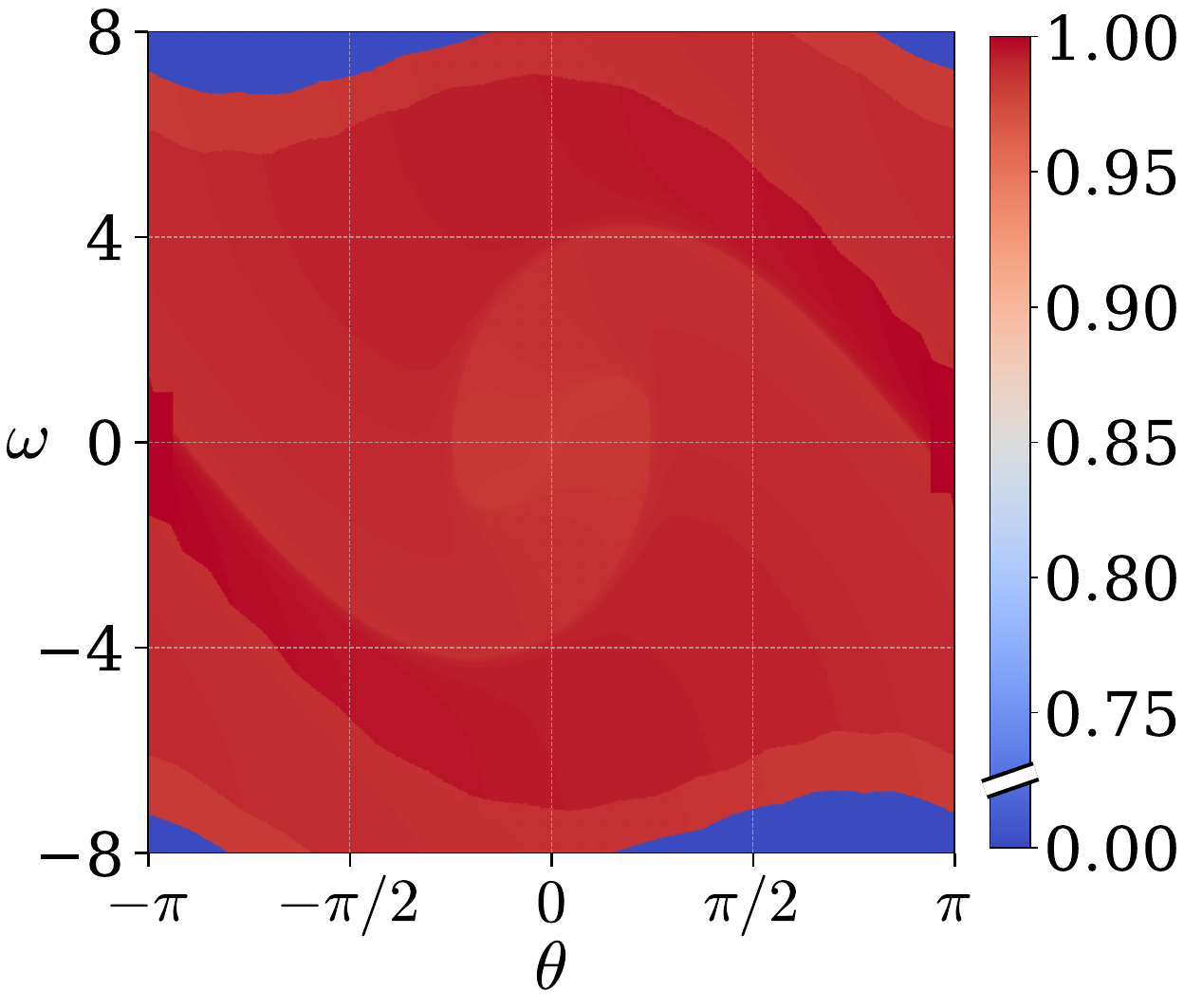}} \\[4pt]
  $200\,000$ &
    \raisebox{-.5\height}{\includegraphics[width=0.24\textwidth]{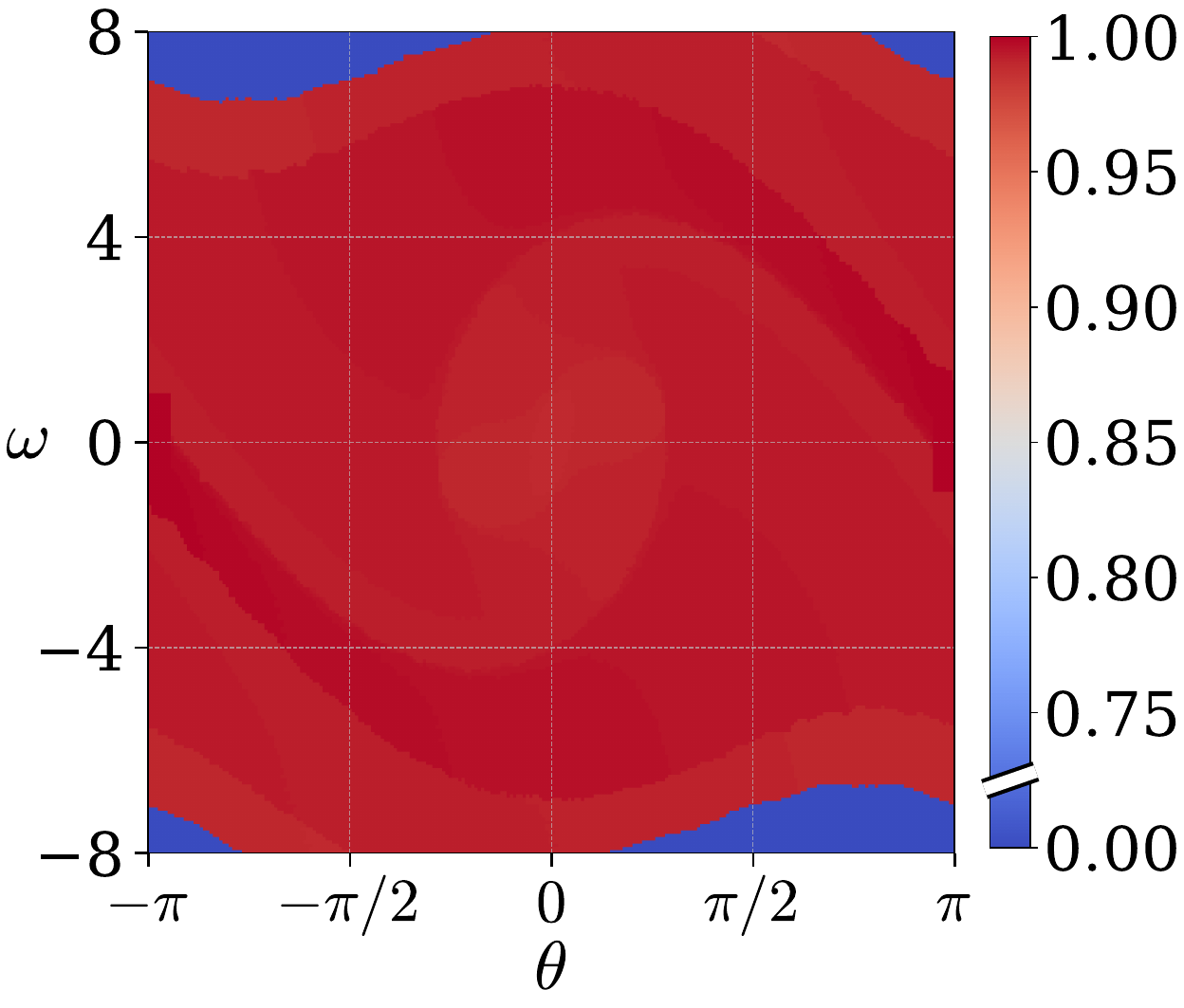}} &
    \raisebox{-.5\height}{\includegraphics[width=0.24\textwidth]{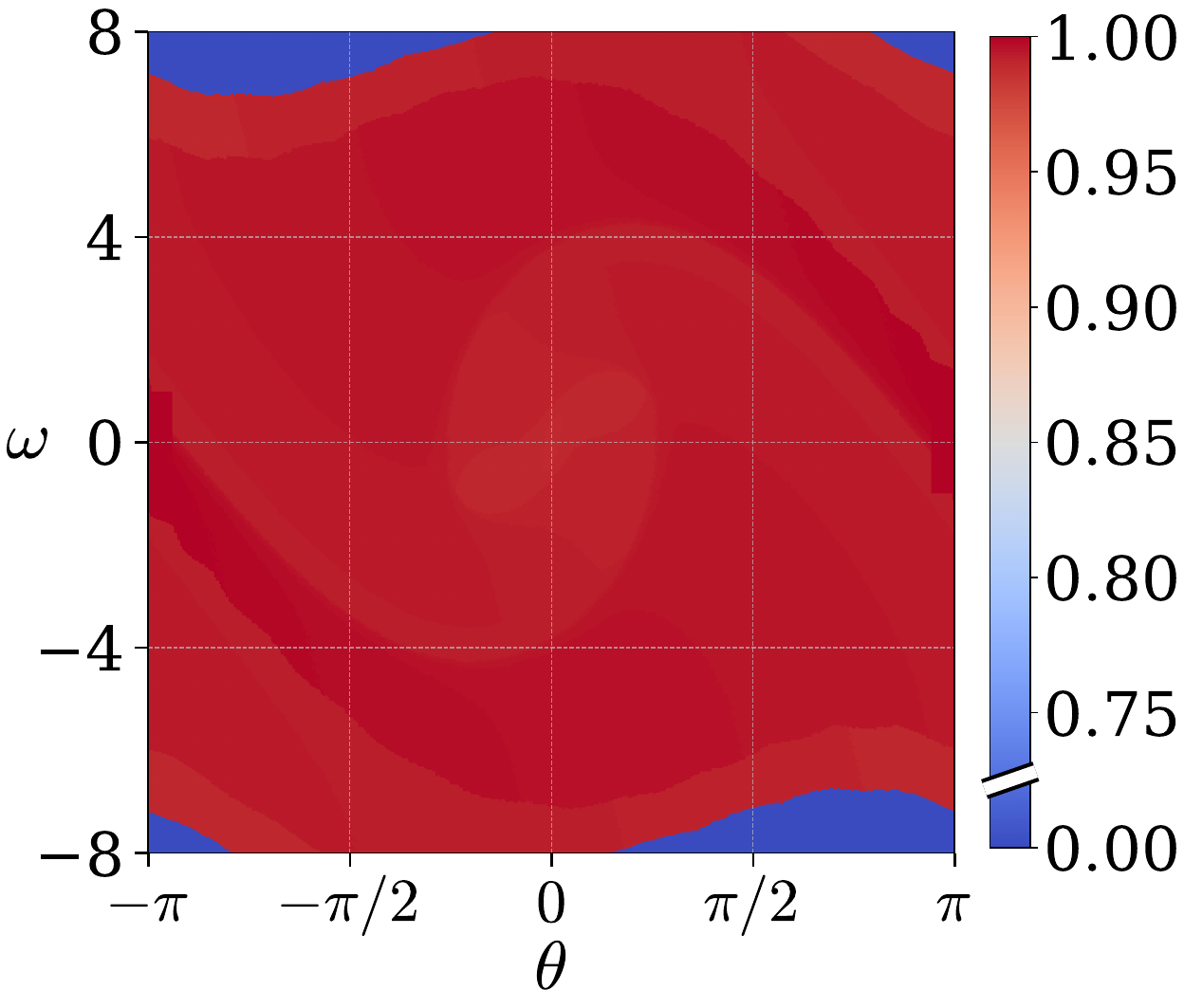}} &
    \raisebox{-.5\height}{\includegraphics[width=0.24\textwidth]{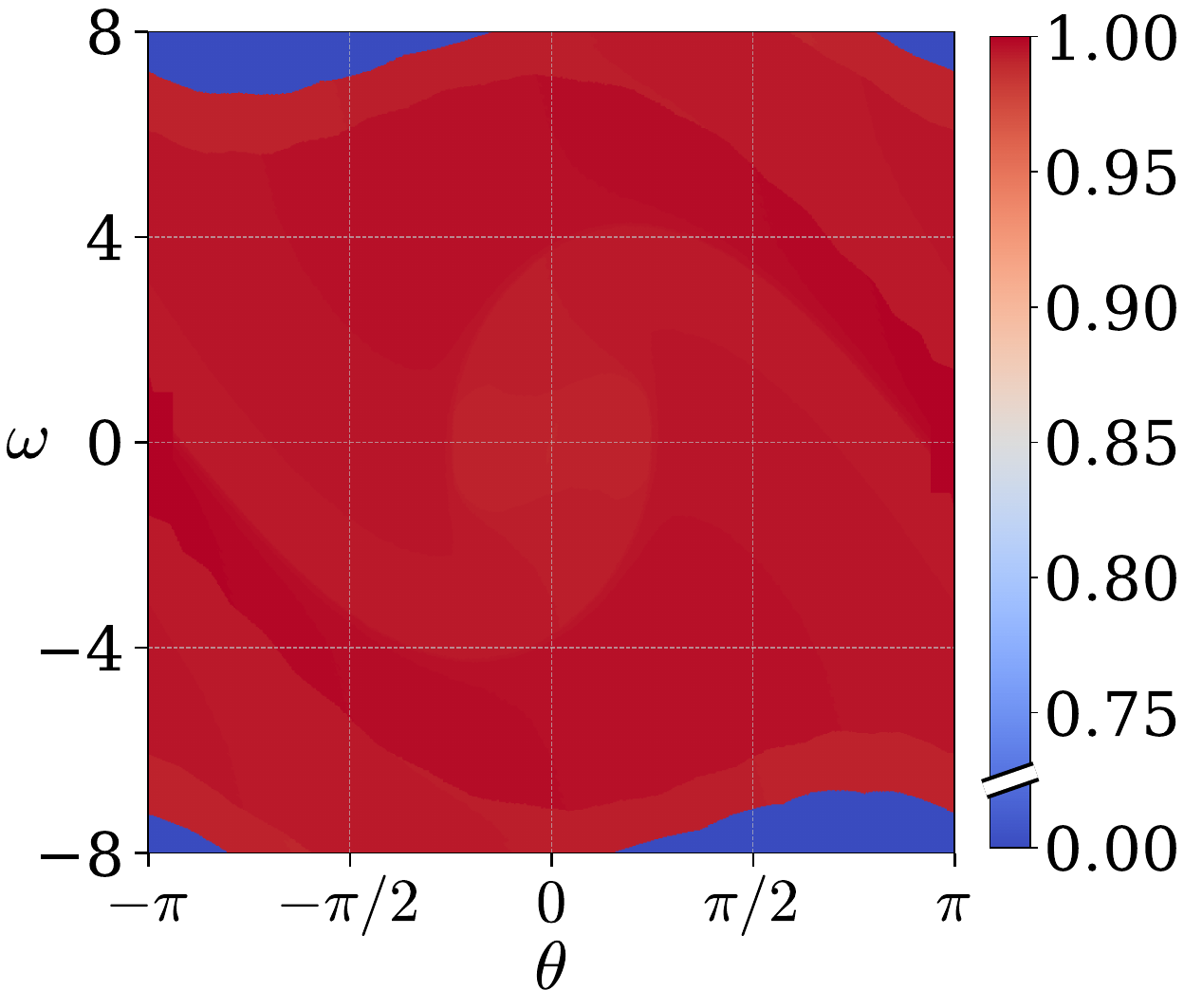}} \\[4pt]
  $500\,000$ &
    \raisebox{-.5\height}{\includegraphics[width=0.24\textwidth]{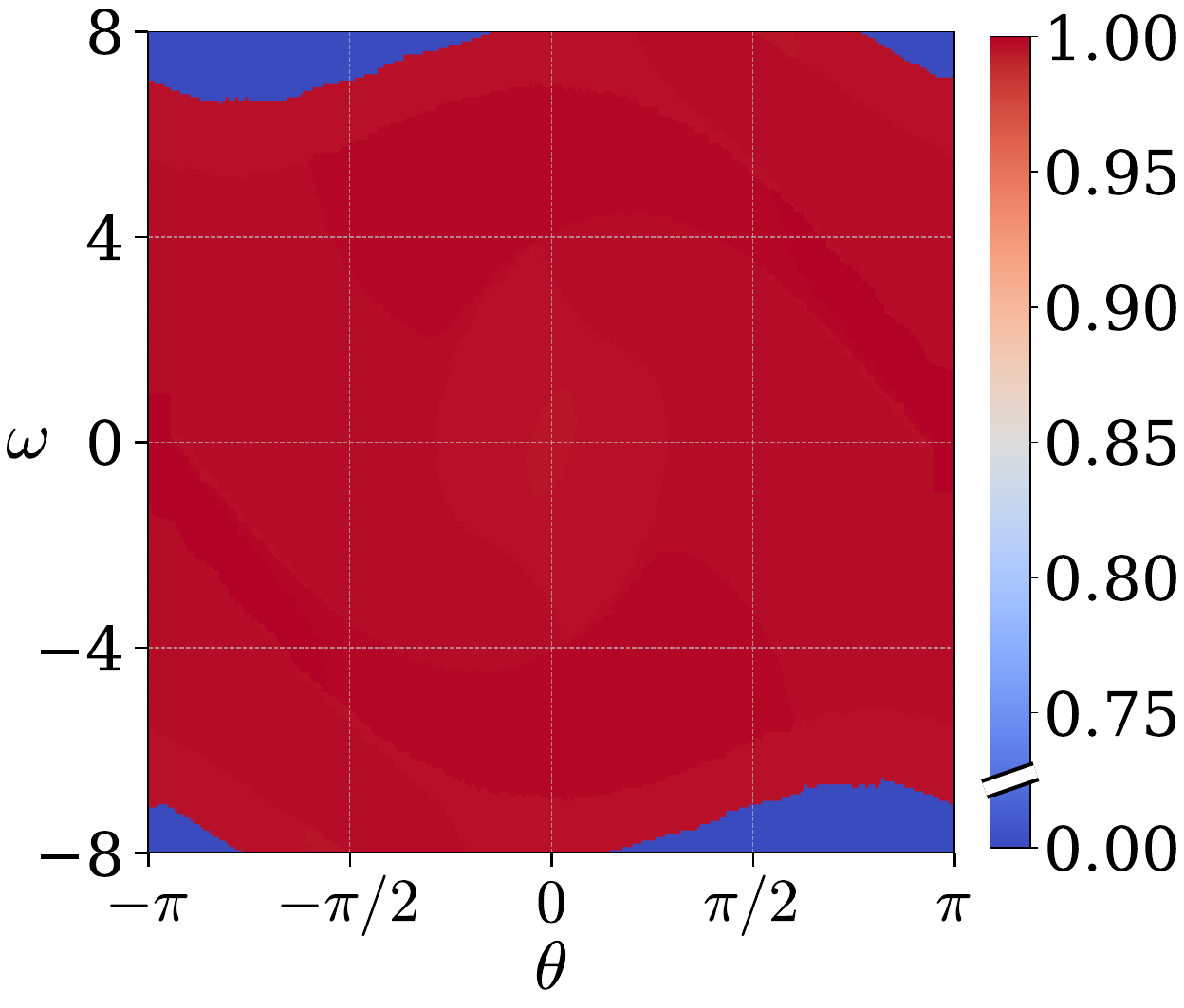}} &
    \raisebox{-.5\height}{\includegraphics[width=0.24\textwidth]{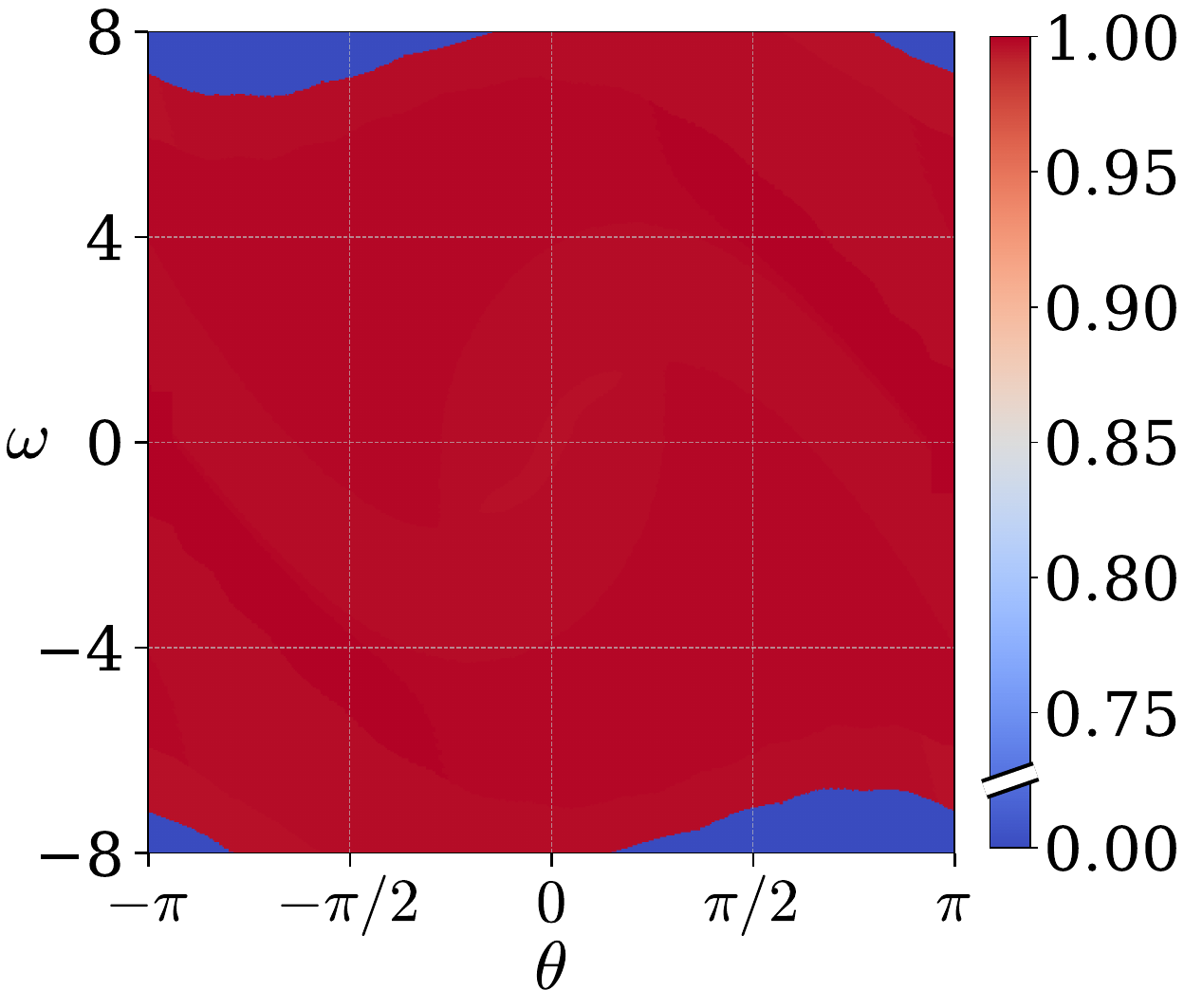}} &
    \raisebox{-.5\height}{\includegraphics[width=0.24\textwidth]{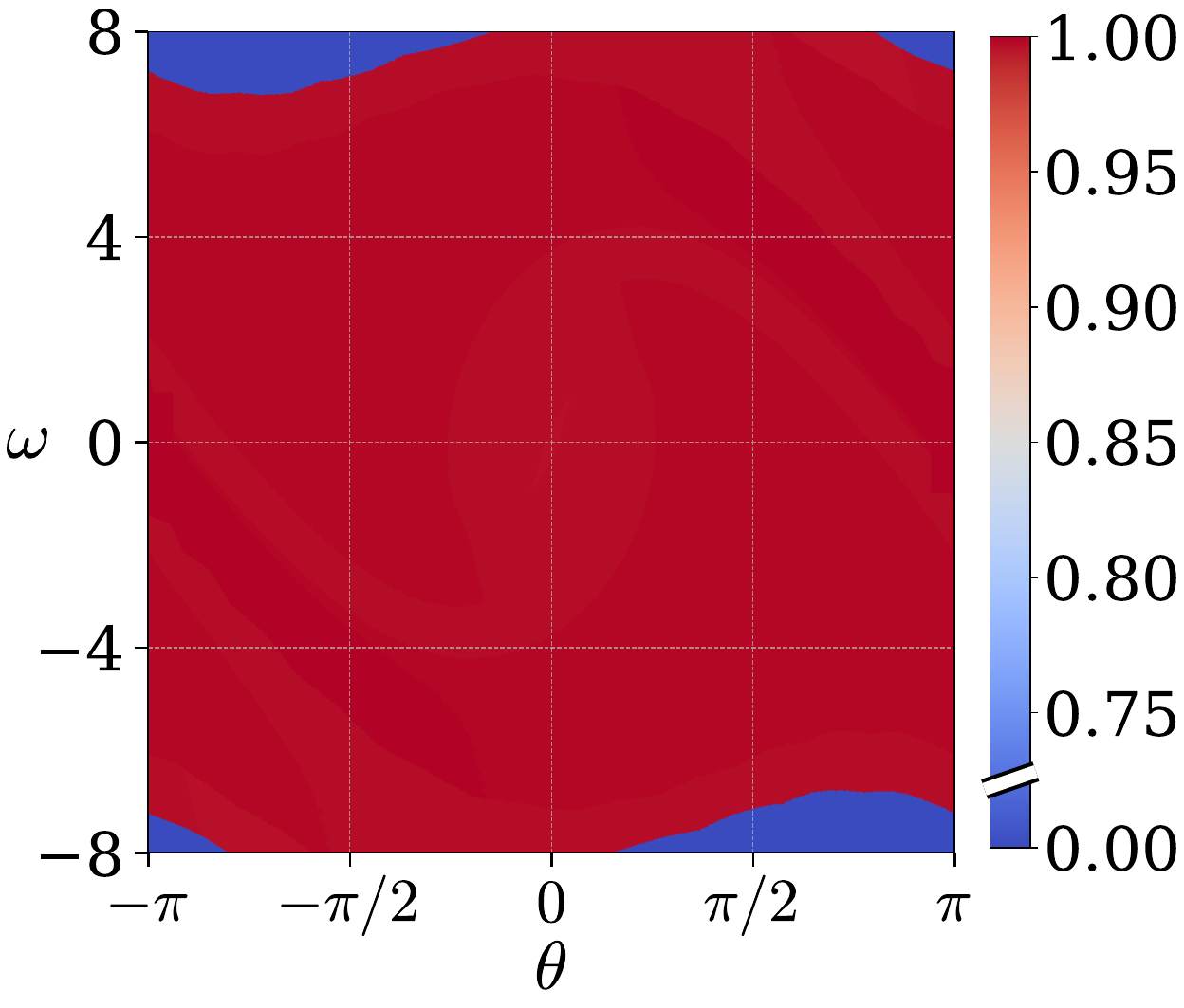}} \\[4pt]
  \bottomrule
  \end{tabular*}
\caption{Certified lower bounds on the satisfaction probability for the pendulum with uniform disturbance. Each row gives the training and testing sample size $\ntrain=\ntest$ per region--input pair. Columns give the partition resolution.}
\label{fig:pendulum_heatmaps}
\end{minipage}

\subsection{Gaussian Disturbance}
\noindent\begin{minipage}{\textwidth}
\captionsetup{type=figure}
\centering
\large
  \begin{tabular*}{\textwidth}{@{\extracolsep{\fill}}rccc@{}}
  \toprule
  $\ntrain=\ntest$ & $250\times250$ & $500\times500$ & $750\times750$ \\
  \midrule
  $25\,000$ &
    \raisebox{-.5\height}{\includegraphics[width=0.24\textwidth]{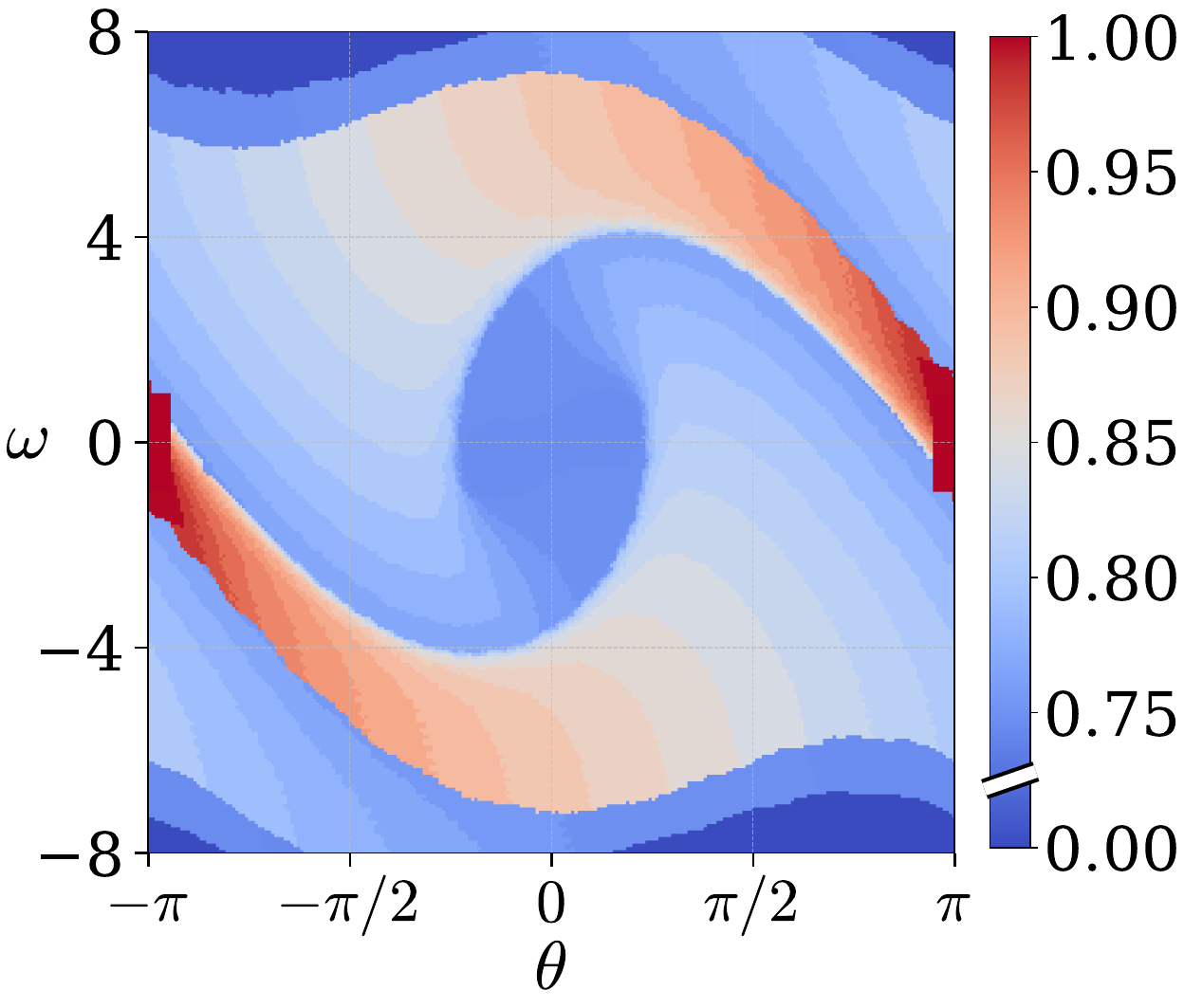}} &
    \raisebox{-.5\height}{\includegraphics[width=0.24\textwidth]{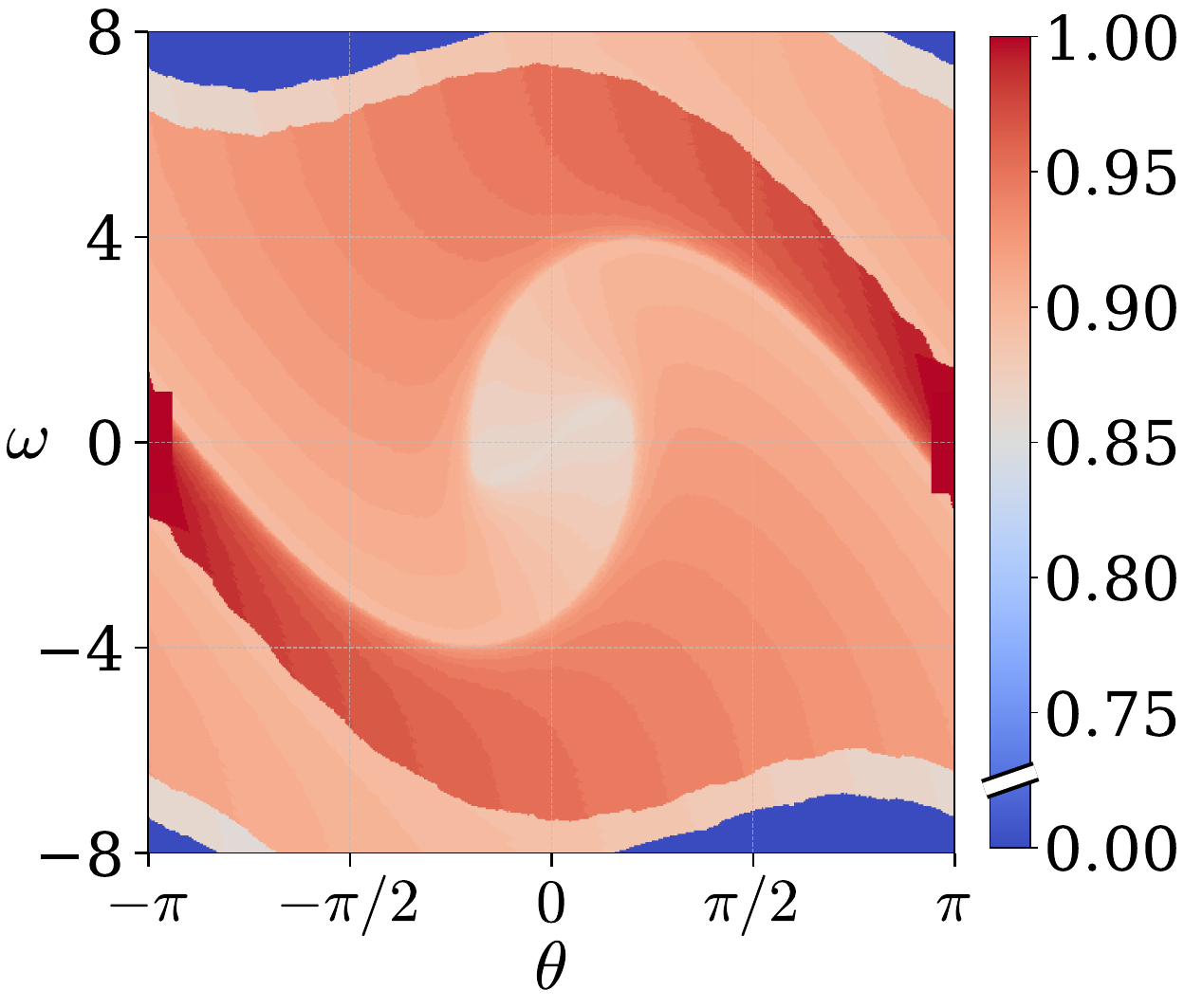}} &
    \raisebox{-.5\height}{\includegraphics[width=0.24\textwidth]{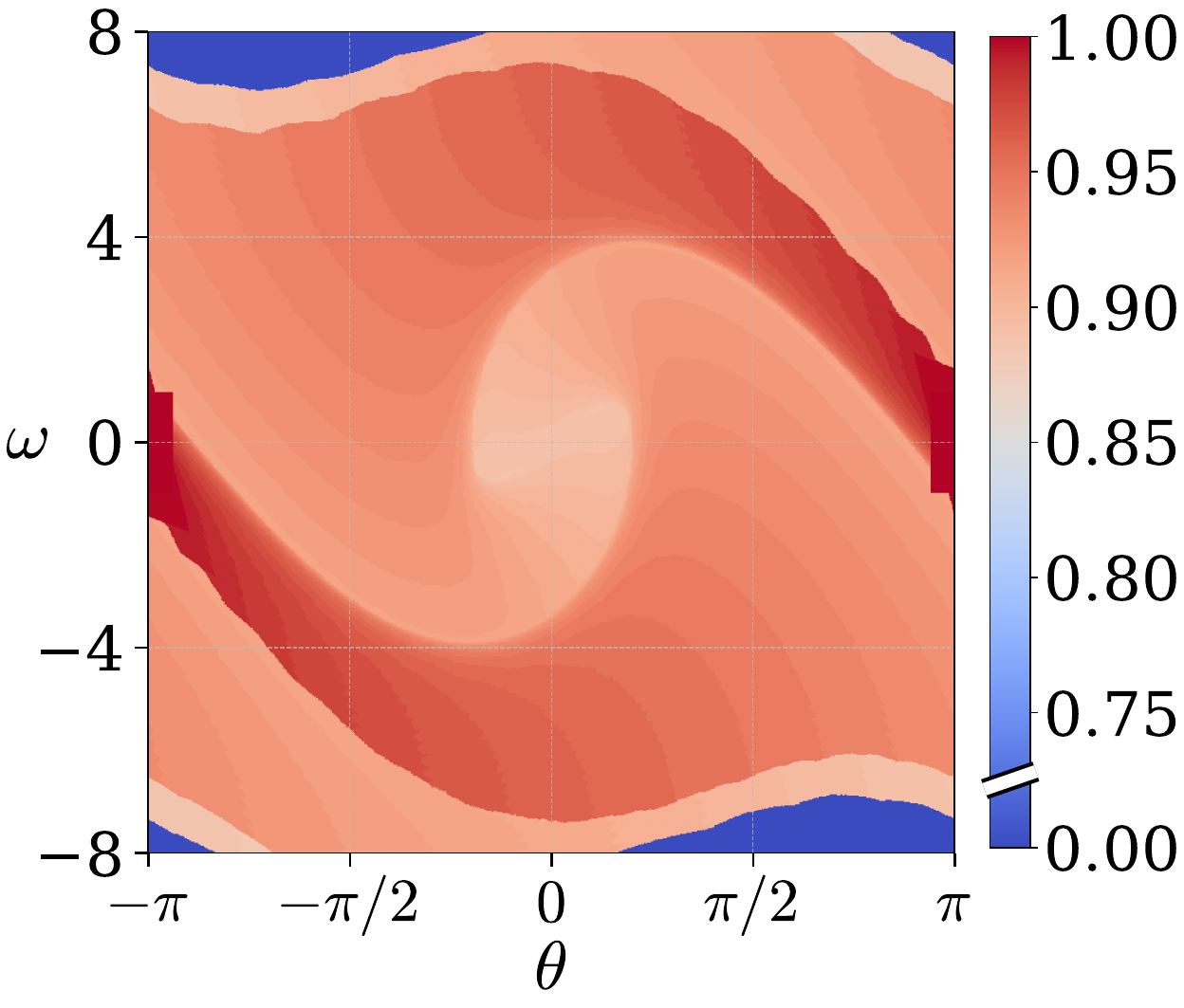}} \\[4pt]
  $50\,000$ &
    \raisebox{-.5\height}{\includegraphics[width=0.24\textwidth]{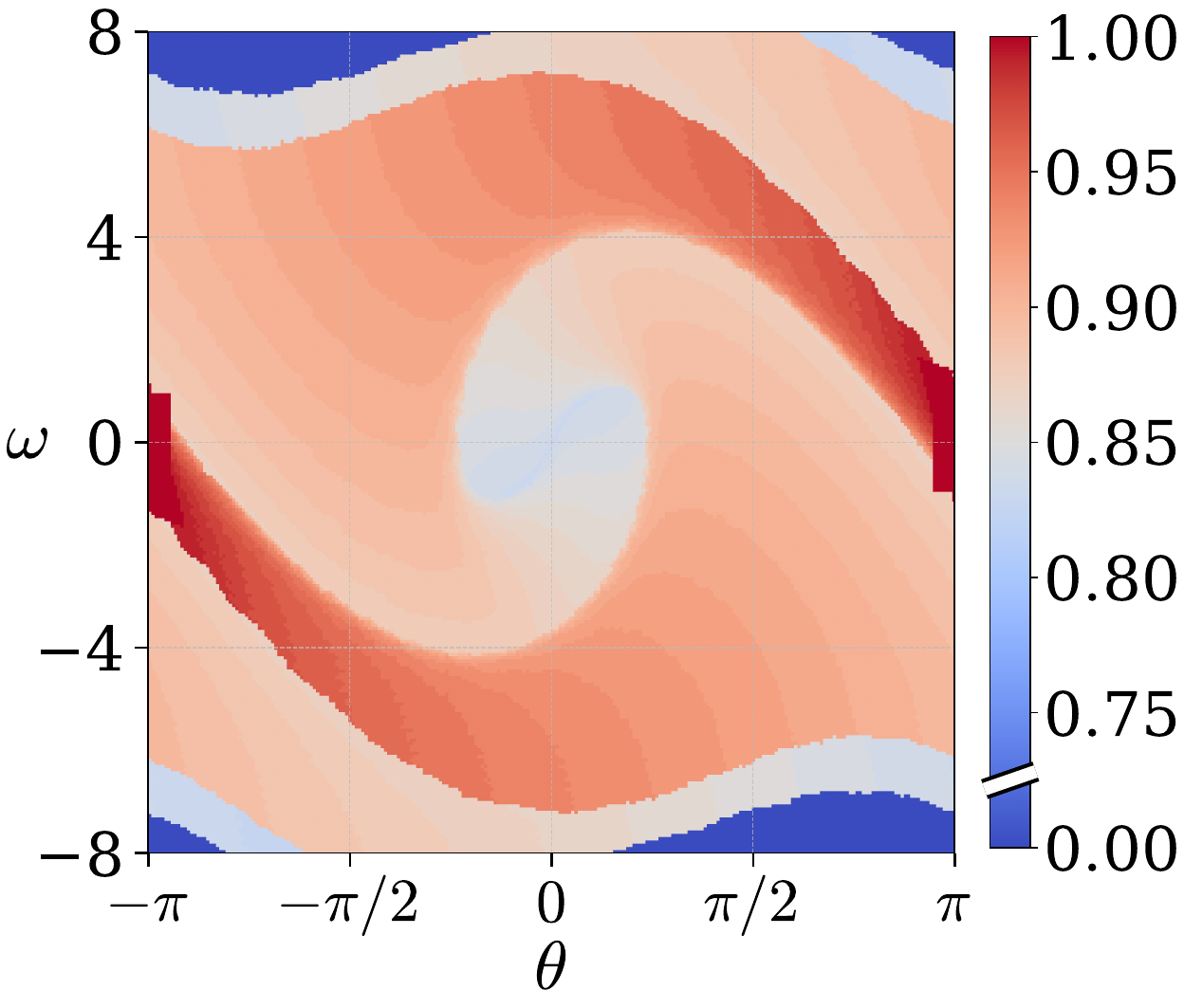}} &
    \raisebox{-.5\height}{\includegraphics[width=0.24\textwidth]{images/pendulum/gaussian/heatmaps_500_50000.pdf}} &
    \raisebox{-.5\height}{\includegraphics[width=0.24\textwidth]{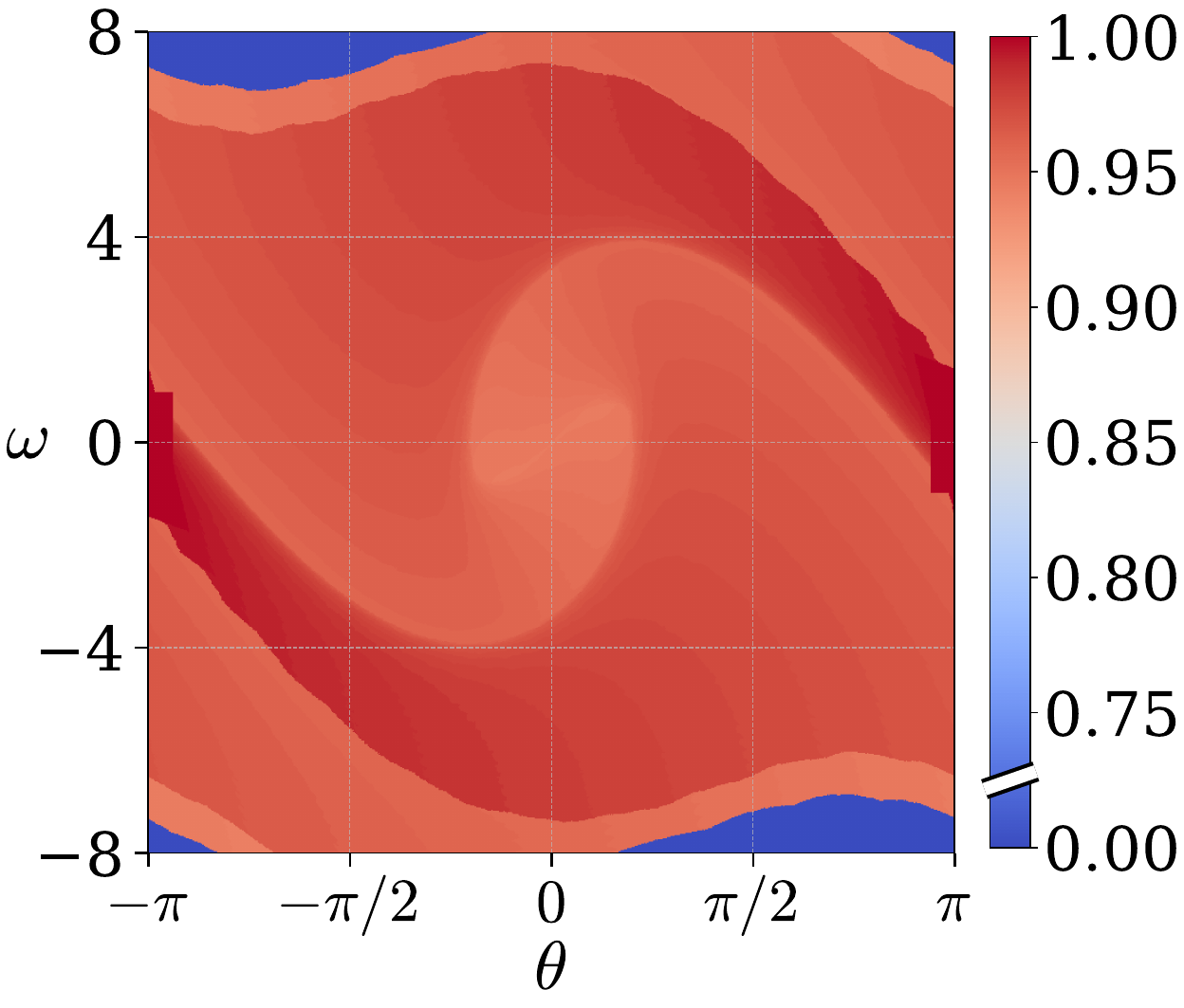}} \\[4pt]
  $100\,000$ &
    \raisebox{-.5\height}{\includegraphics[width=0.24\textwidth]{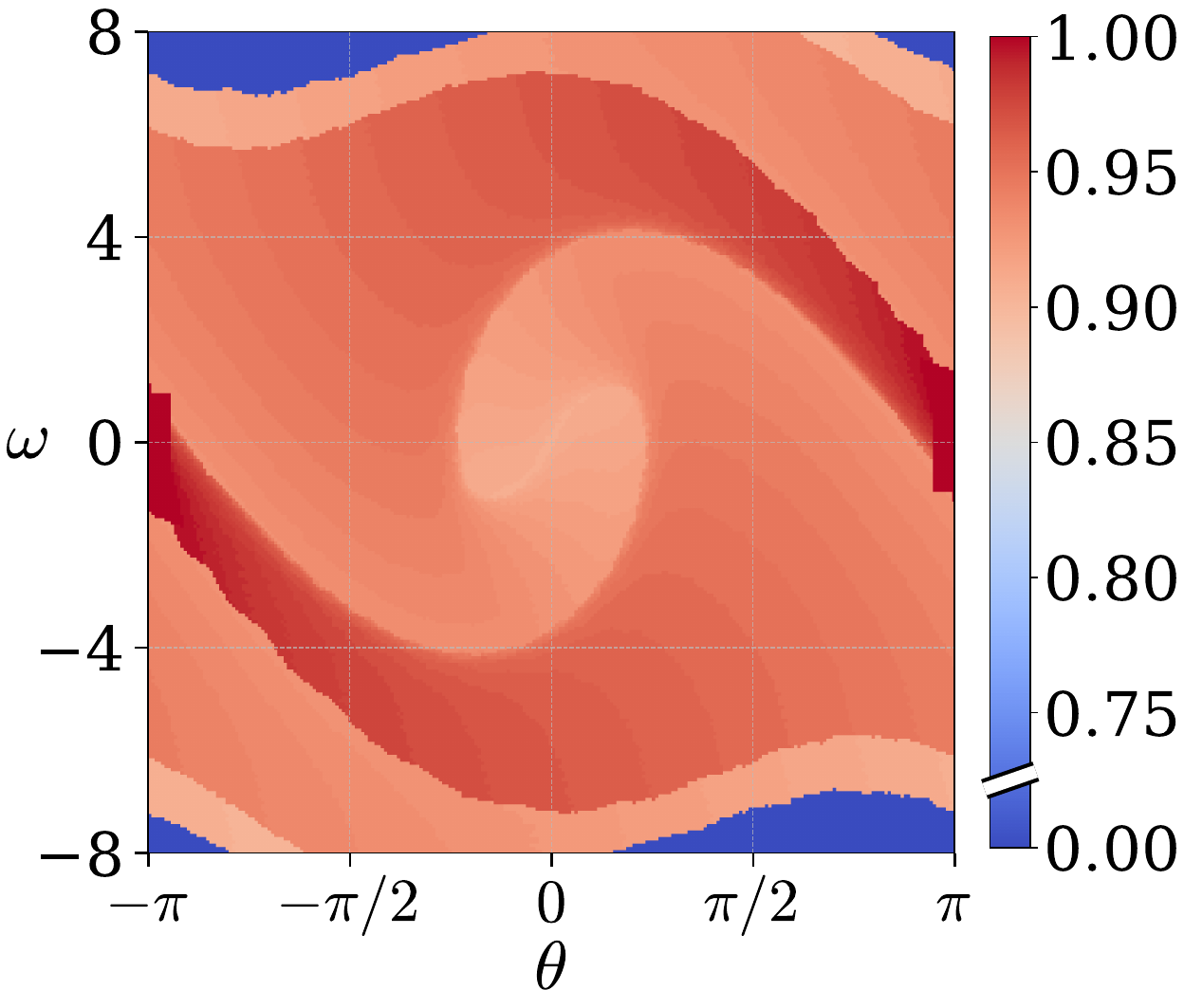}} &
    \raisebox{-.5\height}{\includegraphics[width=0.24\textwidth]{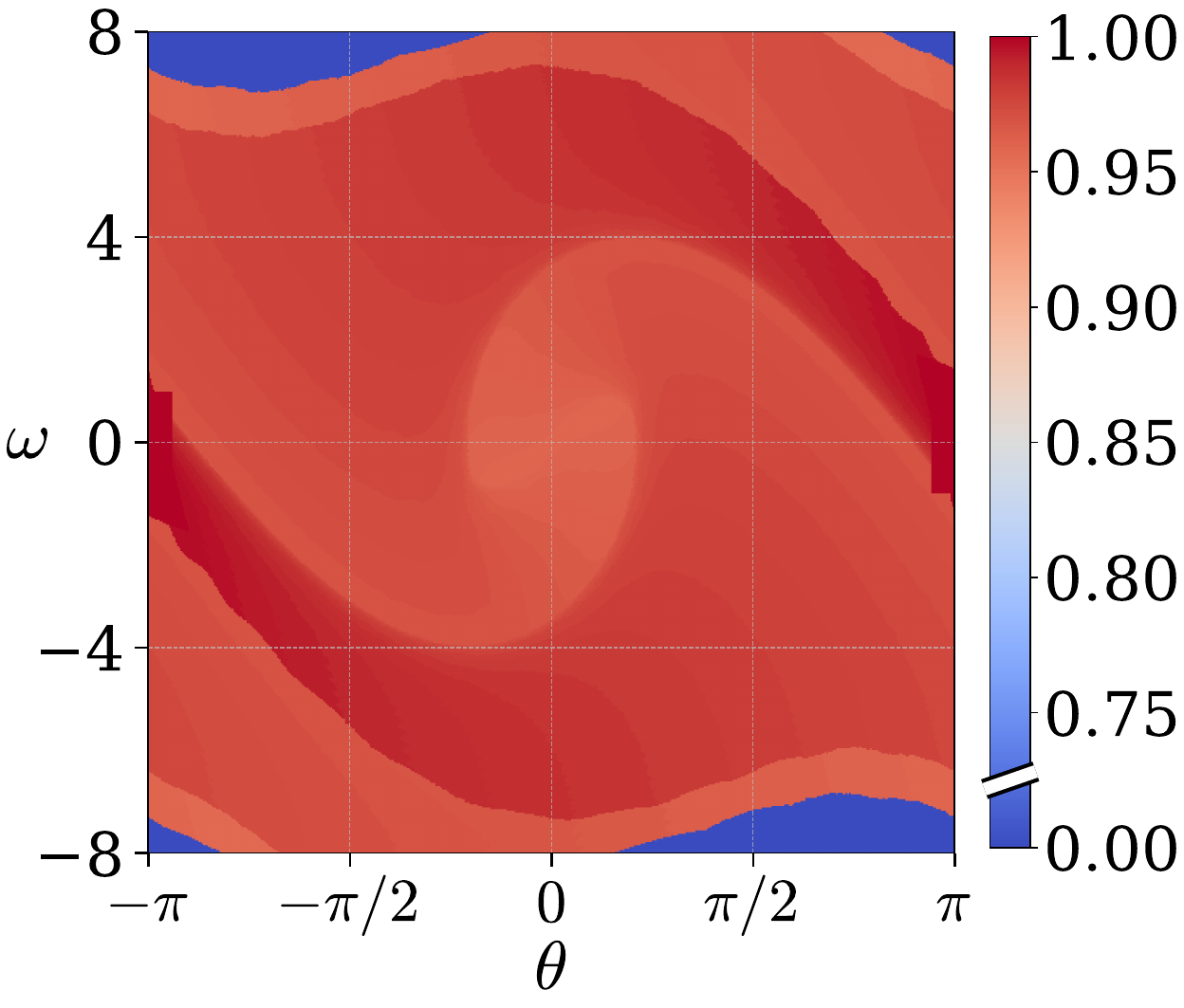}} &
    \raisebox{-.5\height}{\includegraphics[width=0.24\textwidth]{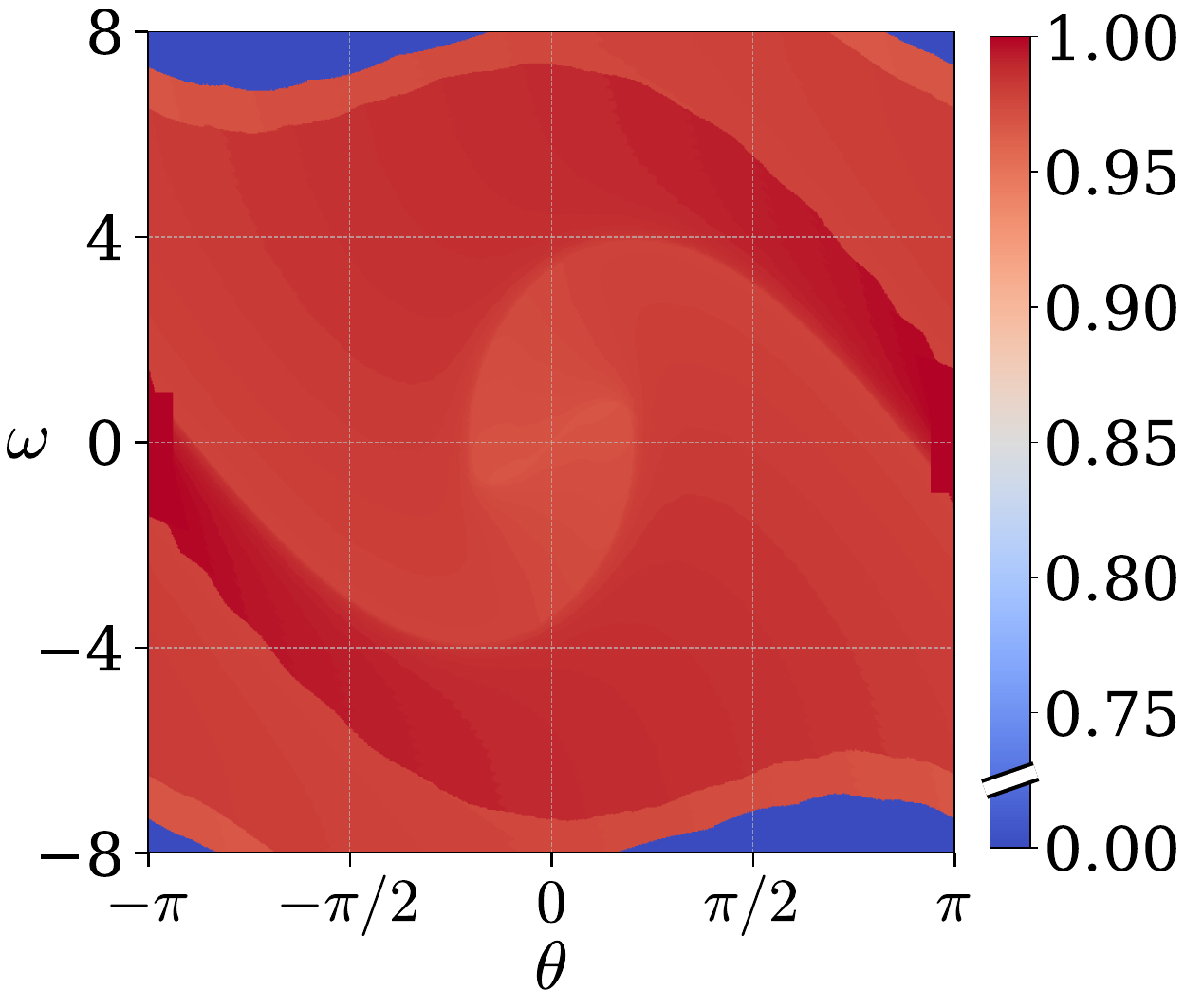}} \\[4pt]
  $200\,000$ &
    \raisebox{-.5\height}{\includegraphics[width=0.24\textwidth]{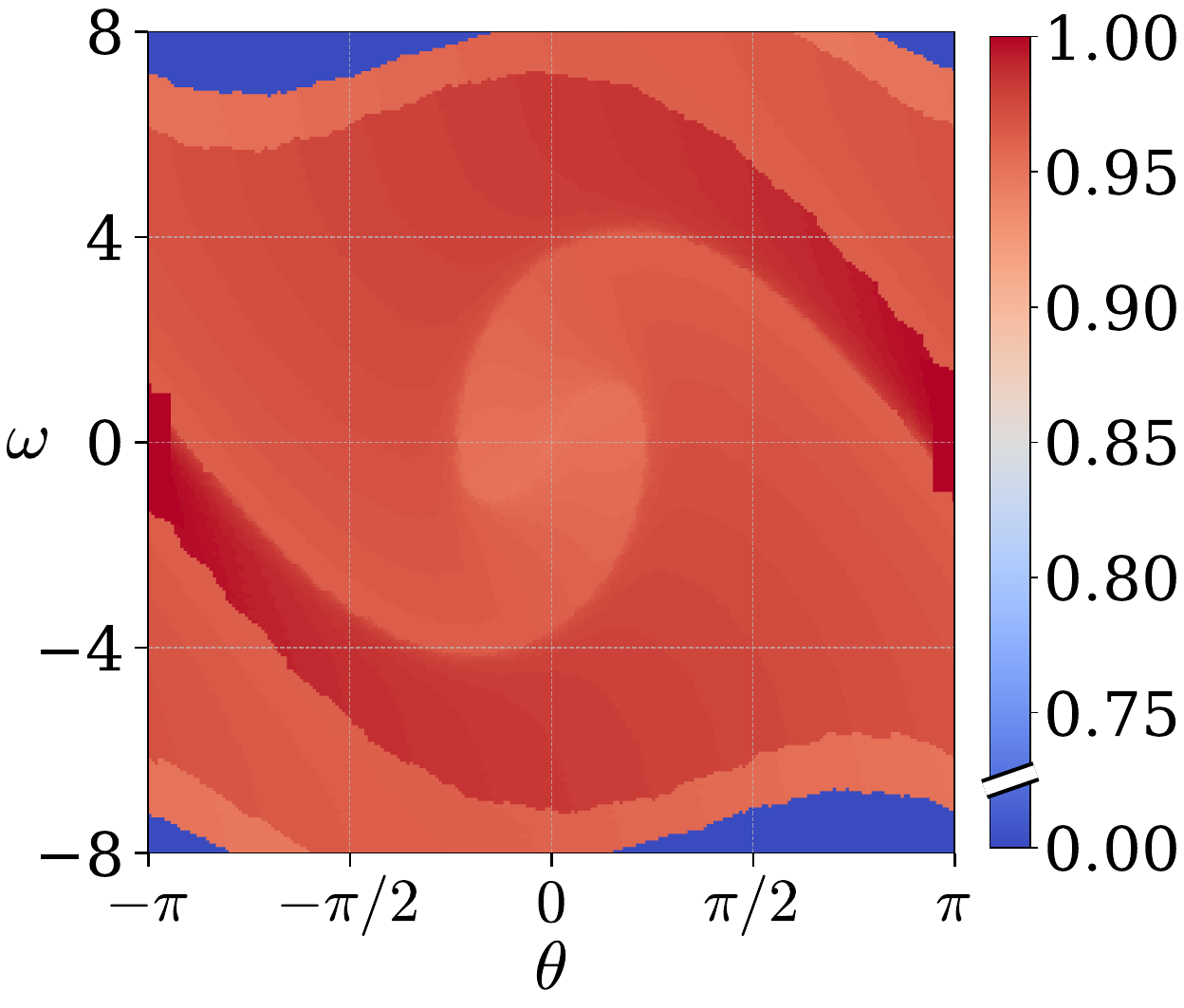}} &
    \raisebox{-.5\height}{\includegraphics[width=0.24\textwidth]{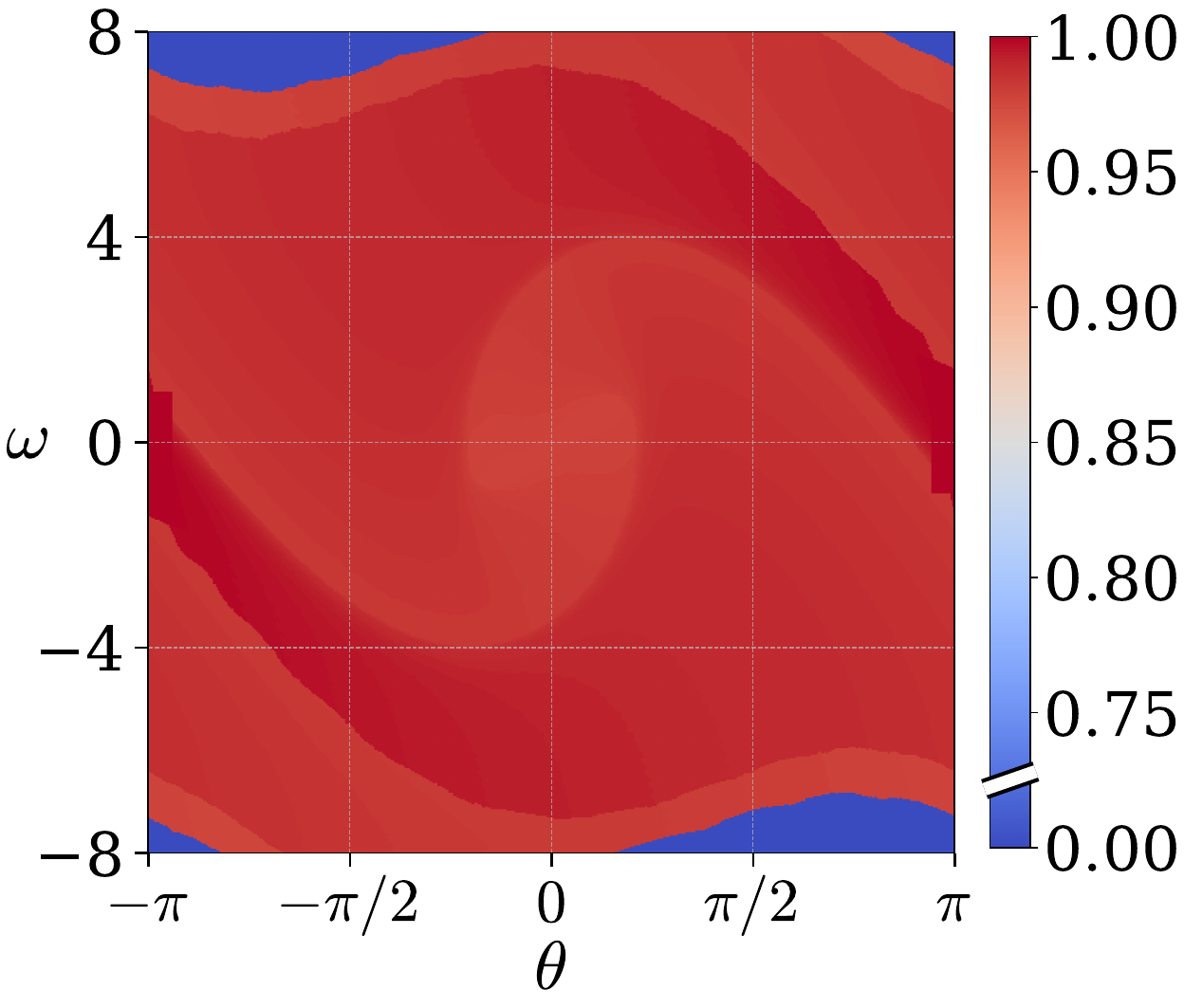}} &
    \raisebox{-.5\height}{\includegraphics[width=0.24\textwidth]{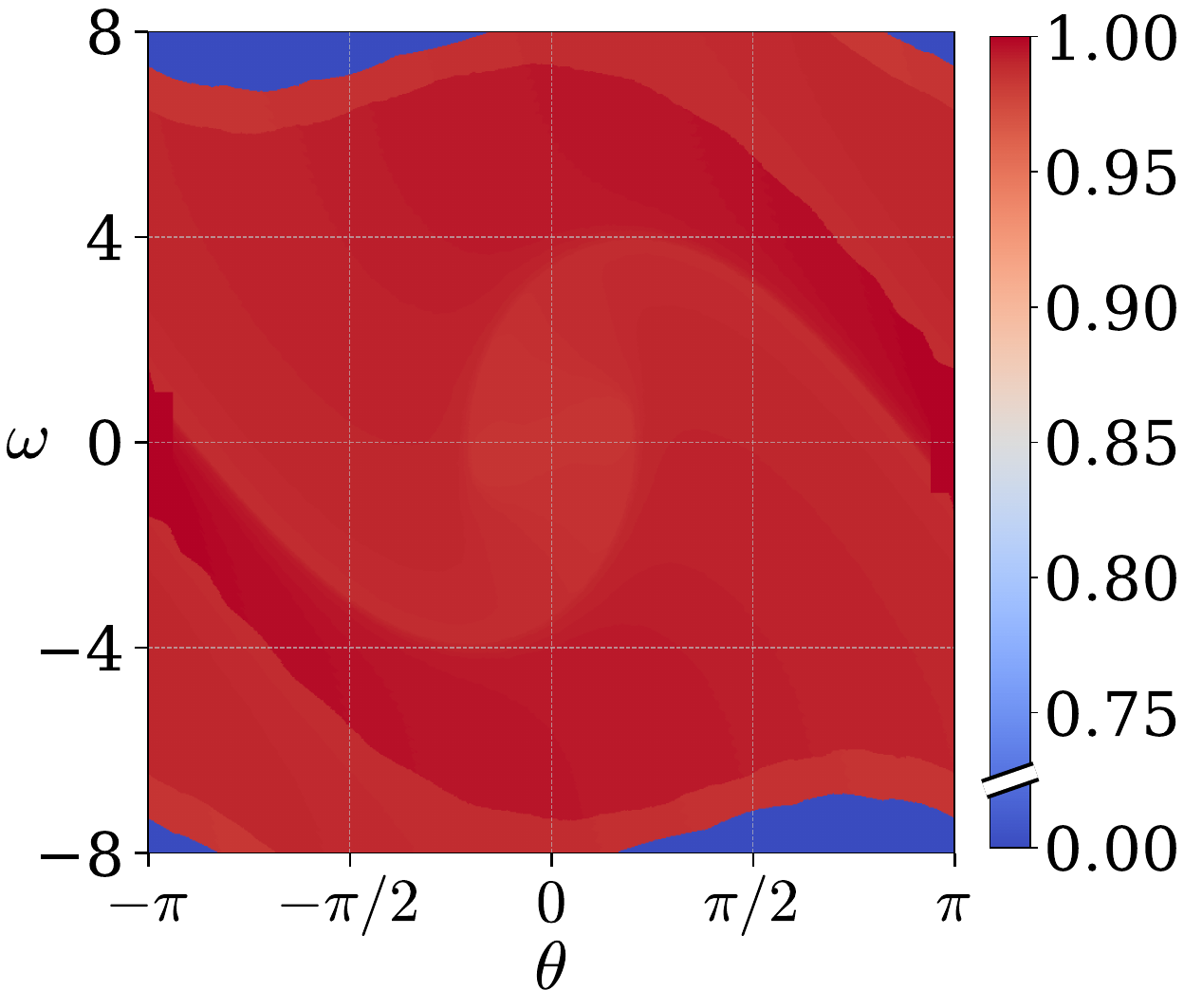}} \\[4pt]
  $500\,000$ &
    \raisebox{-.5\height}{\includegraphics[width=0.24\textwidth]{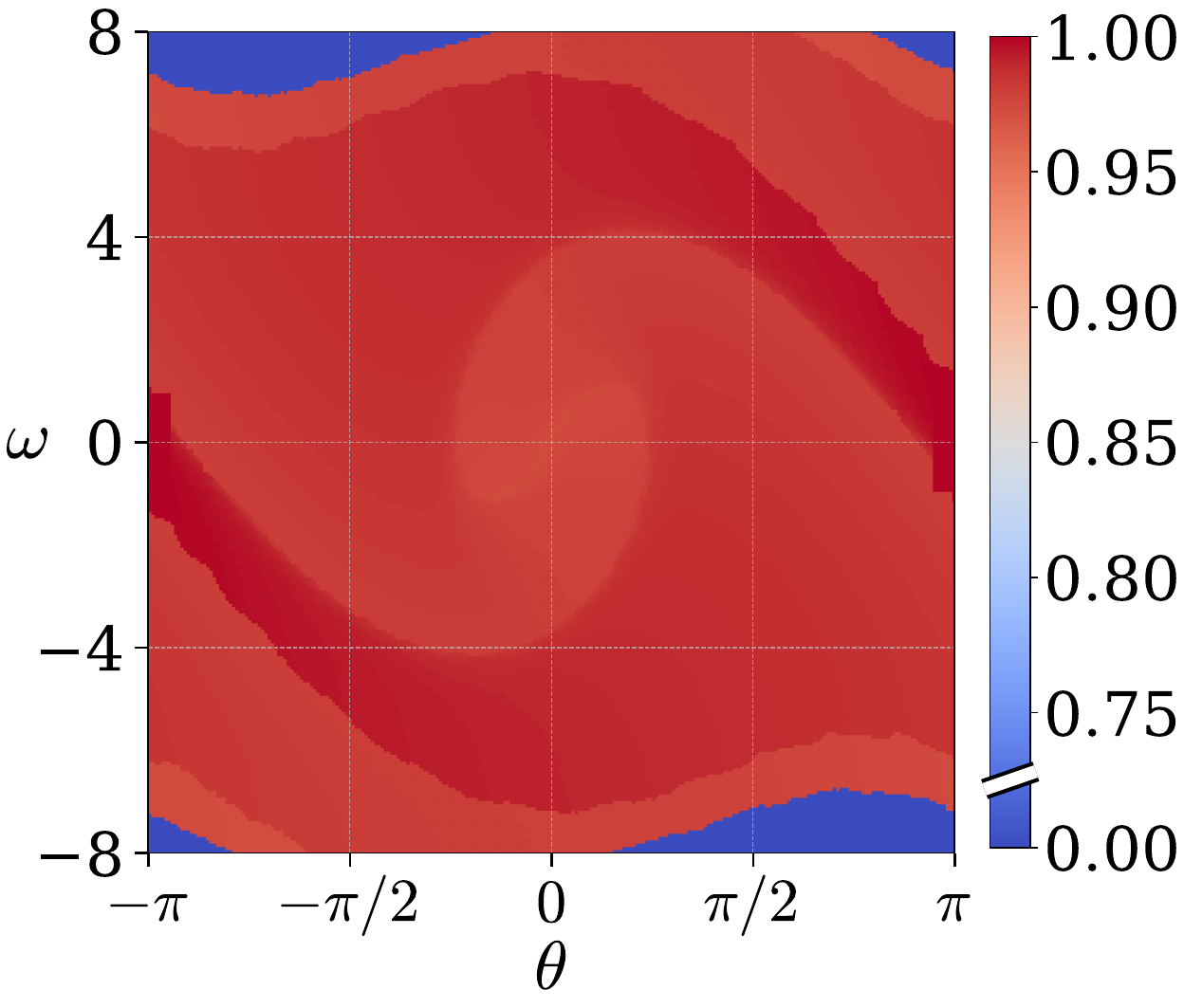}} &
    \raisebox{-.5\height}{\includegraphics[width=0.24\textwidth]{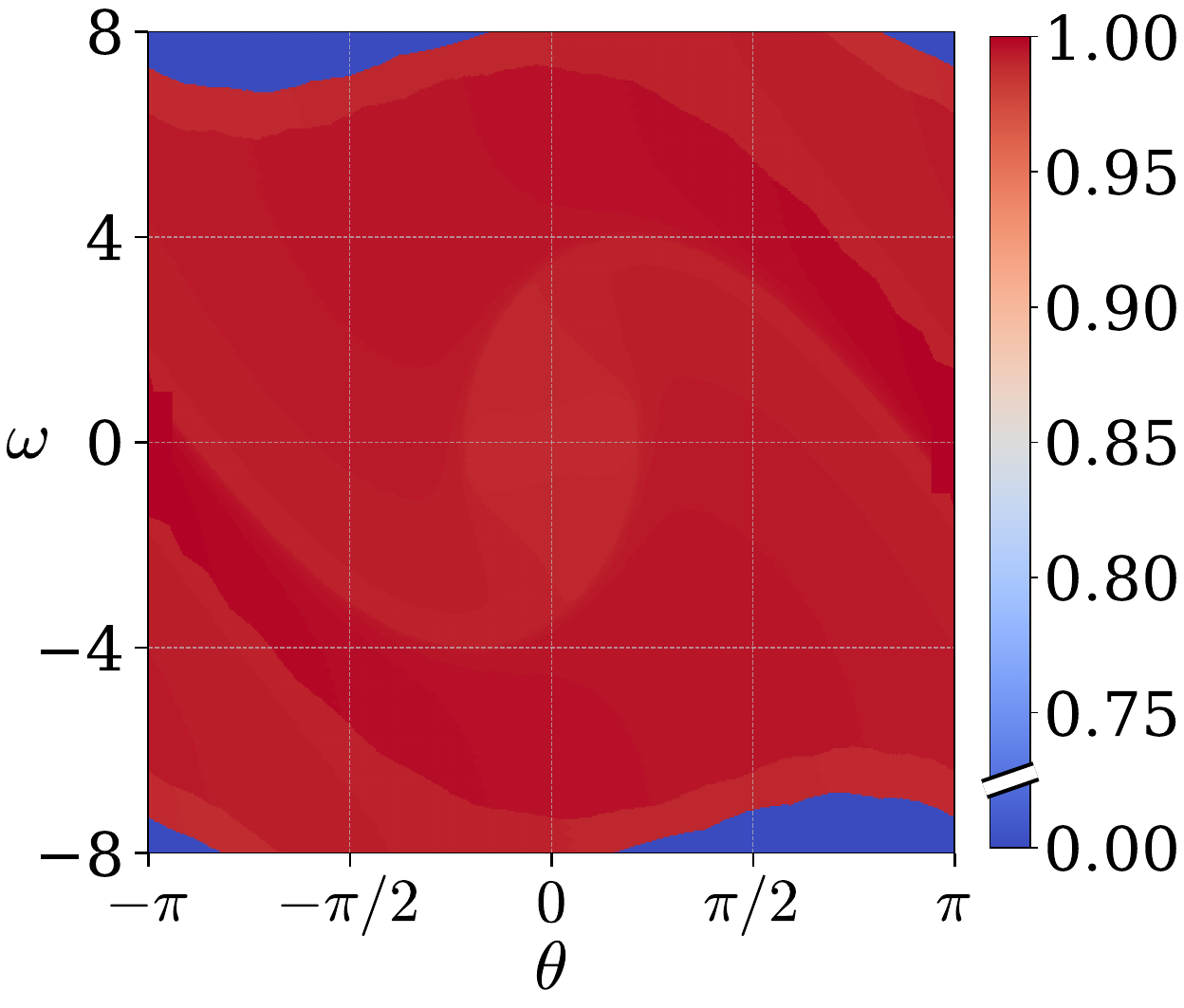}} &
    \raisebox{-.5\height}{\includegraphics[width=0.24\textwidth]{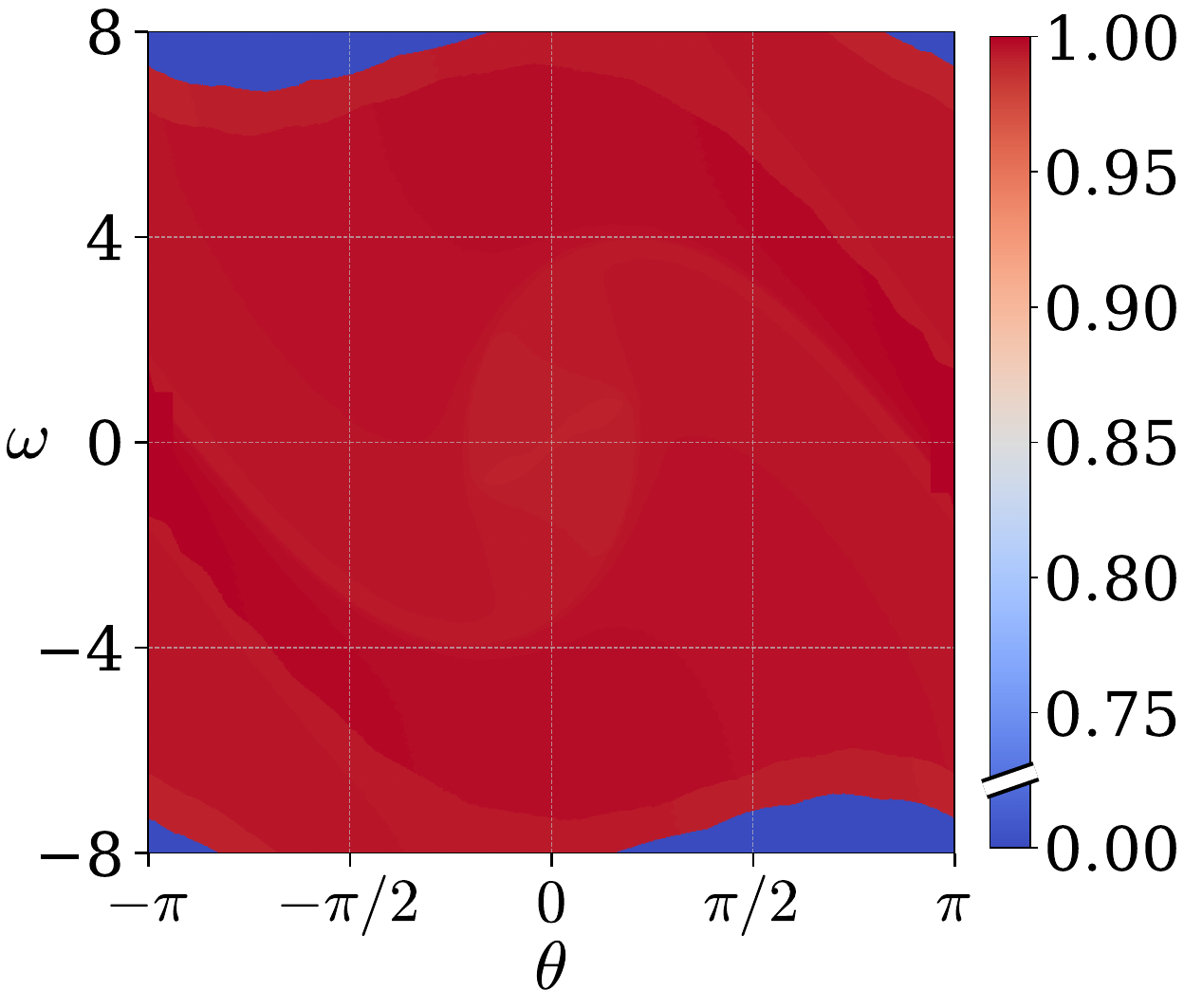}} \\[4pt]
  \bottomrule
  \end{tabular*}
\caption{Certified lower bounds on the satisfaction probability for the pendulum with Gaussian disturbance. Each row gives the training and testing sample size $\ntrain=\ntest$ per region--input pair. Columns give the partition resolution.}
\label{fig:pendulum_gaussian_heatmaps}
\end{minipage}


\clearpage
\begin{thebibliography}{}

\bibitem[\protect\citeauthoryear{Akametalu \bgroup \em et al.\egroup }{2014}]{akametalu2014reachability}
Anayo~K Akametalu, Jaime~F Fisac, Jeremy~H Gillula, Shahab Kaynama, Melanie~N Zeilinger, and Claire~J Tomlin.
\newblock Reachability-based safe learning with {Gaussian} processes.
\newblock In {\em 53rd IEEE Conference on Decision and Control}, pages 1424--1431. IEEE, 2014.

\bibitem[\protect\citeauthoryear{Alanwar \bgroup \em et al.\egroup }{2023}]{alanwar2023data}
Amr Alanwar, Anne Koch, Frank Allg{\"o}wer, and Karl~Henrik Johansson.
\newblock Data-driven reachability analysis from noisy data.
\newblock {\em IEEE Transactions on Automatic Control}, 68(5):3054--3069, 2023.

\bibitem[\protect\citeauthoryear{Badings \bgroup \em et al.\egroup }{2026}]{badings2026darsy}
Thom Badings, Ibon Gracia, Mahdi Nazeri, Morteza Lahijanian, and Alessandro Abate.
\newblock {DARSY}: A tool for data-driven abstraction and policy synthesis for stochastic systems with unknown dynamics.
\newblock {\em arXiv preprint arXiv:2611.25654}, 2026.

\bibitem[\protect\citeauthoryear{Clopper and Pearson}{1934}]{clopper1934use}
Charles~J Clopper and Egon~S Pearson.
\newblock The use of confidence or fiducial limits illustrated in the case of the binomial.
\newblock {\em Biometrika}, 26(4):404--413, 1934.

\bibitem[\protect\citeauthoryear{Coppola \bgroup \em et al.\egroup }{2022}]{coppola2022abstractions}
Rudi Coppola, Andrea Peruffo, and Manuel Mazo, Jr.
\newblock Data-driven abstractions for verification of deterministic systems.
\newblock {\em arXiv preprint arXiv:2211.01793}, 2022.

\bibitem[\protect\citeauthoryear{Coppola \bgroup \em et al.\egroup }{2026}]{coppola2026abstractions}
Rudi Coppola, Andrea Peruffo, and Manuel Mazo, Jr.
\newblock Data-driven abstractions for control systems via random exploration.
\newblock {\em Automatica}, 191:113129, 2026.

\bibitem[\protect\citeauthoryear{Devonport and Arcak}{2020}]{devonport2020estimating}
Alex Devonport and Murat Arcak.
\newblock Estimating reachable sets with scenario optimization.
\newblock In {\em Learning for Dynamics and Control}, pages 75--84. PMLR, 2020.

\bibitem[\protect\citeauthoryear{Devonport \bgroup \em et al.\egroup }{2023}]{devonport2023data}
Alex Devonport, Forest Yang, Laurent El~Ghaoui, and Murat Arcak.
\newblock Data-driven reachability and support estimation with {Christoffel} functions.
\newblock {\em IEEE Transactions on Automatic Control}, 68(9):5216--5229, 2023.

\bibitem[\protect\citeauthoryear{Dietrich \bgroup \em et al.\egroup }{2024}]{dietrich2024nonconvex}
Elizabeth Dietrich, Alex Devonport, and Murat Arcak.
\newblock Nonconvex scenario optimization for data-driven reachability.
\newblock In {\em 6th Annual Learning for Dynamics \& Control Conference}, pages 514--527. PMLR, 2024.

\bibitem[\protect\citeauthoryear{Dietrich \bgroup \em et al.\egroup }{2025}]{dietrich2025data}
Elizabeth Dietrich, Rosalyn Devonport, Stephen Tu, and Murat Arcak.
\newblock Data-driven reachability with scenario optimization and the holdout method.
\newblock In {\em 2025 IEEE 64th Conference on Decision and Control (CDC)}, pages 3925--3931. IEEE, 2025.

\bibitem[\protect\citeauthoryear{Dietrich \bgroup \em et al.\egroup }{2026}]{dietrich2026probably}
Elizabeth Dietrich, Hanna Krasowski, and Murat Arcak.
\newblock Probably approximately correct ({PAC}) guarantees for data-driven reachability analysis: A theoretical and empirical comparison.
\newblock {\em arXiv preprint arXiv:2604.02953}, 2026.

\bibitem[\protect\citeauthoryear{Gracia and Lahijanian}{2026}]{gracia2026asymptotically}
Ibon Gracia and Morteza Lahijanian.
\newblock Asymptotically optimal control synthesis for unknown stochastic systems via interval set-valued {MDP} abstraction.
\newblock {\em arXiv preprint arXiv:2612.20254}, 2026.

\bibitem[\protect\citeauthoryear{Griffioen and Arcak}{2023}]{griffioen2023data}
Paul Griffioen and Murat Arcak.
\newblock Data-driven reachability analysis for {Gaussian} process state space models.
\newblock In {\em 2023 62nd IEEE Conference on Decision and Control (CDC)}, pages 4100--4105. IEEE, 2023.

\bibitem[\protect\citeauthoryear{Hashemi \bgroup \em et al.\egroup }{2023}]{hashemi2023data}
Navid Hashemi, Xin Qin, Lars Lindemann, and Jyotirmoy~V Deshmukh.
\newblock Data-driven reachability analysis of stochastic dynamical systems with conformal inference.
\newblock In {\em 2023 62nd IEEE Conference on Decision and Control (CDC)}, pages 3102--3109. IEEE, 2023.

\bibitem[\protect\citeauthoryear{Hashemi \bgroup \em et al.\egroup }{2024}]{hashemi2024statistical}
Navid Hashemi, Lars Lindemann, and Jyotirmoy~V. Deshmukh.
\newblock Statistical reachability analysis of stochastic cyber-physical systems under distribution shift.
\newblock {\em IEEE Transactions on Computer-Aided Design of Integrated Circuits and Systems}, 43(11):4250--4261, 2024.

\bibitem[\protect\citeauthoryear{Kazemi \bgroup \em et al.\egroup }{2024}]{kazemi2024datadriven}
Milad Kazemi, Rupak Majumdar, Mahmoud Salamati, Sadegh Soudjani, and Ben Wooding.
\newblock Data-driven abstraction-based control synthesis.
\newblock {\em Nonlinear Analysis: Hybrid Systems}, 52:101467, 2024.

\bibitem[\protect\citeauthoryear{Lavaei \bgroup \em et al.\egroup }{2022}]{lavaei2022constructing}
Abolfazl Lavaei, Sadegh Soudjani, Emilio Frazzoli, and Majid Zamani.
\newblock Constructing {MDP} abstractions using data with formal guarantees.
\newblock {\em IEEE Control Systems Letters}, 7:460--465, 2022.

\bibitem[\protect\citeauthoryear{Ma \bgroup \em et al.\egroup }{2026}]{ma2026conformal}
Xinhang Ma, Junlin Wu, Yiannis Kantaros, and Yevgeniy Vorobeychik.
\newblock Conformal reachability for safe control in unknown environments.
\newblock In {\em Proceedings of the 25th International Conference on Autonomous Agents and Multiagent Systems}, pages 192--201, 2026.

\bibitem[\protect\citeauthoryear{Muthali \bgroup \em et al.\egroup }{2023}]{muthali2023multi}
Anish Muthali, Haotian Shen, Sampada Deglurkar, Michael~H Lim, Rebecca Roelofs, Aleksandra Faust, and Claire Tomlin.
\newblock Multi-agent reachability calibration with conformal prediction.
\newblock In {\em 2023 62nd IEEE Conference on Decision and Control (CDC)}, pages 6596--6603. IEEE, 2023.

\bibitem[\protect\citeauthoryear{Nazeri \bgroup \em et al.\egroup }{2025a}]{nazericdc}
Mahdi Nazeri, Thom Badings, Anne-Kathrin Schmuck, Sadegh Soudjani, and Alessandro Abate.
\newblock Data-driven abstraction and synthesis for stochastic systems with unknown dynamics.
\newblock In {\em 2025 IEEE 64th Conference on Decision and Control (CDC)}, pages 6754--6759. IEEE, 2025.

\bibitem[\protect\citeauthoryear{Nazeri \bgroup \em et al.\egroup }{2025b}]{nazeri2025data}
Mahdi Nazeri, Thom Badings, Sadegh Soudjani, and Alessandro Abate.
\newblock Data-driven yet formal policy synthesis for stochastic nonlinear dynamical systems.
\newblock In {\em Proceedings of the 7th Annual Learning for Dynamics \& Control Conference (L4DC)}, volume 283 of {\em Proceedings of Machine Learning Research}, pages 1550--1564. PMLR, 2025.

\bibitem[\protect\citeauthoryear{Nazeri \bgroup \em et al.\egroup }{2026}]{nazeri2026factored}
Mahdi Nazeri, Frederik~Baymler Mathiesen, Sadegh Soudjani, and Alessandro Abate.
\newblock Data-driven factored abstractions of stochastic systems.
\newblock {\em arXiv preprint arXiv:2611.24663}, 2026.

\bibitem[\protect\citeauthoryear{Pantazis and Chong}{2026}]{pantazis2026reachable}
Georgios Pantazis and Michelle~S. Chong.
\newblock Data-driven reachable set estimation with tunable adversarial and {Wasserstein} distributional guarantees.
\newblock {\em arXiv preprint arXiv:2604.12654}, 2026.

\bibitem[\protect\citeauthoryear{Park \bgroup \em et al.\egroup }{2022}]{park2022pac}
Sangdon Park, Edgar Dobriban, Insup Lee, and Osbert Bastani.
\newblock {PAC} prediction sets under covariate shift.
\newblock In {\em International Conference on Learning Representations}, 2022.

\bibitem[\protect\citeauthoryear{Park \bgroup \em et al.\egroup }{2024}]{10772635}
Hyunsang Park, Vishnu Vijay, and Inseok Hwang.
\newblock Data-driven reachability analysis for nonlinear systems.
\newblock {\em IEEE Control Systems Letters}, 8:2661--2666, 2024.

\bibitem[\protect\citeauthoryear{Sartipizadeh \bgroup \em et al.\egroup }{2019}]{sartipizadeh2019voronoi}
Hossein Sartipizadeh, Abraham~P Vinod, Beh{\c{c}}et A{\c{c}}ikme{\c{s}}e, and Meeko Oishi.
\newblock Voronoi partition-based scenario reduction for fast sampling-based stochastic reachability computation of linear systems.
\newblock In {\em 2019 American Control Conference (ACC)}, pages 37--44. IEEE, 2019.

\bibitem[\protect\citeauthoryear{Sun and Mitra}{2022}]{sun2022neureach}
Dawei Sun and Sayan Mitra.
\newblock {NeuReach}: Learning reachability functions from simulations.
\newblock In {\em International Conference on Tools and Algorithms for the Construction and Analysis of Systems}, pages 322--337. Springer, 2022.

\bibitem[\protect\citeauthoryear{Tebjou \bgroup \em et al.\egroup }{2023}]{tebjou2023data}
Abdelmouaiz Tebjou, Goran Frehse, and Fa{\"i}cel Chamroukhi.
\newblock Data-driven reachability using {Christoffel} functions and conformal prediction.
\newblock In {\em Proceedings of the Twelfth Symposium on Conformal and Probabilistic Prediction with Applications}, volume 204, pages 194--213. PMLR, 2023.

\end{thebibliography}
\end{document}